\documentclass[11pt,letterpaper]{article}
\usepackage{jheppub}

\usepackage{graphicx}
\usepackage{bbm}
\usepackage{amsmath}
\usepackage{amssymb}
\usepackage{mathtools}
\usepackage{amsthm}
\usepackage{mathrsfs}
\usepackage{marvosym}
\usepackage{dsfont}
\usepackage[labelformat=simple]{subcaption}
\usepackage{xcolor}
\usepackage{braket}
\usepackage{cleveref}
\usepackage{comment}
\usepackage{float}
\usepackage{fancybox}
\usepackage{slashed}
\usepackage[skins,theorems]{tcolorbox}
\tcbset{highlight math style={enhanced,
		colframe=black,colback=white,arc=0pt,boxrule=1pt}}
\usepackage{overpic}

\allowdisplaybreaks

\definecolor{dark-gray}{gray}{0.20}
\definecolor{gray}{gray}{0.30}
\definecolor{light-gray}{gray}{0.80}
\definecolor{dark-red}{rgb}{0.7,0,0}
\definecolor{dark-green}{rgb}{0.1,0.4,0}
\definecolor{dark-blue}{rgb}{0.3,0.3,0.7}
\definecolor{light-blue}{rgb}{0.8,0.8,1}
\definecolor{swamp}{RGB}{240, 199, 197}

\newcommand{\be}{\begin{equation}}
	\newcommand{\ee}{\end{equation}}

\def\be{\begin{equation}}
	\def\ee{\end{equation}}
\def\bea{\begin{eqnarray}}
	\def\eea{\end{eqnarray}}

\newcommand{\beq}{\begin{equation}}  \newcommand{\eeq}{\end{equation}}
\newcommand{\bal}{\begin{aligned}}   \newcommand{\eal}{\end{aligned}}
\def\beqa{\begin{eqnarray}}
	\def\eeqa{\end{eqnarray}}

\newcommand{\C}{\mathbb{C}}
\newcommand{\R}{\mathbb{R}}

\newcommand{\Z}{\mathbb{Z}}

\newcommand{\Spin}{\mathrm{Spin}}
\newcommand{\SO}{\mathrm{SO}}
\newcommand{\SU}{\mathrm{SU}}

\newcommand{\U}{\mathrm{U}}
\newcommand{\E}{\mathrm{E}}

\newcommand{\GL}{\mathrm{GL}}
\newcommand{\SL}{\mathrm{SL}}

\newcommand{\Mp}{\mathrm{Mp}}

\newcommand{\Tr}{\mathrm{Tr}}

\numberwithin{equation}{section}

\def\simleq{\; \raise0.3ex\hbox{$<$\kern-0.75em
		\raise-1.1ex\hbox{$\sim$}}\; }
\def\simgeq{\; \raise0.3ex\hbox{$>$\kern-0.75em
		\raise-1.1ex\hbox{$\sim$}}\; }

\numberwithin{equation}{section}

\hypersetup{
	colorlinks=true,
	linkcolor=dark-blue,
	citecolor=dark-red,
	urlcolor=dark-green,
	linktoc=page
}

\theoremstyle{remark}

\newtheoremstyle{named}{}{}{\itshape}{}{\bfseries}{.}{.5em}{#3}
\theoremstyle{named}

\title{\centering Orbifolds and
Non-perturbative Symmetry Points}

\author{Alberto Castellano,} 
\author{Shi Chen,}
\author{Cumrun Vafa}
\affiliation{Jefferson Physical Laboratory, Harvard University, Cambridge, MA 02138, USA}

\emailAdd{acastellanomora@fas.harvard.edu, shichen@g.harvard.edu, vafa@g.harvard.edu}

\abstract{We identify discrete gauge symmetries inherited by orbifold theories. Applying this to duality symmetries leads to a prediction for an inherited subgroup of the duality group of the quotient theory. This results in novel non-perturbative predictions for symmetry points of the moduli space and, in cases where a potential is generated, an identification of a subset of the critical points of the quantum-corrected potential. 
We test this idea against known examples and predict new critical points in string and M-theory constructions, including four-dimensional $\mathcal{N}=1$ supersymmetric theories and non-supersymmetric compactifications on Riemann-flat manifolds in diverse dimensions.}

\begin{document}

	\makeatletter
	\let\old@fpheader\@fpheader
	\renewcommand{\@fpheader}{\vspace*{-0.1cm} \hfill}
	\makeatother
	\maketitle
	\setcounter{page}{1}
	\pagenumbering{roman}

\newcommand{\remove}[1]{\textcolor{red}{\sout{#1}}}

\newpage
\pagenumbering{arabic} 

\section{Introduction}
\label{s:intro}

We live in a universe which at present has positive vacuum energy $V>0$ whose value may be evolving slowly,\footnote{See \cite{Vafa:2026ccm} for a Swampland perspective on this.} suggesting that we are not too far from a point in field space where $\nabla V=0$.  However, it has been notoriously difficult to find critical points with $V>0$ in string theory.  This may not be too surprising given the Dine-Seiberg \cite{Dine:1985he} argument that if there are such points they would not be easy to discover perturbatively.  Moreover, there is a no-go theorem for positive valued critical points \cite{Maldacena:2000mw} in the context of M-theory compactifications on smooth manifolds whose radii are much larger than the Planck length. These are in line with several arguments from the Swampland program \cite{Obied:2018sgi, Bedroya:2019snp, Andriot:2018wzk, Danielsson:2018ztv, Bedroya:2025fie}, which forbid their existence in any corner of a consistent quantum gravity landscape that is weakly coupled. Many works have attempted to construct de Sitter (dS) vacua under perturbative control but there are no universally agreed examples where this has been rigorously established (e.g., quantum effects due to Casimir contributions on hyperbolic manifolds cannot help with this either \cite{Alvarez-Garcia:2026swr}). It therefore appears that quantum corrections are an important ingredient for finding such points, and the only reliable examples where critical points with $V>0$ have been constructed \cite{Chen:2025rkb} lie deep in the interior of moduli space, which is not amenable to a weak coupling analysis. The identification of isolated points in moduli space for which string dualities predict that all moduli are charged under some discrete gauge symmetry was the key ingredient in establishing these results (which also led to additional models with $\nabla V=0$ but no fixed sign of $V$ \cite{Baykara:2026jzs}). The aim of the present work is to extend this family to a much larger set, by using orbifolds.  In particular, if we start with an isolated symmetry point of a parent theory, we argue which subgroup of the duality group survives the quotient and show that in a large class of examples this leads to the prediction of isolated symmetry points in the quotient theory (for stringy orbifolds quantum symmetries help to establish this).  More precisely, using this method we find isolated symmetry points with ${N}=32,16,8,4,0$ supercharges in diverse dimensions.

\medskip

The organization of this paper is as follows. In Section~\ref{s:SymmPple}, we discuss the basic argument to identify which symmetries survive the orbifold operation and check this in various known constructions. Subsequently, in Section~\ref{s:StrategyCriticalPts} we exploit this idea to set up a simple strategy for finding isolated symmetry points in orbifold theories. Then, in Section~\ref{s:SUSYExamples}, we provide new supersymmetric examples realizing this mechanism with $N=16,8,4$ supercharges in various dimensions. In Section~\ref{s:NonSUSYExample}, we give some non-supersymmetric examples including non-rigid Riemann-flat M-theory compactifications leading to 8d, 5d and 4d critical points. We end in Section~\ref{s:conclusions} with some concluding remarks. Several technical details are relegated to the appendices, including a brief overview of the relevant symmetry structures in toroidal compactifications of M-theory (Appendix~\ref{ap:MTheory}) and string theory (Appendix~\ref{ap:StringOrbifolds}), as well as formal manipulations of the Casimir potential in the examples analyzed here (Appendix~\ref{ap:Casimir}).

\section{A General Symmetry Principle}
\label{s:SymmPple}

The purpose of this section is to present our proposal for the (minimal form of the) descending duality group of string and M-theories orbifolded by some discrete gauge subgroup. Crucially, these include geometric and/or perturbative symmetries as well as non-geometric and non-perturbative dualities.

The basic idea may be summarized in rather simple terms. An orbifold (perturbative or not) can be thought of as a quotient of a given theory by one of its discrete gauge symmetries, which thus implements some \emph{projection} within the original Hilbert space to the subspace which is neutral under the orbifold action. The latter is also typically supplemented by twisted sectors, namely states that are absent in the parent theory which in the perturbative stringy orbifolds satisfy generalized boundary conditions---i.e., those twisted by the group we quotient by. Consequently, a gauge symmetry survives the orbifold procedure if and only if the corresponding connection and the charged states are not projected out. This assumes, however, that the twisted states do not Higgs the gauge symmetry by their VEV, which one can argue for at least when the orbifold acts freely. Notice that this argument holds both for continuous symmetries, with the condition reducing there to whether the local gauge field survives, and for discrete ones, where such a gauge field is a discrete object, and not a real valued field. Moreover, since dualities are believed to be part of the gauge redundancies in quantum gravity theories, the same conclusion should equally apply to those as well.

\medskip

In what follows, we elaborate further on this derivation, making precise what part of the gauge and duality transformations---including those acting on spacetime---are preserved by the orbifold procedure. This is the content of Section~\ref{sss:NormalizerArgument}. We then illustrate the mechanism in Section~\ref{ss:IllusttrativeExamples} by analyzing various familiar examples in string theory and M-theory.

\subsection{The residual gauge symmetries}\label{sss:NormalizerArgument}

To present the argument in its most general form, we first need to clarify an important question that is easy to overlook, namely what does it means to orbifold a gauge symmetry? A working definition that captures the essence of the orbifolding prescription is as follows. We shall start with some consistent theory $\mathcal{T}$, whose gauge group (continuous or discrete) is denoted by $\mathcal{G}$. Then, we \emph{define} the orbifold of $\mathcal{T}$ by $\Gamma \subset \mathcal{G}$, a finite subgroup of the gauge group, as the procedure yielding:
\begin{itemize}
    \item An untwisted sector, which consists of the states of the parent theory that are not charged under the finite subgroup $\Gamma$.
    \item Some additional `twisted states', since the untwisted sector does not form by itself a consistent theory in general.\footnote{In the case with $\Gamma$ a freely acting geometric symmetry, the twisted sector can be constructed geometrically. For perturbative string orbifolds, these extra sectors can be obtained by adding twisted string states.}
\end{itemize}
 If such a process is possible, we call the resulting theory the orbifold of $\mathcal{T}$ by $\Gamma$, or $\mathcal{T}/\Gamma$.

\medskip

\noindent Notice that this definition is more general and should not be conflated with that of orbifold CFTs, wherein one gauges some discrete global symmetry of a parent CFT. The perturbative string orbifolds where one quotients by a discrete gauge subgroup $\Gamma$ of spacetime symmetries can in fact be described by the orbifold 2d CFT upon viewing the former as global symmetries realized on the worldsheet \cite{Dixon:1985jw,Dixon:1986jc}. We stress, however, that not every discrete gauge subgroup in spacetime arises as a perturbative global symmetry on the worldsheet theory. Nevertheless, our present discussion still applies to those cases as well. Indeed, some interesting possibilities along these lines have already been discussed in the literature. These include, for example, M-theory orbifolds and dualifolds, which have recently been argued to exist \cite{Kumar:1996zx,Dabholkar:2002sy,Hull:2004in, Baykara:2026nfe}.

\smallskip

Given this, and assuming that the previous prescription leads to a consistent theory, we readily observe that any structure of the parent theory that is not projected out by the quotient will automatically survive in the orbifold descendant. Crucially, this observation also applies to symmetries. Indeed, let us denote by $\mathcal{H}$ the subgroup of $\mathcal{G}$ that is not projected out by $\Gamma$. Naively, one would think that this condition necessarily implies that for every pair of elements $h \in \mathcal{H}$ and $\gamma \in \Gamma$, we should require that $\gamma h\gamma^{-1} = h$. However, the latter constraint is in fact stronger than what one needs in reality. The reason being that, since after the quotient has been performed $\Gamma$ acts trivially on the orbifold theory, the right-hand side above can include the action of any other element $\gamma'\in \Gamma$. Consequently, we should demand instead
\begin{equation}\label{eq:NormalizerArgument}
\gamma h \gamma^{-1} = \gamma' h \iff  h \gamma^{-1} h^{-1}=\gamma^{-1} \gamma'\,.
\end{equation}
In other words, it should be that $h \gamma^{-1} h^{-1} \in \Gamma$ for all $\gamma^{-1}\in \Gamma$, which is precisely the normalizer condition, i.e., $h \in N_{\mathcal{G}}(\Gamma)$. Notice that this includes the centralizer $C_{\mathcal{G}}(\Gamma)$, comprising all elements of the original symmetry group that commute with $\Gamma$, but it is generically larger than the latter! Furthermore, since the orbifold group $\Gamma$ acts trivially on $\mathcal{T}/\Gamma$, we are naturally led to conclude that the actual residual symmetries are captured by $N_{\mathcal{G}}(\Gamma)/\Gamma$.

\medskip

We stress that, as stated, our argument applies to gauge symmetries that are already manifest in the parent theory. However, it may well be that the orbifold theory possesses additional \emph{quantum symmetries} \cite{Vafa:1989ih} not inherited from $\mathcal{G}$, and thus typically the gauge group of the orbifolded theory $\mathcal{H}$ is larger than $N_{\mathcal{G}}(\Gamma)/\Gamma$.\footnote{For instance, orbifolding type IIB by $(-1)^{F_L}$ yields the type IIA string \cite{Sen:1996na} and by \eqref{eq:NormalizerArgument} it breaks all the $\SL(2,\Z)$ duality symmetries, together with worldsheet parity $\Omega$. The perturbative $(-1)^{F_L}$ symmetry in type IIA string theory therefore arises purely at the quantum level from the orbifold perspective.} Duality symmetries, on the other hand, can be thought of as gauge symmetries that are generically broken but that relate different presentations of the same theory at distinct points in the moduli space. For duality groups which are generated by finite order elements preserved at various points in field space (which seems to be the generic situation), such as $\SL(2,\Z)$ in type IIB string theory or the U-duality groups of M-theory discussed in Section~\ref{s:SUSYExamples}, these subgroups become unbroken gauge symmetries. It suffices to apply the above argument to obtain the residual gauge symmetries at every such point and thus we get the residual duality group upon combining all of them.

\smallskip

Another important aspect to mention concerns the relationship between the twisted states and the descending symmetries. As we will see in explicit examples below, these sectors could transform non-trivially under the gauge symmetries captured by the normalizer condition. Furthermore, twisted fields may break the symmetry spontaneously through their vacuum expectation values (VEV). This does not, however, contradict the logic we presented, since the gauge symmetry nevertheless still exists, broken or not.  In fact, it seems that the latter can be restored in all cases we know by suitably adjusting the twisted fields VEVs.

\medskip

\noindent As a consequence, we are led to the following prescription for determining a subgroup of the gauge symmetry group, $\mathcal{H}$, of the orbifolded theory:

\bigskip

\noindent\shadowbox{
\begin{minipage}{6in}
\emph{The gauge symmetry $\mathcal{H}$ of a discrete $\Gamma$-orbifold of a parent theory with gauge group $\mathcal{G}\supset\Gamma$ must contain the normalizer of $\Gamma$ inside $\mathcal{G}$, denoted by $N_{\mathcal{G}}(\Gamma)$, modulo the quotient group itself, i.e., $\mathcal{H}\supseteq N_{\mathcal{G}}(\Gamma)/\Gamma$.  Additionally, there could be charged twisted states and, when the orbifold action is not free, their VEV might break (part of) this symmetry. }
\end{minipage}}

\bigskip

This observation has multiple applications. These range from a systematic prediction of (at least a subgroup of) the duality group of non-supersymmetric string constructions obtained via orbifolds of supersymmetric ones, to the identification of new isolated critical points of M-theory compactified on Riemann-flat manifolds or Type II asymmetric orbifolds (cf.\ Sections~\ref{s:SUSYExamples} and \ref{s:NonSUSYExample}).

\subsubsection{Evidence from spacetime and the worldsheet}\label{sss:NormalizerRule}

The argument above is purely group-theoretic. Let us now see how this works in the two settings where we know exactly what we mean by $\mathcal{T}/\Gamma$, namely freely acting geometric orbifolds and perturbative orbifolds on the worldsheet. In both cases, the untwisted sector is obtained by restricting some space $\mathsf{V}$ to its $\Gamma$-invariant subspace $\mathsf{V}^\Gamma$. This implies that, for all $g\in\mathcal{G}$,
\begin{equation}\label{eq:keyidentity}
g\,\mathsf{V}^\Gamma\,=\,\mathsf{V}^{g\Gamma g^{-1}}\,,
\end{equation}
which has two immediate consequences. First, we observe that any $g\in\mathcal{G}$ maps the untwisted sector of $\mathcal{T}/\Gamma$ to that of $\mathcal{T}/(g\Gamma g^{-1})$. Therefore, whenever its action extends consistently to the twisted states, one has $\mathcal{T}/\Gamma\cong\mathcal{T}/(g\Gamma g^{-1})$. Moreover, elements in $N_{\mathcal{G}}(\Gamma)/\Gamma$ give a well-defined action on the untwisted sector, on which $\Gamma$ acts trivially, and in particular on the residual moduli space. Let us stress that elements of $\mathcal{G}$ outside the normalizer are not lost, but relate instead different presentations of the same theory. Hence, orbifold theories should be labeled by conjugacy classes of orbifold data.
 
\paragraph{The target spacetime viewpoint.} Let us assume that $\Gamma$ acts freely on some flat manifold $X$ (e.g., $\mathbb{R}^n$ or $T^n$). Orbifolding amounts to turning on a non-trivial holonomy for $\Gamma$, which acts diagonally as
\begin{equation}\label{eq:diagonal}
\gamma:\ \left(x,\phi\right)\ \longmapsto\ \left(\sigma_\gamma(x),\,\rho_\gamma\phi\right)\,,\qquad x\in X,\, \gamma\in\Gamma\,,
\end{equation}
where $\sigma$ and $\rho$ embed $\Gamma$ into the spacetime and internal gauge transformations, respectively, while $\phi$ denotes collectively the fields. Here, $\mathsf{V}$ is the configuration space of the parent theory on $X$, and $\mathsf{V}^\Gamma$ consists of the fields obeying
\begin{equation}\label{eq:twistedbc}
\phi\big(\sigma_\gamma(x)\big)=\rho_\gamma\,\phi(x)\,.
\end{equation}
When restricted to scalars, this defines the untwisted moduli space $\mathcal{M}^\Gamma\subset\mathcal{M}$. The twisted sectors, on the other hand, consist of strings or branes wrapped around loops of $X/\Gamma$ that lift to open paths in the covering space $X$.
 
Let $\mathcal{G}$ be the group of transformations realized on the fields of the parent theory on $X$, which act as $\phi'(x)=\rho_g\,\phi(\sigma_g^{-1}(x))$. These include geometric transformations, internal gauge transformations, and duality transformations acting pointwise on the fields, such as the $\SL(2,\Z)$ symmetry of type IIB string theory. An element $g\in\mathcal{G}$ maps fields satisfying \eqref{eq:twistedbc} to those obeying the conjugated boundary conditions $\phi'\big(\sigma_g\sigma_\gamma \sigma_g^{-1}(x)\big)=\rho_g\rho_\gamma \rho_g^{-1}\,\phi'(x)$. Crucially, these coincide with the original ones precisely when $g$ normalizes the diagonally embedded $\Gamma$, namely when there exists an automorphism $\alpha$ of $\Gamma$ such that
\begin{equation}\label{eq:stabilizer}
\sigma_g\,\sigma_\gamma\, \sigma_g^{-1}=\sigma_{\alpha(\gamma)}\,,\qquad \rho_g\,\rho_\gamma\, \rho_g^{-1}=\rho_{\alpha(\gamma)}\,,\qquad \forall\,\gamma\in\Gamma\,.
\end{equation}
Note that the same automorphism appears in both factors.\footnote{In the presence of fermions, $g$ must also preserve the chosen spin structure on $X/\Gamma$, see Section~\ref{sss:ScherkSchwarz}.} Since such $g$ yields a symmetry of the parent theory on $X$ that preserves \eqref{eq:twistedbc}, it must be a symmetry of the full effective theory on $X/\Gamma$, interactions and massive modes included, while elements of $\Gamma$ act trivially. In particular, the inherited massless gauge bosons---including the KK ones---are those in the identity component of the centralizer of $\Gamma$ in $\mathcal{G}$, since a constant mode of a gauge field must commute with all holonomies.\footnote{In string theory, additional massless gauge bosons may arise from twisted sectors at special points in the moduli space \cite{Dine:1988nrl}, and these are not captured by the normalizer prescription.} Conversely, under mild assumptions, every symmetry of the orbifold realized on the fields on $X/\Gamma$ lifts to an element of $N_{\mathcal{G}}(\Gamma)$. For purely geometric quotients, this reduces to standard results \cite{wolf2011spaces}, but the same logic applies to internal duality twists. What this argument does not fix are the twisted states, whose quantum numbers are typically not determined by the EFT of the parent theory alone.
 
\paragraph{The worldsheet viewpoint.} The worldsheet description fills this gap, at least perturbatively. Here $\mathcal{G}$ and $\mathsf{V}=H_{\mathcal{T}}(S^1)$ are the automorphism group and the Hilbert space of the parent CFT, respectively. The Hilbert space of the orbifold CFT is the sum over twisted sectors, labeled by the conjugacy classes $[\gamma]$ of $\Gamma$ and each projected onto the invariants of the centralizer of $\gamma$ in $\Gamma$ \cite{Dixon:1985jw,Dixon:1986jc}. The untwisted sector, $[\gamma]=1$, is the $\Gamma$-invariant part $\mathsf{V}^\Gamma$ of the parent theory. Any $n\in\mathcal{G}$ maps the $\gamma$-twisted states to the $n\gamma n^{-1}$-twisted ones, intertwining the corresponding projections. Hence, for $n\in N_{\mathcal{G}}(\Gamma)$, the untwisted sector is preserved while the twisted sectors are permuted, $[\gamma]\mapsto[n\gamma n^{-1}]$, so that $n$ acts on the \emph{full} orbifold Hilbert space. The only subtleties are phases in the twisted sectors, such as discrete torsion \cite{Vafa:1986wx,Dijkgraaf:1989pz,Tachikawa:2017gyf}. These are part of the orbifold data, like the spin structure before, which $n$ must then preserve. Importantly, this does not require $\Gamma$ to act freely, so that it also applies to orbifolds with fixed loci, and it includes dualities not realized on the covering space, such as T-dualities.

\medskip

What the worldsheet cannot address are non-perturbative states, such as D-branes, including fractional ones at fixed points \cite{Diaconescu:1997br}, as well as dualities not acting as automorphisms of a single worldsheet CFT, for instance S- and U-dualities. Orbifolds that are non-geometric and non-perturbative, for which neither description is available, are left outside the scope of these checks. They constitute the genuinely novel target of our proposal, which relies on the general argument given around \eqref{eq:NormalizerArgument} rather than on an explicit construction of the twisted sectors, which is not where the residual gauge symmetry lies anyhow.

\subsection{Non-trivial checks in string theory and M-theory}\label{ss:IllusttrativeExamples}

The discussion so far has been rather abstract, so let us now put the normalizer prescription to work. Our aim in this subsection is twofold. First, we want to test it in settings where the duality or gauge group of the orbifold theory can be cross-checked against known results in the literature. Second, these examples illustrate some of the features and general principles that will matter for the strategy of Section~\ref{s:StrategyCriticalPts}. More concretely, we show how the non-perturbative $\SL(2,\Z)$ S-duality of type IIB survives a freely acting orbifold on $S^1_{P}\times S^1_A$ (we added an extra periodic circle to make the argument simpler).
Next, we argue that the results pertaining the existence of symmetry points in non-supersymmetric Scherk-Schwarz compactifications found in \cite{Baykara:2026jzs} can be easily rederived from our perspective. We also discuss type IIB on $T^4/\Z_2$ and show that in this case the $\SL(2,\Z)$ S-duality is broken to $\Gamma^0(2)$ by the VEV of the twisted $B_{2}$-field, but the full $\SL(2,\Z)$ is realized as part of the duality group. Similarly, if instead we consider the free action $T^4\times S^1/\Z_2$ where $\Z_2$ in addition shifts the extra circle, we show why the $\SL(2,\Z)$ remains unbroken. We also argue that a similar story repeats for type 0B.

\subsubsection{Type IIB on anti-periodic $T^2$}\label{sss:IIBonT_A^2}

As a warm-up example, consider type IIB string theory compactified on $T_A^2= S_1^1\times S_2^1$ with one of its cycles---e.g., $S^1_2$---having anti-periodic boundary conditions for the fermions. Equivalently, one may obtain this theory via the $\Z_2$-orbifold 
\begin{equation}\label{eq:OrbifoldIIB}
T^2_A\;\cong\;\frac{\widetilde{T}{}^{\,2}}{(-1)^F\circ \mathsf{t}_{\vec u}}\,,
\end{equation}
where $\mathsf{t}_u$ is a half-shift along the second direction, i.e., $\vec u =(0, \tfrac12)^{\rm T}$. Crucially, the above quotient is free, such that all twisted states become massive (at least perturbatively). From the type IIB perspective, the parent 8d theory is maximal supergravity with U-duality group $\SL(3,\Z)\times\SL(2,\Z)$ (cf.\ Appendix~\ref{ap:MTheory}). It contains, in particular, a $\SL(2, \Z) \times \SL(2, \Z)$ subgroup consisting of internal S-duality transformations of type IIB, as well as large diffeomorphisms of the covering torus. Notice that both are spontaneously broken at generic points in moduli space, but can in fact be generated by finite $\Z_4$ and $\Z_6$ subgroups thereof that are preserved at certain special loci. 

\smallskip

Here, we concentrate on the non-perturbative part of the duality group, whose residual symmetries cannot be derived from a purely worldsheet perspective, as in Section~\ref{sss:NormalizerRule}. Still, we note that the $\SL(2,\Z)$ transformations of S-type act pointwise on the type IIB fields and commute with the full orbifold group $\Gamma\cong\Z_2$. Therefore, invoking the normalizer condition allows us to conclude that they should all be exactly preserved by the quotient. Interestingly, this can be readily confirmed from a dual M-theory perspective! Indeed, performing a T-duality along $S^1_1$ yields type IIA on
\begin{equation}\label{eq:OrbifoldIIA}
\frac{\widetilde{T}'^{\,2}}{(-1)^F\circ \mathsf{t}_{\vec u}}\,,\qquad \widetilde{T}'^{\,2}=S^1_{1'}\times S^1_2\,,
\end{equation}
where $S^1_{1'}$ denotes the T-dual circle. The orbifold group, however, is left untouched, since T-duality preserves both $(-1)^F$ and the momentum along $S^1_2$. Lifting this to eleven dimensions, we arrive at M-theory on
\begin{equation}\label{eq:OrbifoldMIIB}
T^3_A\;\cong\;\frac{\widetilde{T}{}^{\,3}}{(-1)^F\circ \mathsf{t}_{\vec u}}\,,\qquad \widetilde{T}{}^{\,3}=S^1_M\times S^1_{1'}\times S^1_2\,,\qquad \vec u=\big(0,0,\tfrac12\big)^{\rm T}\,,
\end{equation}
with $S^1_M$ being the M-theory circle. In this frame, the type IIB S-duality group becomes purely geometric, as it is identified with the large diffeomorphism group of the 2-torus $S^1_M \times S^1_{1'}$, whose complex structure is precisely the type IIB axio-dilaton \cite{Schwarz:1995jq,Aspinwall:1995fw}. It is thus the $\SL(2, \Z)$ subgroup of the mapping class group $\SL(3, \Z)$ of $\widetilde T^3$ that acts on the first two directions while leaving $S^1_2$ fixed, and it is obviously preserved by the $\Z_2$-quotient.\footnote{The actual duality group of the resulting 8d theory is given by $\Gamma^0_{(3)}(2)\times \Gamma^0(2)$ \cite{Baykara:2026jzs}, where each factor corresponds to a certain congruence subgroup of $\SL(3, \Z)$ and $\SL(2,\Z)$, respectively.} This illustrates a general feature of freely acting orbifolds, namely that twisted data automatically preserve the dualities which commute with $\Gamma$, even the non-geometric and non-perturbative ones.

\subsubsection{Scherk-Schwarz compactifications of M-theory}\label{sss:ScherkSchwarz}

As our second class of examples, we consider the natural generalization of the type IIB example considered above, namely Scherk-Schwarz compactifications of M-theory on an $n$-dimensional torus with anti-periodic fermions along one of its cycles \cite{Scherk:1978ta,Scherk:1979zr}. Its residual duality group has been recently determined in \cite{Baykara:2026jzs}, where the basic strategy consisted again in regarding the latter as the freely acting $\Z_2$-orbifold
\begin{equation}\label{eq:SSorbifold}
T^n_A\;\cong\;\frac{\widetilde{T}{}^{\,n}}{(-1)^F\circ \mathsf{t}_u}\,,\qquad \widetilde{T}{}^{\,n}=\R^n/\widetilde\Lambda\,,
\end{equation}
of the supersymmetric covering torus $\widetilde{T}{}^{\,n}$, where $\mathsf{t}_u$ is a fractional shift such that $2u\in \widetilde\Lambda$. The background is thus defined by the half-shift $u$ or, equivalently, the spin structure, and a duality of the maximally supersymmetric theory maps the compactification with $u$ to one with $g \cdot u$. Hence, the residual dualities must be those which preserve the spin structure. To implement this, one then combines two different duality frames. In M-theory, the mapping class group $\SL(n, \Z)$ of $\widetilde{T}{}^{\,n}$ acts on $u$ in the fundamental representation. Reducing instead on a periodic direction, one obtains type IIA on $T^{n-1}_A \cong \widetilde{T}{}^{\, n-1}/ \left( (-1)^F \circ \mathsf{t}_u\right)$, where $\mathsf{t}_u$ now acts on the bosonic Narain states $|N\rangle$, $N=(k,w)$, as $\mathsf{t}_u|N\rangle=e^{2\pi i\,u\cdot k}|N\rangle=(-1)^{2v\cdot N}|N\rangle$, with $v=(0, u)$ and $N \cdot N'=kw'+k'w$. Consequently, the T-duality group $\SO(n-1,n-1;\Z)$ also acts on $v$ via the fundamental representation. Since the two groups generate the U-duality group $\mathrm{E}_{n(n)}(\Z)$ of the parent theory (see Appendix~\ref{ap:MTheory} for details), the residual duality group of the compactification is
\begin{equation}\label{eq:SSDualityGroup}
\mathrm{E}_{n(n)}^{(v)}(\Z)= \lbrace g \in \mathrm{E}_{n(n)}(\Z)\, |\, g\cdot v\cong v\quad (\text{mod}\ 2)\rbrace\,.
\end{equation}
But this is precisely the normalizer condition! On the covering space $\R^n$, the orbifold group is $\Gamma=\langle\widetilde\Lambda,\gamma\rangle$, with $\gamma=\big((-1)^F,\mathsf{t}_u\big)$ and $\gamma^2=\mathsf{t}_{2u}\in\widetilde\Lambda$. Fermion parity is central in the fermionic lift of the duality group and the spacetime part of $\gamma$ is a translation, so that any $\widetilde A\in\SL(n,\Z)$ acts as
\begin{equation}\label{eq:SSconj}
\widetilde A\,\gamma\,\widetilde A^{-1}=\big((-1)^F,\,\mathsf{t}_{\widetilde Au}\big)\,,
\end{equation}
which lies in $\Gamma$ if and only if $\widetilde Au-u\in\widetilde\Lambda$, i.e., if and only if $\widetilde A$ preserves the spin structure. In the type II frame, $(-1)^F$ is again central and $g\,\mathsf{t}_v\,g^{-1}=\mathsf{t}_{gv}$, so that $g\in\SO(n-1,n-1;\Z)$ normalizes $\Gamma$ if and only if $gv=v$ modulo the (self-dual) Narain lattice. Combining the two frames, as anticipated at the end of Section~\ref{sss:NormalizerArgument}, the normalizer prescription reproduces \eqref{eq:SSDualityGroup}.

\subsubsection{Type IIB on $T^4/\Z_2$}\label{sss:IIBonT_^4/Z2}

Our next example is type IIB string theory compactified on $T^4/\Z_2$, namely the Kummer point of K3. In contrast with Sections~\ref{sss:IIBonT_A^2} and \ref{sss:ScherkSchwarz}, the orbifold action now has fixed points, and the corresponding twisted sectors contain massless scalars. As we will see, their vacuum expectation values spontaneously break part of the residual duality group predicted by the normalizer prescription, whereas a freely acting version of the same quotient does not suffer from this problem. We refer to Appendices~\ref{ap:MTheory} and~\ref{ap:StringOrbifolds} for our conventions regarding the duality groups of type II string theory on $T^4$ and perturbative string orbifolds, respectively.

\medskip

The parent theory is 6d $\mathcal N=(2,2)$ supergravity, whose 25 scalars parametrize
\begin{equation}\label{eq:K3ParentModuli}
\mathcal M_6=\SO(5,5;\Z)\backslash\SO(5,5;\R)/\SO(5)\times\SO(5)\,.
\end{equation}
Its U-duality group $\SO(5,5;\Z)$ is generated by the perturbative T-duality group $\SO(4,4;\Z)$ of the Narain CFT on $T^4$, together with the non-perturbative S-duality $\SL(2,\Z)_S$, which acts on the axio-dilaton $\tau=C_0+ie^{-\phi}$ by fractional linear transformations. Under the R-symmetry group $\Spin(5)_+\times\Spin(5)_-$, the moduli transform in the $(\mathbf 5,\mathbf 5)$, the gravitini in the $(\mathbf 4,\mathbf 1)^+\oplus(\mathbf 1,\mathbf 4)^-$, and the 16 graviphotons in the $(\mathbf 4,\mathbf 4)$, see Table~\ref{Table:MaximalSupergravity}. We now quotient by the inversion $\mathsf I:\vec y\mapsto-\vec y$ of $T^4$, which in the notation of Appendix~\ref{ap:StringOrbifolds} reads
\begin{equation}\label{Kummer inversion}
    \mathsf I=(\theta_L;\theta_R)=(\tfrac{1}{2},\tfrac{1}{2};\tfrac{1}{2},\tfrac{1}{2})\,,
\end{equation}
and belongs to the Narain symmetry group at every point of the moduli space. Using the embedding of $\Spin(4)_L\times\Spin(4)_R$ into the R-symmetry group derived in Appendix~\ref{ss: The embedding of Spin(4,4)}, its image is $\theta_+=(1,0)$ and $\theta_-=(0,0)$, which is nothing but
\begin{equation}\label{eq:K3InversionR}
(-1)^{F_+}\,=\,(1,0;0,0)\,\in\,\Spin(5)_+\times\Spin(5)_-\,.
\end{equation}
This has three immediate consequences. First, \eqref{eq:K3InversionR} projects out the $(\mathbf 4,\mathbf 1)^+$ gravitini, such that the orbifold preserves 16 supercharges yielding a chiral 6d $\mathcal N=(2,0)$ theory. Second, it acts as $-1$ on all 0-form charges, so that the 16 vectors are projected out, whereas it leaves the $(\mathbf 5,\mathbf 5)$ invariant and all 25 moduli survive. Third, it commutes with every element of $\SO(5,5;\Z)$, i.e., $N_{\mathcal G}(\Gamma)=\mathcal G$ for $\Gamma\cong\Z_2$. The normalizer prescription therefore predicts that the full U-duality group acts on the untwisted sector.

\medskip

The inversion has, however, 16 fixed points on $T^4$, and the full theory is type IIB on K3, whose moduli space reads \cite{Aspinwall:1994rg, Aspinwall:1995td, Aspinwall:1995zi, Aspinwall:1996mn}
\begin{equation}\label{eq:K3Moduli}
\mathcal M_{\rm K3}=\SO(5,21;\Z)\backslash\SO(5,21;\R)/\SO(5)\times\SO(21)\,.
\end{equation}
Besides the 25 untwisted moduli, this contains 80 twisted ones localized at the singularities, which near the orbifold locus are given by the periods over the 16 exceptional curves $E_a\cong\mathbb P^1$ that resolve them,
\begin{equation}\label{eq:K3TwistedPeriods}
\zeta^i_a=\int_{E_a}J^i\,,\qquad b_a=\int_{E_a}B_2\,,\qquad c_a=\int_{E_a}C_2\,,\qquad a=1,\ldots,16\,.
\end{equation}
Here, $J^i$, $i=1,2,3$, are the hyperk\"ahler forms of K3, while $b_a$ and $c_a$ are defined modulo integers, since integral shifts thereof are large gauge transformations. Crucially, the perturbative orbifold CFT does not sit at the origin of this space, but rather at \cite{Aspinwall:1993xz, Aspinwall:1994ev}
\begin{equation}\label{eq:K3OrbifoldPoint}
\zeta^i_a=0\,,\qquad b_a=\tfrac12\,,\qquad c_a=0\,.
\end{equation}
Even though the exceptional curves have vanishing volume, the half-unit of $B_2$-flux through them keeps the strings arising from D3-branes wrapped on $E_a$ at finite tension, so that the worldsheet theory is non-singular. The question is then which elements of $\SO(5,5;\Z)$, embedded in $\SO(5,21;\Z)$, leave these twisted data invariant.

\smallskip

For the perturbative T-dualities, the answer follows from the worldsheet argument of Section~\ref{sss:NormalizerRule}. Elements of $\SO(4,4;\Z)$ are automorphisms of the parent Narain CFT that commute with \eqref{Kummer inversion}, so they extend to the twisted sectors and map the perturbative orbifold locus to itself. S-duality, instead, acts on the doublet $(C_2,B_2)$, and therefore on the twisted periods, via
\begin{equation}\label{eq:K3SL2Twisted}
\begin{pmatrix}c_a\\ b_a\end{pmatrix}\ \longmapsto\ \begin{pmatrix}a&b\\ c&d\end{pmatrix}\begin{pmatrix}c_a\\ b_a\end{pmatrix}\,,\qquad \tau\ \longmapsto\ \frac{a\tau+b}{c\tau+d}\,.
\end{equation}
Consequently, \eqref{eq:K3OrbifoldPoint} is mapped to $(c_a,b_a)=(\tfrac b2,\tfrac d2)$, which coincides with the original point if and only if $b$ is even. For instance, $S:\tau\mapsto-1/\tau$ maps it to $(c_a,b_a)=(-\tfrac12,0)$, where the $B_2$-flux has been traded for $C_2$-flux. Even the shift $T:\tau\mapsto\tau+1$, which induces $C_2\mapsto C_2+B_2$, maps it to $(c_a,b_a)=(\tfrac12,\tfrac12)$. These describe the same physics, but at different points of \eqref{eq:K3Moduli}. Therefore, at the perturbative orbifold point the twisted VEVs spontaneously break
\begin{equation}\label{eq:K3SL2Breaking}
\SL(2,\Z)_S\ \longrightarrow\ \Gamma^0(2)_S=\left\lbrace\begin{pmatrix}a&b\\ c&d\end{pmatrix}\in\SL(2,\Z)\ \Big|\ b\equiv0\ ({\rm mod}\ 2)\right\rbrace\,.
\end{equation}
We stress that this does not contradict the normalizer prescription. The broken elements are still part of the gauge symmetries of the theory, but rather than fixing \eqref{eq:K3OrbifoldPoint}, they relate it to physically equivalent descriptions with different twisted fields configurations.

\smallskip

One may wonder whether a different choice of twisted data could preserve the whole of $\SL(2,\Z)_S$. Since the latter permutes transitively the three non-trivial half-periods $(\tfrac12,0)$, $(0,\tfrac12)$ and $(\tfrac12,\tfrac12)$, the only invariant choice along the orbifold locus is the conformal point
\begin{equation}\label{eq:K3ConformalPoint}
\zeta^i_a=0\,,\qquad b_a=0\,,\qquad c_a=0\,,
\end{equation}
which corresponds to the genuinely singular geometry. There, D3-branes wrapped on $E_a$ give rise to tensionless strings, such that the twisted sectors are replaced by 16 copies of the 6d $\mathcal N=(2,0)$ SCFT of type $\mathrm A_1$ \cite{Witten:1995zh}, and S-duality is restored. However, there is no worldsheet description anymore, and the survival of the T-dualities is no longer guaranteed. In fact, a generic element of $\SO(4,4;\Z)$ maps the D3-branes wrapped on $E_a$ to bound states that also carry D1- and D5-brane charges. Since any symmetry fixing \eqref{eq:K3ConformalPoint} must preserve the set of tensionless strings, such elements map the conformal point to a different one. The role of the twisted VEVs is now played by the SCFT sectors, which select a particular duality frame.

\smallskip

All in all, neither locus preserves the full $\SO(5,5;\Z)$ predicted by the normalizer, since its perturbative and non-perturbative parts survive at different points of the twisted moduli space. This illustrates the general phenomenon anticipated in Section~\ref{sss:NormalizerArgument}: the normalizer of $\Gamma$ always descends to the orbifold theory as part of its gauge redundancies, but when the action is not free, the twisted data may break part of it spontaneously.\footnote{With an eye on our main application in this work, namely the identification of isolated symmetry points (cf.\ Section~\ref{s:StrategyCriticalPts}), we should stress that this observation does not preclude the existence of such points in \eqref{eq:K3Moduli}, of which there are many. Establishing them, however, requires knowing information about the twisted sectors that goes beyond the normalizer prescription.}

\medskip

The situation changes drastically if the inversion is accompanied by a half-shift along an extra circle, namely for type IIB on
\begin{equation}\label{eq:K3FreeAction}
\frac{T^4\times S^1}{\mathsf I\circ\mathsf t_{\vec u}}\,,\qquad \vec u=\tfrac12\,\vec e_5\,,
\end{equation}
with $\vec e_5$ the generator of the lattice of $S^1$. The action is now free, and the twisted strings wind half-way around $S^1$, so that they are massive and there are no localized twisted moduli that could break the symmetries. The rotational part of the generator is again \eqref{eq:K3InversionR}, while the translation only acts on the KK momenta along $S^1$, which are inert under the duality group of the $T^4$ factor. Thus, $\SO(5,5;\Z)$ still commutes with $\Gamma$ and, as in Section~\ref{sss:IIBonT_A^2}, it remains unbroken, S-duality included.

\subsubsection{Type 0B string theory}\label{sss:0B}

Our last example is the non-supersymmetric analogue of the Kummer point discussed above. Type 0B string theory can be defined perturbatively as the orbifold $0\text{B}=\text{IIB}/(-1)^F$ \cite{Dixon:1986iz,Seiberg:1986by}, whose untwisted sector keeps the NS-NS and R-R fields of the parent theory, while the twisted sector contributes the closed-string tachyon $T$ and a second copy of R-R fields with opposite GSO projection, all odd under the quantum $\Z_2$-symmetry \cite{Vafa:1989ih}. As for the inversion $\mathsf I$ in \eqref{Kummer inversion}, the orbifold element is central, since $(-1)^F$ is the square of the central element $S^2$ of the fermionic lift $\Mp(2,\Z)$ of $\SL(2,\Z)_S$. Hence $N_{\mathcal G}(\Gamma)=\mathcal G$, and the normalizer prescription predicts that the full $\SL(2,\Z)_S$ survives as part of the gauge redundancies of type 0B, even in the absence of supersymmetry.

\medskip

At the perturbative vacuum $T=0$, however, the duality group has been argued to be only $\Gamma_0(2)=\{c\equiv0\ ({\rm mod}\ 2)\}\subset\SL(2,\Z)$ \cite{Baykara:2026gem, Kan:2026sea}, which is conjugate to $\Gamma^0(2)$ by $S$. The resolution parallels Section~\ref{sss:IIBonT_^4/Z2}. There, the twisted periods combine into $z_a=c_a-\tau\,b_a$, which by \eqref{eq:K3SL2Twisted} defines a point on the elliptic curve $E_{\tau}=\C/(\Z+\tau\Z)$ transforming via
\begin{equation}\label{eq:0BzAction}
(z,\tau)\ \longmapsto\ \left(\frac{z}{c\tau+d},\,\frac{a\tau+b}{c\tau+d}\right)\,,
\end{equation}
with the quantum symmetry acting as $z\mapsto-z$. The orbifold point \eqref{eq:K3OrbifoldPoint} sits at the half-period $z_a=-\tfrac{\tau}{2}$, whose stabilizer is $\Gamma^0(2)$, while the conformal point \eqref{eq:K3ConformalPoint} corresponds instead to $z_a=0$. Remarkably, it was conjectured in \cite{Baykara:2026gem} (see also \cite{Bergman:1999km}) that the 0B tachyon admits precisely such a description, namely as the relative position $z\in E_{\tau}$ of a pair of points, with $\SL(2,\Z)_S$ acting as in \eqref{eq:0BzAction}. The perturbative vacuum is invariant under the quantum symmetry, so it must lie in $E_{\tau}[2]=\{0,\tfrac12,\tfrac{\tau}{2},\tfrac{1+\tau}{2}\}$, and since its stabilizer is $\Gamma_0(2)$, it corresponds to the non-trivial half-period $z=\tfrac12$. In terms of $z$, the tachyon thus has a non-vanishing VEV at $T=0$, which breaks $\SL(2,\Z)_S\to\Gamma_0(2)$ spontaneously, exactly as $b_a=\tfrac12$ does for K3. The broken elements map $z=\tfrac12$ to the other two half-periods, i.e., to physically equivalent descriptions of the same theory, in agreement with the evidence in \cite{Baykara:2026gem} that $\SL(2,\Z)_S$ acts non-trivially on the tachyon VEVs.

\medskip

As in the K3 case, the only locus mapped to itself by the whole of $\SL(2,\Z)_S$ is $z=0$, where the two points coincide, and which is also invariant under the quantum symmetry. Our approach therefore singles it out as the analogue of the conformal point \eqref{eq:K3ConformalPoint}, namely the unique place where the full predicted S-duality group is restored. Since this is precisely the duality group of the parent type IIB theory, it substantiates the expectation that tachyon condensation drives type 0B back to ten-dimensional type IIB \cite{David:2001vm}. This is in line with the M-theory picture of \cite{Baykara:2026gem}, in which tachyon condensation of type 0A leads to type IIA.

\newpage

\section{Finding Isolated Symmetry Points}\label{s:StrategyCriticalPts}

The main lesson from the previous section can be summarized as follows. Consider some \emph{symmetry point} $x$ of the parent moduli space $\mathcal{M}$, defined by the property that the group $\mathcal{G}_x$ of gauge symmetries preserved at that point acts non-trivially on the linearized moduli. These include spacetime symmetries, unbroken internal ones (e.g., $\mathrm{U}(1)$ factors), as well as elements of the duality group $G$ that keep $x$ fixed
\begin{equation}\label{eq:EnhancedDuality}
G_x= \lbrace g\in G\, |\, g\cdot x =x\rbrace\,.
\end{equation}
Then, if we perform an orbifold by some discrete subgroup $\Gamma \subset \mathcal{G}_x$, the resulting theory will contain $N_{\mathcal{G}_x}(\Gamma)/\Gamma$ as part of its gauge redundancies. Therefore, if the latter acts non-trivially on the untwisted moduli, $x\in \mathcal{M}^\Gamma$ will be a symmetry point of the orbifold theory. 

We should emphasize that to be able to use the residual symmetries in order to constrain the resulting theory, it must be that those are not spontaneously broken by the twisted fields. This prompts us to focus on freely acting orbifolds, which do not suffer from this problem (see Section~\ref{sss:IIBonT_A^2} for an explicit example) at least when they are part of a family admitting a large free action \cite{Vafa:1995gm,Sen:1996na}. This is because in these cases, the fields coming from the twisted sector should be massive and would not receive a VEV.  Non-freely acting ones may also be considered, albeit they generally require additional information about twisted sectors to ensure that their expectation value does not break the gauge symmetry (cf.\ Sections~\ref{sss:IIBonT_^4/Z2} and \ref{sss:0B}). 

\medskip

Particularly relevant for us will be those symmetry points which are \emph{isolated}, meaning that no linearized scalar fluctuation around $x$ is invariant under the residual symmetry group $\mathcal{H}\supseteq N_{\mathcal{G}}(\Gamma)/\Gamma$. The reason being that their existence imposes non-trivial selection rules on physical observables and operators in the orbifold theory near that point. For instance, in theories with no supersymmetry---or minimally supersymmetric ones in 4d---a scalar potential $V$ will typically be generated and it can receive a plethora of quantum corrections. However, if $x$ is an isolated symmetry point then $V$ must be critical there, as a consequence of gauge invariance \cite{Ginsparg:1986wr} (see also \cite{Palais1979}). This property has been exploited in the past to obtain critical points in 4d $\mathcal{N}=1$ theories \cite{Chen:2025rkb} (see also \cite{Grimm:2024fip,Mohseni:2025tig}) and Scherk-Schwarz compactifications of M-theory in various dimensions \cite{Baykara:2026jzs}. Crucially, the symmetry points thus obtained arise in the deep interior of the moduli space, yet their criticality is stable under quantum corrections by symmetry.  It should be kept in mind that even though our arguments establish vacua at isolated symmetry points, this does not mean that the vacua thus obtained are isolated.  Indeed, they could be (and in supersymmetric cases often are) part of a family of vacua.

\smallskip

Interestingly, the virtues of isolated symmetry points extend to theories that have no potential generated even at the quantum level. These include constructions which preserve 8 supercharges or more. There, symmetry arguments like the ones presented here can be used to constrain other physical quantities which might receive quantum corrections, like higher-derivative operators \cite{Obers:1999um}. Since their moduli dependence captures important information about UV scales in the theory, such as tower and species cut-offs \cite{vandeHeisteeg:2022btw,vandeHeisteeg:2023ubh,vandeHeisteeg:2023dlw,Castellano:2023aum,Castellano:2024bna,Calderon-Infante:2025ldq}, these must also be critical at isolated symmetry points, which thus provide natural candidates for scenarios where the mass gaps are maximized, as precisely occurs in the desert scenario \cite{Long:2021jlv}.

\medskip

Strictly speaking, the critical behaviour enforced by the symmetries of the orbifold that are inherited from the parent theory only holds for the scalars in the untwisted sector, i.e., $\mathcal{M}^\Gamma \subset \mathcal{M}$. However, as is well known, additional scalars may arise as part of the twisted states, and might even be tachyonic \cite{Font:2002pq}. Therefore, to actually claim that the symmetry point of interest is critical, no tadpoles for the twisted scalars can be generated there. This is guaranteed whenever they transform without singlets under some exact symmetry arising at the fixed loci, which is then part of $\mathcal{H}$ even if it is not contained in $N_{\mathcal{G}}(\Gamma)/\Gamma$. Notably, for perturbative string orbifolds by abelian groups this is exactly what happens, since all twisted states are charged under the quantum symmetry $\hat Q$ \cite{Vafa:1989ih}, which forbids their one-point functions to all orders in perturbation theory. This conclusion persists even if the critical point arises at strong coupling, for abelian orbifolds of maximally supersymmetric theories, provided that $\hat Q$ remains exact, as required for its gauging to retrieve the parent description. Indeed, any additional massless scalar neutral under $\hat Q$ would survive such gauging, and would thus appear in the maximally supersymmetric parent, where such states are known to be absent. In the case of geometric orbifolds obtained from M-/F-theory constructions with fixed points, the twisted sectors sometimes exhibit gauge symmetries which distinguish the origin of the twisted field space (such as ADE quotients of M-theory), or support conformal field theories.  In such cases, the conformal symmetry of the twisted sector localized at fixed points is what distinguishes the symmetry loci.  Giving VEVs to fields in the twisted sector which destroys CFT point would break the local conformal symmetry.  Finally, for all other cases, additional arguments are needed to distinguish the origin of the twisted sector scalar field space.

\subsection{The basic strategy}

Let us start by making the following observation. Suppose the linearized moduli $\phi^i$ at the symmetric point $x\in \mathcal{M}^{\mathcal{G}_x}$ of a given theory transform in some representation $R= \bigoplus_{i=1,\ldots,k} R_i$ of $\mathcal{G}_x$, with $R_i$ being irreducible. Assume that we orbifold the theory by some discrete subgroup $\Gamma \subset \mathcal{G}_x$, such that only scalar directions transforming trivially under $\Gamma$ survive as classically massless fields. These transform under $\mathcal{N}_{\mathcal{G}_x}(\Gamma)$ via $R^\Gamma$. Then, a sufficient condition for $x$ being an isolated symmetry point of $\mathcal{M}^\Gamma$ is that $R^\Gamma$ contains no singlets under $\mathcal{N}_{\mathcal{G}_x}(\Gamma)/\Gamma$, which occurs if and only if the original $R$ has no trivial representation of $\mathcal{N}_{\mathcal{G}_x}(\Gamma)$. Intuitively, this asks that the moduli of the parent theory are either projected out or kept but with non-trivial charge under the residual symmetry group. 

\medskip

Given this observation, our explicit strategy for finding isolated symmetry points in the string and M-theory landscape is the following:

\begin{itemize}
    \item Since $\mathcal{N}_{\mathcal{G}_x}(\Gamma)$ is a subgroup of $\mathcal{G}_x$, for the former to charge all moduli we need $x$ to be an isolated symmetry point already in the parent theory.

    \item Given an isolated symmetry point of the parent theory, we scan over all possible subgroups $\Gamma \subset \mathcal{G}_x$ such that $R$ contains no $N_{\mathcal{G}_x}(\Gamma)$-invariant direction.

    \item Finally, we check that the orbifold exists as a consistent theory and that no tadpoles involving the twisted scalars can arise at $x$.
\end{itemize}

We stress that this procedure can only identify isolated symmetry points that survive the orbifold construction. However, given that the residual gauge symmetries might be larger than the normalizer, it is perfectly possible that new symmetry points arise in the quotient theory which were not so in the parent description. Hence, the normalizer prescription provides a sufficient but not necessary condition for obtaining (isolated) symmetry points.

\medskip

In the following sections, we will implement this strategy in a systematic way to find new isolated symmetry points in string and M-theory constructions in diverse dimensions and with different amounts of supersymmetry. We first consider supersymmetric examples in Section~\ref{s:SUSYExamples}, and subsequently turn to non-supersymmetric ones in Section~\ref{s:NonSUSYExample}.

\section{Supersymmetric Isolated Symmetry Points}
\label{s:SUSYExamples}

In this section, we apply the strategy of Section~\ref{s:StrategyCriticalPts} to supersymmetric theories. Even though no scalar potential is generated when enough supercharges are preserved, isolated symmetry points remain interesting for several reasons. First, they constrain the moduli dependence of any quantity that receives quantum corrections, such as higher-derivative couplings, which must be critical there (cf.\ Section~\ref{s:StrategyCriticalPts}). Second, in 4d $\mathcal N=1$ theories a superpotential can, in principle, be generated, and the residual symmetries may force both $W$ and $\mathrm D_\ell W$ to vanish (cf.\ Appendix~\ref{ap:MTheory}). Finally, the isolated symmetry points of maximal supergravity provide the starting point of many of the orbifold constructions considered in this work, including the non-supersymmetric ones of Section~\ref{s:NonSUSYExample}.

\smallskip

The discussion is organized according to the parent theory. In Section~\ref{ss:MaximalSugra}, we describe isolated symmetry points of toroidal compactifications of M-theory, namely of maximal supergravity in $4\leq d\leq8$. We then construct examples with fewer supercharges from freely acting M-theory orbifolds (Section~\ref{ss:MThyOrbifolds}), perturbative type II orbifolds (Section~\ref{ss:IIBOrbifolds}), perturbative heterotic orbifolds (Section~\ref{ss:heteroticOrbifolds}), and F-theory orbifolds (Section~\ref{ss:FthyOrbifolds}). Altogether, we find isolated symmetry points with 32 supercharges in $4\leq d\leq8$, with 16 in $d=6\,,4$, with 8 in $4\leq d\leq6$, and with 4 in $d=4$; see Table~\ref{Table:SUSYExamples}.

\begin{table}[t!]
    \centering
    \renewcommand{\arraystretch}{1.15}
    \begin{tabular}{|c|c|c|c|c|}
    \hline
    $d$ & SUSY & supercharges & construction & Section\\
    \hline
    $8$ & maximal & $32$ & M-theory on $T^3$ (6 points) & \ref{ss:d=8}\\
    $7$ & maximal & $32$ & M-theory on $T^4$ (7 points) & \ref{ss:d=7}\\
    $6$ & $\mathcal N=(2,2)$ & $32$ & M-theory on $T^5$ (24 points) & \ref{ss:d=6}\\
    $6$ & $\mathcal N=(2,0)$ & 16 & Type IIB on $T^4/\Z_2$ & \ref{ss:IIBOrbifolds}\\
    $6$ & $\mathcal N=(1,0)$ & $8$ & F-theory on $(T^2_{\mathrm A_2}\times T^2_{\mathrm A_2}\times T^2_{\tau_S=\omega})/(\Z_3\times\Z_3)^{\,\dagger}$ & \ref{ss:FthyOrbifolds}\\
    $5$ & maximal & $32$ & M-theory on $T^6$ (34 points) & \ref{ss:d=5}\\
    $5$ & $\mathcal N=1$ & $8$ & M-theory on $T^6/\Z_2\times\Z_2$ & \ref{ss:FreeSusyMThyOrbifold}\\
    $4$ & $\mathcal N=8$ & $32$ & M-theory on $T^7$ (128 points) & \ref{ss:d=4}\\
    $4$ & $\mathcal N=4$ & $16$ & Heterotic on $T^6$ & \ref{ss:heteroticOrbifolds}\\
    $4$ & $\mathcal N=2$ & $8$ & Type IIB on $T^6/\Z_2\times\Z_2$ & \ref{ss:IIBOrbifolds}\\
        $4$ & $\mathcal N=1$ & $4$ & M-theory on $T^7/\Z_2\times\Z_2\times\Z_2$ & \ref{ss:4dN=1MThyOrbifold}\\
    $4$ & $\mathcal N=1$ & $4$ & Heterotic on $T^6/\Z_2\times\Z_2$ & \ref{ss:heteroticOrbifolds}\\

     $4$ & $\mathcal N=1$ & $4$ & Asymmetric $\Z_3$ orbifold of type IIB on $T^6$$^{\,\dagger}$ & \ref{ss:IIBOrbifolds}\\
    \hline
    \end{tabular}
    \caption{Summary of the supersymmetric isolated symmetry points discussed in this section, ordered by the spacetime dimension $d$ of the resulting theory. For each of them, we display the amount of supersymmetry preserved, together with the corresponding string or M-theory construction and the section where it is analyzed. For maximal supergravity, we indicate the number of isolated symmetry points found on the slices of moduli space described in Section~\ref{ss:MaximalSugra}.  Entries marked with $\dagger$ are obifolds with fixed points, and hence we need to further assume that the relevant non-geometric $\SL(2,\Z)$ factor is not spontaneously broken by the twisted data, cf.\ Section~\ref{sss:IIBonT_^4/Z2}.}
    \label{Table:SUSYExamples}
\end{table}

\subsection{Maximally supersymmetric examples}\label{ss:MaximalSugra}

Let us start with toroidal compactifications of M-theory, whose low energy limit is maximal supergravity in $d=11-n$ dimensions. As reviewed in Appendix~\ref{ap:MTheory}, the moduli space reads
\begin{equation}\label{eq:MaxSugraModuli}
\mathcal M_d=\E_{n(n)}(\Z)\backslash\E_{n(n)}(\R)/H_n\,,
\end{equation}
with $H_n$ the R-symmetry group, into which the stabilizer $G_x\subset\E_{n(n)}(\Z)$ of any point $x$ embeds. This determines how $G_x$ acts on the linearized moduli and on the gravitini, see Table~\ref{Table:MaximalSupergravity}. These theories are the parents of most of the orbifolds considered in this work, and their isolated symmetry points are the natural starting point of our strategy. As explained in Section~\ref{s:StrategyCriticalPts}, a symmetry point that is not isolated in the parent theory cannot become isolated in its orbifolds, at least as far as the inherited symmetries are concerned. For $d=8$ and $d=7$, the isolated symmetry points of \eqref{eq:MaxSugraModuli} have been classified in \cite{Baykara:2026jzs}. For $d\leq6$, the structure of $\E_{n(n)}(\Z)$ makes a complete classification harder, and we construct instead large families of them based on the following observation.

\smallskip

Suppose that $\E_{n(n)}$ contains a subgroup $G\times\SL(2)^k$, each $\SL(2)$ factor acting by fractional linear transformations on a complex modulus $\tau_a$, $a=1,\ldots,k$. Suppose moreover that every linearized modulus which is not tangent to $G/K$, with $K\subset G$ maximally compact, carries non-zero charge under at least one of the $\SO(2)_a\subset H_n$. At $\tau_a=i$ and $\tau_a=\omega := e^{2\pi i/3}$, the stabilizer of $\tau_a$ in $\SL(2,\Z)_a$ is $\Z_4=\langle S\rangle$ and $\Z_6=\langle ST\rangle$, respectively. These act on a field of charge $q$ under $\SO(2)_a$ by a phase $e^{iq\theta}$, with $\theta=\tfrac\pi2$ and $\theta=\tfrac\pi3$, which is non-trivial for $q=\pm1,\pm2$. Consequently, a point with all $\tau_a\in\{i,\omega\}$ is an isolated symmetry point as soon as its stabilizer in $G(\Z)$ charges all moduli of $G/K$. In all cases of interest, $G(\Z)\backslash G/K$ parametrizes the shape of some lattice $\Lambda$, and the problem reduces to finding \emph{irreducibly symmetric} lattices, namely those whose orientation-preserving automorphism group $\mathrm{Aut}^+(\Lambda)$ acts irreducibly on the ambient space \cite{Baykara:2026jzs}.\footnote{By Schur's lemma, the only $\mathrm{Aut}^+(\Lambda)$-invariant symmetric bilinear forms are then proportional to the metric, i.e., they correspond to the overall volume. Hence, no shape modulus is neutral.} We now discuss each dimension in turn. For $d\leq6$, we count points on the corresponding slices of moduli space, some of which may be related by dualities outside $G\times\SL(2)^k$.

\subsubsection{$d=8$}\label{ss:d=8}

For M-theory on $T^3$, both the U-duality group $\SL(3,\Z)\times\SL(2,\Z)$ and the moduli space factorize,
\begin{equation}\label{eq:MaxSugra8dModuli}
\mathcal M_8=\SL(3,\Z)\backslash\SL(3,\R)/\SO(3)\,\times\,\SL(2,\Z)\backslash\SL(2,\R)/\SO(2)\,.
\end{equation}
The first factor parametrizes the shape of $T^3$, on which $\SL(3,\Z)$ acts as its mapping class group, whereas the second one corresponds to the axio-volume $\tau=C_{123}+i\,\mathcal V_{T^3}$ (cf.\ \eqref{eq:HWTau}). Correspondingly, the moduli transform as $\mathbf 5_0\oplus\mathbf 1_{\pm2}$ under $\SO(3)\times\SO(2)$, and the stabilizer of any point factorizes as well. Isolated symmetry points are therefore products of an irreducibly symmetric rank-3 lattice with $\tau\in\{i,\omega\}$.\footnote{The axio-volume symmetry points can also be understood in terms of irreducibly symmetric lattices of rank 2, namely $\mathrm{A}_1^2$ and $\mathrm{A}_2$, respectively.} The former are the three cubic Bravais lattices, i.e., the simple, face-centered and body-centered cubic lattices $\mathrm A_1^3$, $\mathrm A_3$ and $\mathrm A_3^*$, all of which have $\mathrm{Aut}^+(\Lambda)\cong S_4$, the rotation group of the cube. This leads to the six isolated symmetry points of Table~\ref{Table:MaxSugra8d}, which exhaust those of 8d maximal supergravity \cite{Baykara:2026jzs}.

\begin{table}[t]
\centering
\renewcommand{\arraystretch}{1.15}
\begin{tabular}{|c|c|c|}
\hline
$\Lambda_{T^3}$ & $\tau=i$ & $\tau=\omega$\\
\hline
$\mathrm A_1^3$ & $S_4\times\Z_4$ & $S_4\times\Z_6$\\
$\mathrm A_3$ & $S_4\times\Z_4$ & $S_4\times\Z_6$\\
$\mathrm A_3^*$ & $S_4\times\Z_4$ & $S_4\times\Z_6$\\
\hline
\end{tabular}
\caption{The six isolated symmetry points of 8d maximal supergravity, labeled by the lattice $\Lambda_{T^3}$ of the 3-torus and the value of the axio-volume $\tau$. The entries display the corresponding stabilizers $\mathrm{Aut}^+(\Lambda_{T^3})\times\Z_{4,6}$, where $\mathrm{Aut}^+(\Lambda_{T^3})\cong S_4$ in all three cases.}
\label{Table:MaxSugra8d}
\end{table}

\subsubsection{$d=7$}\label{ss:d=7}

For M-theory on $T^4$, the U-duality group is $\SL(5,\Z)$, and
\begin{equation}\label{eq:MaxSugra7dModuli}
\mathcal M_7=\SL(5,\Z)\backslash\SL(5,\R)/\SO(5)\,,
\end{equation}
which combines the metric and the 3-form axions on $T^4$ into the shape of a unit-volume rank-5 lattice, with the 14 moduli transforming as the traceless symmetric tensor of $\SO(5)$. Isolated symmetry points thus correspond to irreducibly symmetric lattices of rank 5, which were classified in \cite{10.1098/rspa.1988.0095}. There are seven of them, falling into two families (see Table~\ref{Table:MaxSugraLattices}). The first family consists of $\mathrm A_1^5$, $\mathrm D_5$ and $\mathrm D_5^*$, with the rotation subgroup of the hyperoctahedral group as symmetry. The second comprises $\mathrm A_5$, $\mathrm A_5^*$ and the two intermediate lattices $\mathrm A_5\subset\mathrm A_5^{+k}\subset\mathrm A_5^*$ of index $k=2,3$ over $\mathrm A_5$, with symmetry $S_6$.

\subsubsection{$d=6$}\label{ss:d=6}

Type II string theory on $T^4$ has U-duality group $\SO(5,5;\Z)$ and moduli space
\begin{equation}\label{eq:MaxSugra6dModuli}
\mathcal M_6=\SO(5,5;\Z)\backslash\SO(5,5;\R)/\SO(5)\times\SO(5)\,,
\end{equation}
which is formally the moduli space of an even self-dual lattice of signature $(5,5)$. Isolated symmetry points therefore correspond to irreducibly symmetric $(5,5)$ Narain lattices, a large class of which can be obtained by gluing and quasicrystalline constructions \cite{Baykara:2026jzs}. Here, we present an alternative construction, which will be useful for the F-theory orbifolds of Section~\ref{ss:FthyOrbifolds}. In type IIB variables, consider the slice $B_{ij}=C_{ij}=0$,
\begin{equation}\label{Eq: F-theory moduli}
\frac{\SL(4,\R)}{\SO(4)}\times\frac{\SL(2,\R)_S}{\SO(2)_S}\times\frac{\SL(2,\R)_\rho}{\SO(2)_\rho}\subset\widehat{\mathcal M}_6\,,
\end{equation}
on which the commuting duality subgroup $\SL(4,\Z)\times\SL(2,\Z)_S\times\SL(2,\Z)_\rho$ acts. The first factor parametrizes the shape of $T^4$, while the other two correspond to the axio-dilaton and the axio-volume,
\begin{equation}\label{eq:MaxSugra6dTaus}
\tau_S=C_0+ie^{-\phi}\,,\qquad \tau_\rho=C_{1234}+i\,\mathcal V_{T^4}\,.
\end{equation}
From the F-theory perspective, $\SL(4,\Z)\times\SL(2,\Z)_S$ is the fibre-preserving mapping class group of $T^4\times T^2_{\tau_S}$. Under $\SO(4)\times\SO(2)_S\times\SO(2)_\rho$, with $\SO(4)\cong(\SU(2)\times\SU(2))/\Z_2$, the 25 moduli decompose as
\begin{equation}\label{Eq: F theory moduli representation}
(\mathbf 3,\mathbf 3)_{0,0}\oplus(\mathbf 3,\mathbf 1)_{\pm1,\pm1}\oplus(\mathbf 1,\mathbf 3)_{\pm1,\mp1}\oplus(\mathbf 1,\mathbf 1)_{\pm2,0}\oplus(\mathbf 1,\mathbf 1)_{0,\pm2}\,.
\end{equation}
Here, the first term contains the 9 shape moduli of $T^4$, and the next two describe the 12 axions $B_{ij}$ and $C_{ij}$, which split into their self-dual and anti-self-dual parts. Hence, at $\tau_S,\tau_\rho\in\{i,\omega\}$, only the shape moduli remain neutral under $\SL(2,\Z)_S\times\SL(2,\Z)_\rho$. Isolated symmetry points then arise whenever $T^4$ sits at an irreducibly symmetric rank-4 lattice. There are six of these \cite{10.1098/rspa.1988.0095}, collected in Table~\ref{Table:MaxSugraLattices}. They yield 24 isolated symmetry points of 6d maximal supergravity, besides those of the Narain construction.

\begin{table}[t]
\centering
\renewcommand{\arraystretch}{1.15}
\begin{tabular}{|c|c|}
\hline
\multicolumn{2}{|c|}{rank 5 ($d=7$)}\\
\hline
$\Lambda$ & $\mathrm{Aut}^+(\Lambda)$\\
\hline
$\mathrm A_1^5,\ \mathrm D_5,\ \mathrm D_5^*$ & $\Z_2^4\rtimes S_5$\\
$\mathrm A_5,\ \mathrm A_5^*,\ \mathrm A_5^{+2},\ \mathrm A_5^{+3}$ & $S_6$\\
\hline
\end{tabular}
\qquad
\begin{tabular}{|c|c|}
\hline
\multicolumn{2}{|c|}{rank 4 ($d=6$)}\\
\hline
$\Lambda$ & $\mathrm{Aut}^+(\Lambda)$\\
\hline
$\mathrm A_1^4$ & $\Z_2^3\rtimes S_4$\\
$\mathrm D_4\cong\mathrm F_4$ & $W^+(\mathrm F_4)$\\
$\mathrm A_4,\ \mathrm A_4^*$ & $\mathrm{Alt}(5)\times\Z_2$\\
$\mathrm A_2\oplus\mathrm A_2$ & $(\Z_6\times\Z_6)\rtimes(S_2\times\Z_2)$\\
$\mathrm A_2\otimes\mathrm A_2$ & $(D_6\times D_6)/\Z_2$\\
\hline
\end{tabular}
\caption{Irreducibly symmetric lattices of rank 5 and 4 \cite{10.1098/rspa.1988.0095}, together with their orientation-preserving automorphism groups. The former give the seven isolated symmetry points of 7d maximal supergravity, whereas each of the latter yields four isolated symmetry points of 6d maximal supergravity, with $\tau_S,\tau_\rho\in\{i,\omega\}$. Here, $D_6$ is the dihedral group of order 12 and $W^+(\mathrm F_4)$ the rotation subgroup of the Weyl group of $\mathrm F_4$.}
\label{Table:MaxSugraLattices}
\end{table}

\subsubsection{$d=5$}\label{ss:d=5}

For M-theory on $T^6$, the moduli space is
\begin{equation}\label{eq:MaxSugra5dModuli}
\mathcal M_5=\E_{6(6)}(\Z)\backslash\E_{6(6)}(\R)/\mathrm{USp}(8)\,.
\end{equation}
Although its isolated symmetry points are harder to classify, a large family of them follows from the maximal subgroup \cite{Hohm:2013pua}
\begin{equation}\label{eq:E6SL6SL2}
\E_{6(6)}\,\supset\,\SL(6,\R)\times\SL(2,\R)\,,
\end{equation}
under which the charges decompose as $\mathbf{27}=(\mathbf{15},\mathbf 1)\oplus(\bar{\mathbf 6},\mathbf 2)$.\footnote{The $\SL(2,\Z)$ factor is purely non-geometric, since it exchanges KK momenta with wrapped M5-branes.} The corresponding slice of moduli space is defined by $C_{ijk}=0$. It consists of the shape moduli of $T^6$, on which $\SL(6,\Z)$ acts as the mapping class group, together with the axio-volume
\begin{equation}\label{eq:MaxSugra5dTau}
\tau=C_{123456}+i\,\mathcal V_{T^6}\,,
\end{equation}
on which $\SL(2,\Z)$ acts by fractional linear transformations. Under $\SO(6)\times\SO(2)\subset\mathrm{USp}(8)$, the moduli decompose as
\begin{equation}\label{eq:MaxSugra5dDecomposition}
\mathbf{42}=\mathbf{20}_0\oplus\mathbf{10}_{+1}\oplus\overline{\mathbf{10}}_{-1}\oplus\mathbf 1_{\pm2}\,,
\end{equation}
where $\mathbf{20}_0$ are the shape moduli and $\mathbf{10}_{+1}\oplus\overline{\mathbf{10}}_{-1}$ the 3-form axions. At $\tau\in\{i,\omega\}$, only the shape moduli are neutral, so that the problem reduces once again to irreducibly symmetric lattices, now of rank 6. These fall into 17 isomorphism classes,\footnote{See Table 1 in \cite{10.1098/rspa.1988.0095}.} and therefore yield 34 isolated symmetry points.

\subsubsection{$d=4$}\label{ss:d=4}

Finally, the moduli space of 4d maximal supergravity reads
\begin{equation}\label{eq:MaxSugra4dModuli}
\mathcal M_4=\E_{7(7)}(\Z)\backslash\E_{7(7)}(\R)/\SU(8)\,.
\end{equation}
In this case, the relevant structure is best displayed in type IIB string theory on $T^6$, whose T-duality group commutes with an $\SL(2)$ factor inside $\E_{7(7)}$ \cite{Sen:1995ff,Aldazabal:2010ef},
\begin{equation}\label{eq:MaxSugra4dSubgroup}
\SO(6,6; \R)\times\SL(2, \R)\subset\E_{7(7)}(\R)\,,\qquad \SO(6,6;\Z)\times\SL(2,\Z)\subseteq\E_{7(7)}(\Z)\,.
\end{equation}
The corresponding slice of moduli space is obtained by setting all R-R axions to zero. It consists of the Narain moduli of $T^6$ together with the 4d NS axio-dilaton
\begin{equation}\label{eq:MaxSugra4dTau}
\tau_{\rm NS}=B_{123456}+ie^{-2\phi}\,\mathcal V_{T^6}\,,
\end{equation}
where $B_{123456}$ is the internal component of the NS-NS 6-form, dual to $B_2$ in four dimensions. Under $\SO(6)\times\SO(6)\times\SO(2)\subset\SU(8)$, the moduli decompose as
\begin{equation}\label{eq:MaxSugra4dDecomposition}
\mathbf{70}=(\mathbf 6,\mathbf 6)_0\oplus(\mathbf 4,\bar{\mathbf 4})_{+1}\oplus(\bar{\mathbf 4},\mathbf 4)_{-1}\oplus(\mathbf 1,\mathbf 1)_{\pm2}\,,
\end{equation}
with $(\mathbf 6,\mathbf 6)_0$ the Narain moduli and $(\mathbf 4,\bar{\mathbf 4})_{+1}\oplus(\bar{\mathbf 4},\mathbf 4)_{-1}$ the R-R scalars. At $\tau_{\rm NS}\in\{i,\omega\}$, we are thus left with finding irreducibly symmetric Narain lattices of signature $(6,6)$. We will use this fact in the discussion of the 4d type IIB orbifolds in Section~\ref{sss:4dtypeIIBorbifolds}.

\smallskip

A simple family is obtained by taking $T^6=T^2_1\times T^2_2\times T^2_3$ with vanishing mixed components of the metric and $B$-field, i.e., $\Gamma^{6,6}=\Gamma^{2,2}_1\oplus\Gamma^{2,2}_2\oplus\Gamma^{2,2}_3$. Each factor is parametrized by its K\"ahler and complex structures $T_k$ and $U_k$, via $\SO(2,2)\cong(\SL(2)_{T_k}\times\SL(2)_{U_k})/\Z_2$, so that one obtains the slice
\begin{equation}\label{eq:MaxSugra4dSTU}
\left(\frac{\SL(2,\R)}{\SO(2)}\right)^7\subset\frac{\E_{7(7)}(\R)}{\SU(8)}\,,
\end{equation}
analogous to the one of \eqref{eq:E7SL2to7}. For $T_k,U_k\in\{i,\omega\}$, the corresponding stabilizers act on each $\Gamma^{2,2}_k$ as independent left- and right-moving rotations. These charge the diagonal Narain moduli $\delta T_k$ and $\delta U_k$, as well as the 24 off-diagonal ones, which transform as bifundamentals of the left- and right-moving rotations of different factors. Altogether, choosing each of the seven moduli at $i$ or $\omega$ yields $2^7=128$ isolated symmetry points on this slice.

\subsection{Examples from M-theory}
\label{ss:MThyOrbifolds}

In this section, we construct isolated symmetry points $x$ of M-theory on a Calabi--Yau threefold and on a $\mathrm{G}_2$ manifold. The resulting 5d and 4d theories preserve 8 and 4 supercharges, respectively, and in both cases the unbroken gauge subgroup $\mathcal{H}_x$ at that point acts on its tangent space without invariant directions. We restrict ourselves to freely acting orbifolds.

\subsubsection{M-theory on $T^6/\Z_2\times \Z_2$}\label{ss:FreeSusyMThyOrbifold}

Consider M-theory on $\R^{1,4}\times T^6$, with $T^6=T^2\times T^2\times T^2= \R^6/\Lambda$ and $\Lambda=\Lambda_1 \oplus \Lambda_2 \oplus \Lambda_3$. We choose a basis of $\Lambda$ adapted to the three elliptic curves, such that $\Lambda_k$ is generated by $\vec e_k$ and $\vec e_{k+3}$, $k=1,2,3$. The parent theory is the 5d maximal supergravity of Section~\ref{ss:d=5}, and we will use the commuting subgroups $\SL(6,\Z)\times\SL(2,\Z)_{\mathcal V}\subset\E_{6(6)}(\Z)$ introduced therein, where $\SL(2,\Z)_{\mathcal V}$ acts on the axio-volume $\tau$ of \eqref{eq:MaxSugra5dTau}. Including also the gauge transformations of the 27 vectors, the symmetry group of the parent theory contains
\begin{equation}\label{eq:5dMThyGaugeGroup}
\mathrm{U}(1)^{27}\rtimes \mathrm{E}_{6(6)}(\Z)\, ,\qquad \mathrm{E}_{6(6)}(\Z) \supset \SL(6,\Z)\times\SL(2,\Z)_{\mathcal{V}}\, .
\end{equation}
In principle, one could also consider orientation-reversing elements of $\GL(6, \Z)$ accompanied by $C_3 \to -C_3$ \cite{Witten:2016cio}, but we will not need them for our purposes here.

\medskip

As discussed in Section~\ref{s:StrategyCriticalPts}, we concentrate on freely acting orbifolds. To preserve some amount of supersymmetry in 5d we need the resulting space to be Calabi--Yau. This can be achieved upon taking $T^6/\Gamma$ with holonomy lying in $\SU(3)$. The simplest such example is given by $\Z_2\times \Z_2$.\footnote{This, in turn, leads to a Calabi--Yau threefold that is also Riemann-flat (cf.\ Section~\ref{sss:RFMs}).} Thus, we take $T^6= T_1^2 \times T_2^2 \times T_3^2$, with $T^2_k= \C/\Lambda_k$, $\Lambda_k= \Z \oplus U_k \Z$, and $U_k= U_{k,1}+i U_{k, 2}$ denotes the complex structure of $T^2_k$. The orbifold group $\Gamma= \Z_2 \times \Z_2$ is generated, using complex coordinates $z_i$, by \cite{HashimotoKanazawa:2016}
\begin{equation}\label{eq:FlatCY3G}
\begin{aligned}
g_1&:\ (z_1,z_2,z_3)\ \longmapsto \left(z_1+U_1/2,\,-z_2,\,-z_3+U_3/2 \right)\,,\\
g_2&:\ (z_1,z_2,z_3)\ \longmapsto \left(-z_1+U_1/2,\,z_2+U_2/2,\,-z_3\right)\,,
\end{aligned}
\end{equation}
which include half-shifts along different torus directions. The product of the two generators reads, up to lattice translations,
\begin{equation}
g_3:=\,g_1g_2:\ (z_1,z_2,z_3)\ \longmapsto\ \left(-z_1,\,-z_2+U_2/2,\,z_3+U_3/2\right)\,.
\end{equation}
Note that this pattern is invariant under cyclic permutations of the three elliptic curves, which will be important below. The holonomy group is given by $\Phi=\{\mathbbm{1},R_1,R_2,R_3\} \subset \SU(3)$, where
\begin{equation}\label{eq:FlatCY3P}
R_1={\rm diag}(1,-1,-1)\,,\qquad R_2={\rm diag}(-1,1,-1)\,,\qquad R_3={\rm diag}(-1,-1,1)\,,
\end{equation}
in complex notation, and it is not strictly contained in any $\SU(2)$. Concerning the moduli, $\Phi$-invariance forces the metric to be block diagonal, leaving nine geometric scalars, namely the three areas $t^k$ and the three complex structures $U_k$. Additionally, we obtain nine axions from $C_3$ reduced on the eight 3-forms $dz_1^{(\pm)}\wedge dz_2^{(\pm)}\wedge dz_3^{(\pm)}$, with $dz^{(+)}=dz$ and $dz^{(-)}=d\bar z$, together with $C_{123456}$ in \eqref{eq:MaxSugra5dTau}, which pairs again with the overall threefold volume.

\smallskip

To determine the exact amount of supersymmetry preserved, we need to specify a choice of spin structure in $T^6/\Z_2\times \Z_2$. Thus, lifting each $g_k$ to some element in $\Spin(6)\cong \mathrm{SU}(4)$ and labeling internal spinors by their weights $(q_1,q_2,q_3)\in\{\pm\frac12\}^3$---on which a rotation by angles $(\varphi_1,\varphi_2,\varphi_3)$ acts as $e^{i\sum_k\varphi_kq_k}$---we may take, without loss of generality,
\begin{equation}\label{eq:FlatCY3Lifts}
	\varepsilon(g_k)= \mathsf s_k\, ,\qquad \mathsf s_k=e^{i\pi(q_{k+1}-q_{k+2})}\, ,
\end{equation}
with indices defined mod 3. The angles above were chosen to sum to zero and, since $q_i-q_j\in \Z$, they satisfy $\mathsf s_1 \mathsf s_2=\mathsf s_3$, $\mathsf s_k^2=1$. Notice that this forces the cycles corresponding to $U_k$ to be periodic. Hence, choosing a trivial spin structure for all remaining ones, we find two invariant spinors corresponding to $(q_1,q_2,q_3)=\pm\left(\tfrac12,\tfrac12,\tfrac12\right)$, namely the $\mathrm{SU}(3)$-singlets in $\mathbf{4}$ and $\bar{\mathbf{4}}$ of $\mathrm{SU}(4)$. This leads to a total of 8 supercharges, as appropriate for a Calabi--Yau threefold.

\medskip

With this information at hand, our strategy to identify an isolated symmetry point in the moduli space of the resulting 5d $\mathcal{N}=1$ theory will consist in a simple implementation of the normalizer prescription from Section~\ref{s:SymmPple}, applied to the maximal $\SL(6, \Z)\times \SL(2,\Z)$ subgroup inside $\mathrm{E}_{6(6)}(\Z)$. As we will see, this turns out to be enough for our purposes here.

\paragraph{The geometric duality subgroup.} Following Section~\ref{sss:NormalizerRule}, we look for those $A\in\SL(6,\Z)$, possibly accompanied by a continuous translation by $\vec c$, such that
\begin{equation}\label{eq:FlatCY3NormCond}
	(A,\vec c)\,(R_g,\vec b_g)\,(A,\vec c)^{-1}=\left(AR_gA^{-1},\,A\vec b_g+(\mathbbm{1}-AR_gA^{-1})\vec c\right)\in\Phi\, ,
\end{equation}
together with the analogous condition on the spin counterparts, $\mathsf{S}_A\, \mathsf{s}_g\, \mathsf{S}_A^{-1}= \mathsf{s}_{g'}$ (cf.\ \eqref{eq:FlatCY3Lifts}) whenever $A R_g A^{-1}= R_{g'}$. Here, $\mathsf{S}_A \in \Spin(6)$ is a lift of the rotation that compensates the action of $A$ on the internal vielbein, and is defined up to a sign that drops out of the conjugation. Consequently, since the three complex planes are the common eigenspaces of $\Phi$, any $A$ normalizing the latter must exchange them, so that 
\begin{equation}\label{eq:FlatCY3ABlocks}
	A=\pi\cdot\left(L_1\oplus L_2\oplus L_3\right)\, ,\qquad L_k=\begin{pmatrix}a_k&b_k\\ c_k&d_k\end{pmatrix}\in\GL(2,\Z)\, ,\qquad \prod_{k=1}^3\det L_k=1\, ,
\end{equation}
with $\pi \in S_3$ a permutation of the three elliptic curves that reshuffles their associated moduli. Notice that, in principle, elements with $\det L_k=-1$ are allowed as long as they come in pairs. However, one can easily show that the corresponding spin lift forces all $L_k$ to have unit determinant, since otherwise the chosen spin structure is not preserved.\footnote{Indeed, $\SL(6, \Z)$ transformations with some $\det L_k =-1$ map certain elements $\varepsilon(g_\ell)\to -\varepsilon(g_{\pi (\ell)})$, thereby relating compactifications with different choices of supersymmetric spin structures.} Furthermore, each $L_k$ leaves the K\"ahler moduli $t^k$ invariant, while acting on the complex structure as follows
\begin{equation}\label{eq:FlatCY3UAction}
	U_k\ \longmapsto\ \frac{b_k+d_k\,U_k}{a_k+c_k\,U_k}\, .
\end{equation}
Nonetheless, to claim that the action realized by \eqref{eq:FlatCY3ABlocks} is a symmetry, we need to ensure that not only the rotational but also the translational parts in the generators of the holonomy group are mapped accordingly. To this end, consider first the trivial permutation $\pi=\text{id}$. We note that along the $(-1)$-eigenspaces of $R_k$, the mismatch in \eqref{eq:FlatCY3NormCond} can be compensated by a continuous translation, which is common to all generators and must therefore be solved for simultaneously. On the invariant plane of $R_k$, instead, the last term in the right-hand side of \eqref{eq:FlatCY3NormCond} vanishes, and we must demand
\begin{equation}\label{eq:FlatCY3ParallelCond}
	L_k\left(\tfrac12\vec e_{k+3}\right)-\tfrac12\vec e_{k+3}=\tfrac{b_k}{2}\,\vec e_k+\tfrac{d_k-1}{2}\,\vec e_{k+3}\ \in\ \Lambda_k\, ,
\end{equation}
i.e., $b_k= 2\Z$, which implies that every $L_k$ belongs to the congruence subgroup
\begin{equation}\label{eq:FlatCY3Gamma02}
	\Gamma^0(2)=\left\lbrace\begin{pmatrix}a&b\\ c&d\end{pmatrix}\in\SL(2,\Z)\ \Big|\ b\equiv0\ ({\rm mod}\ 2)\right\rbrace\, .
\end{equation}
Conversely, if $L_k \in \Gamma^0(2)$ for all $k$, any mismatch in the translational part of \eqref{eq:FlatCY3NormCond} becomes a lattice vector, so that $\vec c=0$ suffices.

Regarding the non-trivial permutations of the three tori, one readily sees that the cyclic one $\pi_{\rm c}:(z_1,z_2,z_3)\mapsto(z_3,z_1,z_2)$ conjugates $g_k\mapsto g_{k+1}$ exactly for all values of the moduli, and it maps $\mathsf s_k\mapsto\mathsf s_{k+1}$. Thus, $\pi_c$ belongs to the normalizer with zero $\vec c$. The transposition $\pi_{12}:(z_1,z_2,z_3)\mapsto(z_2,z_1,z_3)$ also belongs to it, even though it requires a non-trivial shift of the form $\vec c_{12}=\tfrac14\left(\vec e_4+\vec e_5+\vec e_6\right)$.

\smallskip

Finally, we observe that pure translations satisfying $(\mathbbm{1}-R_k)\vec c\in\Lambda$ normalize $\Gamma$ and form $\tfrac12\Lambda/\Lambda\cong\Z_2^{\,6}$, which moreover act trivially on the moduli. Continuous ones, on the other hand, are broken, in agreement with $b_1(T^6/\Z_2\times \Z_2)=0$. All in all, restricting to the duality subgroup $\SL(6,\Z)$, the normalizer prescription yields
\begin{equation}\label{eq:FlatCY3GeomGroup}
	\mathcal N_{\rm geo}(\Phi)\ \cong\ \Big[\tfrac12\Lambda/\Lambda\ \rtimes\ \big(\Gamma^0(2)_{U_1}\times\Gamma^0(2)_{U_2}\times\Gamma^0(2)_{U_3}\big)\Big]\rtimes S_3\, ,
\end{equation}
such that the geometric duality group acting on the orbifold theory is given by $\mathcal N_{\rm geo}(\Phi)/\Phi$, with $\Phi\cong \Z_2\times \Z_2$ sitting diagonally inside the first two factors in \eqref{eq:FlatCY3GeomGroup}. Furthermore, since $\det A=1$, all these elements leave $\tau$ defined in \eqref{eq:MaxSugra5dTau} inert.

\paragraph{The non-geometric duality subgroup.} Consider now symmetry elements in \eqref{eq:5dMThyGaugeGroup} of the form $B \in \SL(2, \Z)_\mathcal{V}$. These act on the charge doublet $Q_i{}^a=(k_i,m_i)$ in $(\bar{\mathbf 6},\mathbf 2)$ (cf.\ \eqref{eq:E6SL6SL2}) that pairs KK momentum along the $i^{\rm th}$-direction with the M5-brane wrapping the dual 5-cycle. A holonomy element $g \in \Phi$ has a geometric piece acting solely on the $\SL(6)$ index, whereas its translational part acts on the charges through their momentum component, via $e^{2\pi i \vec k \cdot \vec b_g}$. Consequently, since $B$ commutes with $\SL(6,\Z)$, and in turn its compensating $\mathrm{U}(1)\subset \mathrm{USp}(8)$ transformation commutes with the lifts \eqref{eq:FlatCY3Lifts}, we find
\begin{equation}\label{eq:FlatCY3BConj}
	B\,\tilde g\,B^{-1}=\left(R_g,\,(a\,\vec b_g,\,b\,\vec b_g);\,\varepsilon(g)\right)\, ,\qquad B=\begin{pmatrix}a&b\\ c&d\end{pmatrix}\in \SL(2, \Z)\, ,
\end{equation}
where the second entry denotes the constant $\mathrm{U}(1)$ gauge transformation acting on the M5-brane charges. Again, by focusing on the invariant plane associated with each $R_g$, we deduce that $(1,0)\cdot B\equiv(1,0)$ (mod 2), and thus only a $\Gamma^0(2)$ subgroup of the non-geometric $\SL(2,\Z)_\mathcal{V}$ is preserved by the orbifold construction.\footnote{Strictly speaking, the normalizer of $\Gamma$ in $\mathrm{U}(1)^{27}\rtimes\mathrm{E}_{6(6)}(\Z)$ may contain additional elements that do not belong to $\SL(6,\Z)\times\SL(2,\Z)_{\mathcal V}$, such as integral shifts of the invariant $C_3$-periods. Since $N_H(\Gamma)=N_G(\Gamma)\cap H$ for any $H\subset G$, the group derived here is a subgroup of the full one, which suffices for our purposes.}

\paragraph{An isolated symmetry point.} We are finally ready to identify the isolated symmetry point we were looking for. Indeed, consider the locus in the 18-dimensional moduli space of the 5d $\mathcal{N}=1$ theory defined by 
\begin{equation}\label{eq:FlatCY3MuStar}
	U_1=U_2=U_3=1+i\, ,\qquad t^1=t^2=t^3\, ,\qquad C_{ijk}=0\, ,\qquad \tau=1+i\, .
\end{equation}
Geometrically, the internal space then corresponds to the $\Z_2\times \Z_2$-quotient of three identical square tori shifted along their diagonal half-periods, and with 11d Planckian size. Moreover, all directions in the tangent space around $x \in \mathcal{M}^\Gamma$ are charged under the stabilizer of $x$. The latter contains rotations $J_k$ acting on $z_k\to i z_k$ and leaving the other coordinates fixed, the permutations $S_3$ in \eqref{eq:FlatCY3GeomGroup}, as well as the non-geometric $\Gamma^0(2)$-element $TST^{-1}$ mapping $\tau\mapsto \tfrac{\tau-2}{\tau-1}$. Thus, we are led to conclude that \eqref{eq:FlatCY3MuStar} provides an isolated symmetry point of the unbroken gauge group. Since the theory preserves 8 supercharges, no potential is generated.

\subsubsection{M-theory on a flat $\mathrm{G}_2$ manifold}\label{ss:4dN=1MThyOrbifold}

Let us now move one dimension down and consider M-theory on $\R^{1,3}\times T^7$, with $T^7=\R^7/\Lambda$ and $\Lambda=\bigoplus_{j=1}^7 \Z\, \vec e_j$, so that the parent theory is the 4d maximal supergravity of Section~\ref{ss:d=4}. The relevant structure is again the subgroup \cite{Duff:2006ue}
\begin{equation}\label{eq:E7SL2to7}
\mathrm{E}_{7(7)}\,\supset\,\SL(2,\R)^7\,,\qquad \mathbf{56}\,=\,\bigoplus_{k=1}^7\,(\mathbf 2,\mathbf 2,\mathbf 2)_k\,,
\end{equation}
whose seven factors and seven summands can be labeled by the lines and points of the Fano plane \cite{baez2002octonions}, respectively. Concretely, we identify the points with the lattice generators $\vec e_k$, and the lines with the triples
\begin{equation}\label{eq:FanoLines}
\ell\,\in\,\big\{127,\,347,\,567,\,135,\,146,\,236,\,245\big\}\,,
\end{equation}
so that any two axes lie on exactly one common line, and each axis appears on 3 of them. The $k^{\rm th}$ summand in \eqref{eq:E7SL2to7} then collects the KK momentum $p_k$ along $\vec e_k$, the M2-branes wrapping the 2-cycles $\vec e_i\wedge\vec e_j$ with $ijk$ a line, the M5-branes wrapping the complementary 5-cycles and the KK monopole associated with $\vec e_k$, whereas the three factors acting on it are those labeled by the lines through $k$. In particular, for $\ell=ijk$, the momentum $p_k$ and the M2-brane charge $m^{ij}$ form a doublet of $\SL(2)_\ell$, which is nothing but the non-geometric $\SL(2)$ of M-theory on the 3-torus $T^3_\ell$ spanned by $\vec e_i, \vec e_j, \vec e_k$ (see Section~\ref{ss:d=8}). Hence, the U-duality group contains both $\SL(7, \Z)$ and $\SL(2, \Z)^7$.

\medskip

To preserve some amount of supersymmetry in 4d, we now need the internal space to have holonomy in $\mathrm{G}_2$. As in Section~\ref{ss:FreeSusyMThyOrbifold}, we restrict to freely acting orbifolds and take the simplest option, namely a $\Z_2\times \Z_2\times \Z_2$ quotient of the kind considered in \cite{joyce1996a, joyce1996b}, with half-shifts chosen such that all fixed points are conveniently removed. Thus, writing $\gamma=(R_\gamma, \vec b_\gamma)$ for the map $y\mapsto R_\gamma y+\vec b_\gamma$,\footnote{Hereafter, we use the same notation introduced later on in Section~\ref{sss:RFMs} for Riemann-flat manifolds to label the elements of the orbifold group $\Gamma$. We refer the reader interested in more details to that section.} the orbifold group is generated by
\begin{equation}\label{eq:FlatG2G}
\begin{aligned}
\gamma_{127}&=\big(R_{127},\,\tfrac12(\vec e_4+\vec e_5+\vec e_7)\big)\,,\qquad & R_{127}&={\rm diag}(1,1,-1,-1,-1,-1,1)\,,\\
\gamma_{347}&=\big(R_{347},\,\tfrac12(\vec e_6+\vec e_7)\big)\,,\qquad & R_{347}&={\rm diag}(-1,-1,1,1,-1,-1,1)\,,\\
\gamma_{135}&=\big(R_{135},\,\tfrac12\vec e_5\big)\,,\qquad & R_{135}&={\rm diag}(1,-1,1,-1,1,-1,-1)\,.
\end{aligned}
\end{equation}
The holonomy group $\Phi\cong \Z_2^3$ consists of the identity and seven $\pi$-rotations in two planes, whose invariant axes are precisely the seven lines \eqref{eq:FanoLines}. We thus label them as $R_\ell$, with $R_\ell R_{\ell'}= R_{\ell''}$ and $\ell''$ the third line through the common point of $\ell$ and $\ell'$. One readily checks that, up to lattice translations, the corresponding elements $\gamma_\ell$ are shifted along their invariant subspaces by $\tfrac12\vec e_7$, $\tfrac12\vec e_7$, $\tfrac12(\vec e_5+\vec e_6)$, $\tfrac12\vec e_5$, $\tfrac12\vec e_4$, $\tfrac12\vec e_6$ and $\tfrac12\vec e_4$, in the order of \eqref{eq:FanoLines}, so that the action is indeed free. Moreover, every term in 
\begin{equation}\label{eq:FlatG2Phi}
\varphi=e^{127}+e^{347}+e^{567}+e^{135}-e^{146}-e^{236}-e^{245}\,,\qquad e^{ijk}=dy^i\wedge dy^j\wedge dy^k\,,
\end{equation}
is supported on a line and is therefore $\Phi$-invariant. Hence, $\Phi\subset \mathrm{G}_2$, i.e., the stabilizer of $\varphi$ in $\SO(7)$, so that $T^7/\Phi$ defines a $\mathrm{G}_2$ manifold that is also Riemann-flat (cf.\ Section~\ref{ss:RFMExamples} below), and moreover has $b_1=0$, since the seven lines have no common point.

As for the moduli, $\Phi$-invariance forces the metric to be diagonal, $G_{ij}={\rm diag}(L_1^2,\ldots,L_7^2)$, since no two axes are acted upon in the same way by all group elements. Similarly, there are no invariant 1- and 2-forms, while the set of invariant 3-forms coincides precisely with the seven terms in \eqref{eq:FlatG2Phi}. The corresponding 3-form axions $C_\ell$ pair with the volumes of the associative 3-tori $T^3_\ell$ into
\begin{equation}\label{eq:FlatG2Ta}
T_\ell=C_\ell+i\,L_iL_jL_k\,,\qquad \ell=ijk\,,\qquad K=-\sum_\ell\log\big(-i(T_\ell-\bar T_\ell)\big)\,,
\end{equation}
where the K\"ahler potential follows, up to an irrelevant constant, from $K=-3\log\mathcal V_{T^7}$ \cite{Beasley:2002db}, since each axis lies on exactly three lines. The 14 real moduli parametrize $(\SL(2,\R)/\mathrm{U}(1))^7$, and there are no vectors in the 4d effective theory.

\smallskip

To determine the amount of supersymmetry preserved, recall that $\mathrm{G}_2\subset\Spin(7)$ projects isomorphically onto its image in $\SO(7)$. Hence, each $R_\ell$ has a canonical lift $\mathsf{s}_\ell\in \mathrm{G}_2$, and we may take $\varepsilon(\gamma_\ell)= \mathsf{s}_\ell$ without loss of generality.\footnote{The remaining choices of lifts are related to this one by $\pi$-rotations of a single plane, which normalize $\Gamma$ and map $\varphi$ to the associative 3-form of a different $\mathrm{G}_2$ structure.} Given that every $R_\ell$ is a $\pi$-rotation in two different planes, $\mathsf{s}_\ell^2=\mathbbm{1}$, and since $\gamma_\ell^2$ is one of the lattice vectors $\vec e_4,\ldots,\vec e_7$, the spin structure is forced to be periodic along these directions. Correspondingly, choosing the latter to be periodic along $\vec e_1, \vec e_2,\vec e_3$ as well, the internal spinor decomposes as $\mathbf{8}= \mathbf{1} \oplus \mathbf{7}$ under $\mathrm{G}_2$, where $\mathsf s_\ell$ acts on the $\mathbf 7$ as $R_\ell$, so that only the singlet survives. This leads to a total of 4 supercharges, namely a 4d $\mathcal{N}=1$ theory with seven chiral multiplets and no vector multiplet.

\smallskip

A crucial feature of this example is that every charge in \eqref{eq:E7SL2to7} transforms non-trivially under $\Phi$. Indeed, the eight charges in the $k^{\rm th}$ summand transform as $p_k$ does, so that $R_\ell$ acts on them as $+1$ if $k\in\ell$ and as $-1$ otherwise. Since $-\mathbbm{1}\in\SL(2)_\ell$ acts as $-1$ on the three summands $k\in\ell$, one finds
\begin{equation}\label{eq:FlatG2Center}
R_\ell=\prod_{\ell'\neq\ell}\big(-\mathbbm{1}\big)_{\ell'}\,,\qquad P :=\prod_{\ell}\big(-\mathbbm{1}\big)_\ell=-\mathbbm{1}_{\mathbf{56}}\,.
\end{equation}
That is, the holonomy group lies in the center of $\SL(2,\R)^7$, which is its commutant in $\mathrm{E}_{7(7)}$, and $\SL(2)_\ell$ acts on $T_\ell$ by fractional linear transformations while leaving the other six moduli inert. On the other hand, $P$ generates the center of $\mathrm{E}_{7(7)}(\Z)$. It fixes all 70 scalars and acts on the eight gravitini as the central element $\pm i\,\mathbbm{1}\in\SU(8)$. Geometrically, it is the inversion $\vec y\mapsto-\vec y$ of $T^7$ combined with $C_3\to-C_3$, whose lift to $\mathrm{Pin}(7)$ is $\Gamma^{1\cdots7}$, so that $P^2=(-1)^F$. Note also that \eqref{eq:FlatG2Center} implies $(-\mathbbm{1})_\ell=P\,R_\ell$.

\paragraph{The geometric duality subgroup.} We look again for those $A \in \SL(7, \Z)$, possibly accompanied by a translation $\vec c$, satisfying \eqref{eq:FlatCY3NormCond} together with the corresponding condition on the spin lifts. Since the seven axes are the common eigenspaces of $\Phi$, on which it acts with pairwise distinct characters, $A$ must be a signed permutation of them mapping lines to lines, i.e., a collineation of the Fano plane \cite{baez2002octonions}. Moreover, $A$ must preserve the unique invariant spinor and hence belong to $\mathrm{G}_2$. This leaves a finite subgroup $2^3\cdot \GL(3, \mathbb{F}_2)\subset \mathrm{G}_2$ of order 1344, out of which the translational parts select those elements that preserve the pattern of half-shifts \eqref{eq:FlatG2G}, up to some $\vec c\in\tfrac14\Lambda$. Doing so, one finds a single non-trivial collineation, namely
\begin{equation}\label{eq:FlatG2Sigma}
\sigma:\ \vec e_1\mapsto\vec e_2\mapsto-\vec e_1\,,\quad \vec e_5\mapsto-\vec e_6\mapsto-\vec e_5\,,\qquad \vec c_\sigma=\tfrac14\left(\vec e_5+\vec e_6+\vec e_7\right)\,,
\end{equation}
which fixes the lines $127$, $347$, $567$, and exchanges $135\leftrightarrow236$ and $146\leftrightarrow245$. Additionally, the half-translations along any axis in $T^7$ normalize $\Gamma$ and act trivially on the moduli, while the continuous ones are broken, as per $b_1=0$. Finally, we may also consider orientation-reversing elements accompanied by $C_3\to-C_3$. Among them, $P$ commutes with $\Gamma$ up to lattice translations, and $\Gamma^{1\cdots7}$ commutes with all $\mathsf s_\ell$. All in all,
\begin{equation}\label{eq:FlatG2GeomGroup}
\mathcal N_{\rm geo}(\Phi)\ \cong\ \Big[\tfrac12\Lambda/\Lambda\times\Z_2^3\Big]\rtimes\Z_2^{\sigma}\times\Z_4^{P}\,,
\end{equation}
with $\Phi$ sitting diagonally inside the first two factors and $\sigma^2= R_{347} \in \Phi$. Notice that, in contrast with \eqref{eq:FlatCY3GeomGroup}, there is no infinite duality group acting on the geometric moduli. Indeed, since $\Phi$ leaves no plane invariant, the metric is diagonal and the radii $L_i$ can only be permuted by $\sigma$. Moreover, $P$ fixes all moduli, since every invariant 3-form is odd under the inversion. Hence, any further action on the moduli must come from non-geometric dualities.

\paragraph{The non-geometric duality subgroup.} Consider now $B\in\SL(2,\Z)_\ell$, with $\ell=ijk$. Since $B$ commutes with $\Phi$, cf.\ \eqref{eq:FlatG2Center}, only the translational parts of $\Gamma$ matter. As in \eqref{eq:FlatCY3BConj}, these act on the charges through their momentum components, and we find
\begin{equation}\label{eq:FlatG2BConj}
B\,\tilde\gamma\,B^{-1}=\Big(R_\gamma,\,\big(a\,\vec b_\gamma^{\,(\ell)},\,b\,\vec b_\gamma^{\,(\ell)}\big)+\vec b_\gamma^{\,(\perp)};\,\varepsilon(\gamma)\Big)\,,\qquad B=\begin{pmatrix}a&b\\ c&d\end{pmatrix}\in\SL(2,\Z)_\ell\,,
\end{equation}
where $\vec b_\gamma^{\,(\ell)}$ and $\vec b_\gamma^{\,(\perp)}$ denote the components of $\vec b_\gamma$ along and orthogonal to the axes of $\ell$, respectively, whereas the second entry is a constant $\mathrm{U}(1)$ gauge transformation of $C_3$ acting on the M2-brane charges $m^{ij}$. As before, the components along the $(-1)$-eigenspaces of $R_\gamma$ can be removed, but those along its invariant axes cannot. Now, $\gamma_\ell$ leaves precisely the axes of $\ell$ invariant, and freeness requires it to be shifted by a half-period along at least one of them. We must therefore demand $b\in2\Z$ for every line, so that, for any free choice of half-shifts,
\begin{equation}\label{eq:FlatG2SL2Remnant}
\SL(2,\Z)^7\ \longrightarrow\ \prod_\ell\Gamma^0(2)_\ell\,,
\end{equation}
with $\Gamma^0(2)$ as in \eqref{eq:FlatCY3Gamma02}, and $\sigma$ permuting the factors as it does with the lines. Each such congruence subgroup has a single elliptic point, $T_\ell=1+i$, which is fixed by
\begin{equation}\label{eq:FlatG2Bstar}
B_{*,\ell}=TST^{-1}=\begin{pmatrix}1&-2\\ 1&-1\end{pmatrix}_\ell\,,\qquad T_\ell\ \longmapsto\ \frac{T_\ell-2}{T_\ell-1}\,,\qquad B_{*,\ell}^{\,2}=(-\mathbbm{1})_\ell=P\,R_\ell\,.
\end{equation}
Since $R_\ell$ coincides with $\gamma_\ell$ up to a half-translation, the squares of the seven elliptic elements are equivalent to the inversion $P$, up to half-translations that act trivially both on the moduli and on the gravitino.

\paragraph{An isolated symmetry point.} The unbroken duality group thus contains $\prod_\ell\Gamma^0(2)_\ell\rtimes\Z_2^\sigma$, which acts non-trivially on all 14 moduli of the 4d $\mathcal{N}=1$ theory. Consider then the point
\begin{equation}\label{eq:FlatG2MuStar}
T_\ell=1+i\quad\forall\,\ell\qquad\Longleftrightarrow\qquad L_1=\ldots=L_7=1\,,\qquad C_3=\varphi\,,
\end{equation}
where the equivalence follows from $L_i L_j L_k=1$ holding for all seven lines. Geometrically, the internal space corresponds to the $\Z_2^3$-quotient of the unit cubic torus with $\mathcal V_{T^7/\Phi}=\tfrac18$ in 11d Planck units, and the $C$-field equals the associative 3-form. There, each $B_{*,\ell}$ flips the sign of $\delta T_k$, leaving the other six complex directions invariant. Thus, the seven elliptic elements alone remove every direction of the tangent space and $\eqref{eq:FlatG2MuStar}$ provides an isolated symmetry point. Interestingly, in contrast with all the examples considered so far, this relies entirely on non-geometric dualities, which in turn only used the freeness of the action \eqref{eq:FlatG2G}. Hence, the same conclusion holds for every free half-shift quotient of this type, which can only differ in the surviving collineations (see discussion around \eqref{eq:FlatG2Sigma}).

\paragraph{The superpotential.} With 4 supercharges, a superpotential $W(T_\ell)$ could in principle be generated e.g., by M2-brane instantons wrapping associative 3-cycles \cite{Harvey:1999as}. However, $P$ belongs to the unbroken duality group, fixes every point in moduli space, and acts on the gravitino by $\pm i$. Hence, the invariance of the gravitino mass term \eqref{Eq:GravitiniMass} requires $W \mapsto-W$ everywhere, namely
\begin{equation}\label{eq:FlatG2Wzero}
W = \mathrm{D}_\ell W= 0 \implies V=0\,,
\end{equation}
where the second statement follows from \eqref{Eq:ScalarPotential}, since there are no vectors and thus no D-terms. The seven complex moduli are therefore exactly flat, which provides an explicit instance of the supersymmetric protection discussed in \cite{Palti:2020qlc} as the EFT is obtained from a higher supersymmetric theory by free action (this will also be the case for our other 4d ${\cal N}=1$ examples). At \eqref{eq:FlatG2MuStar}, the same conclusion follows from the stabilizer alone, as anticipated in Section~\ref{ss:MaximalSugra}. Indeed, by \eqref{eq:FlatG2Bstar}, each $B_{*, \ell}$ multiplies $W$ by a phase $\lambda_\ell \in \mathrm{U}(1)$ with $\lambda_\ell^2=-1$, i.e., it acts as a discrete R-symmetry, while mapping every monomial in the disk coordinates $w_\ell=(T_\ell-1-i)/(T_\ell-1+i)$ to plus or minus itself. Consequently, it forbids every term in the expansion of $W$ around \eqref{eq:FlatG2MuStar}, and not just the constant and linear ones. As in the 5d example, the isolated symmetry point is thus an orbifold point of an \emph{exact} moduli space.

\subsection{Examples from type II perturbative string orbifolds}
\label{ss:IIBOrbifolds}

In this section, we construct isolated symmetry points through perturbative orbifolds of type IIB string theory on tori. In particular, type IIB compactified on $T^4/\mathbb{Z}_2$  gives us isolated symmetry points in 6d with 16 supercharges, whereas analogous quotients of $T^6$ provide 4d examples with 8 and 4 supercharges. The latter is constructed using a non-geometric asymmetric orbifold. In that case, however, we cannot prove whether the symmetry is broken or not by the twisted states.

\subsubsection{Type IIB on $T^4/\mathbb{Z}_2$ revisited}
\label{sss:IIBonT^4/Z_2 revisit}

As mentioned in Section~\ref{sss:IIBonT_^4/Z2}, the moduli space of type IIB on K3 surfaces is
\begin{equation}\label{eq:K3Modulirevisit}
    \mathcal M_{\mathrm{K3}}=\SO(5,21;\Z)\backslash\SO(5,21;\R)/\SO(5)\times\SO(21)\, .
\end{equation}
This is identified with the moduli deformations of $(5,21)$ Narain lattices. Hence, all isolated symmetry points are given by the irreducibly symmetric versions thereof. Examples of these lattices can be generated by exploiting the isomorphism
\begin{equation}\label{eq:E8E8 splitting and D16 splitting}
    \Gamma^{5,21}\cong\Gamma^{5,5}\oplus\left(\E_{8}(-1)\oplus \E_{8}(-1)\right)\cong \Gamma^{5,5}\oplus \mathrm{D}_{16}^+(-1)\,,
\end{equation}
which prompts us to consider direct sums of irreducibly symmetric (5,5) Narain lattices discussed in Section~\ref{ss:d=8} with the two rank-16 even unimodular lattices. These generate examples of isolated symmetry points in 6d with 16 supercharges.  We should stress that no such points can be obtained through perturbative string orbifolds, since these theories have tensionless strings as well as a $(2,0)$ SCFT sector of $\E_{8}\times\E_8$ or $\textrm{D}_{16}$ types.

\subsubsection{Type IIB on $T^6$ orbifolds}
\label{sss:4dtypeIIBorbifolds}
In this section, we study Type IIB on $T^6$, whose low energy EFT is the 4d maximal supergravity of Section~\ref{ss:d=4}. We start from the isolated symmetry points found in there, at which $\tau_{\rm NS}\in\{i,\omega\}$ and the Narain lattice is irreducibly symmetric. Next, we orbifold the theory by a finite subgroup $\Gamma\subset\mathcal G^{\rm Narain}_x$, whose elements are labeled as in \eqref{eq:ApTwist}. Since $\SL(2,\Z)_{\rm NS}$ commutes with $\SO(6,6;\Z)$---and hence with $\Gamma$---the $\Z_4$ or $\Z_6$ stabilizer of $\tau_{\rm NS}$ belongs to $N_{\mathcal G_x}(\Gamma)$, acting on the untwisted moduli with the $\SO(2)$ charges of \eqref{eq:MaxSugra4dDecomposition}. In particular, $\tau_{\rm NS}$ and all the R-R axions are charged under the $\SL(2,\mathbb{Z})_{\mathrm{NS}}$, whereas the extra moduli obtained from the twisted closed string states are charged under the `quantum symmetry' of the orbifold CFT. An isolated symmetry point then arises as soon as the residual Narain symmetry fixes all the Narain moduli. Moreover, under the $\SO(6)_L\times\SO(6)_R\times\SO(2)$ subgroup of the R-symmetry group, the gravitini transform as
\begin{equation}\label{eq:4dGravitiniDecomposition}
\mathbf 8^+\oplus\bar{\mathbf 8}^-\ \longrightarrow\  (\mathbf{4},\mathbf{1})_{+\frac{1}{2}}\oplus (\mathbf{1},\mathbf{4})_{-\frac{1}{2}}\oplus (\mathbf{\bar{4}},\mathbf{1})_{-\frac{1}{2}}\oplus (\mathbf{1},\mathbf{\bar{4}})_{+\frac{1}{2}}\,,
\end{equation}
so that, by \eqref{Eq:GravitiniMass}, the superpotential of a 4d $\mathcal N=1$ orbifold has $\SO(2)$ charge $\pm1$, which is twice the charge of the gravitini.

The only caveat of the non-freely acting orbifolds concerns the non-perturbative $\SL(2,\Z)_{\rm NS}$, which could be spontaneously broken by the twisted data, as happens for S-duality in type IIB on K3 (cf.\ Section~\ref{sss:IIBonT_^4/Z2}). Since, unlike S-duality, $\SL(2,\Z)_{\rm NS}$ does not act on the Narain moduli, it is more plausible that it preserves the orbifold locus, but we do not have a general proof. All of the  examples with this caveat are marked with $\dagger$ in Table~\ref{Table:SUSYExamples}.

\paragraph{Type IIB on $T^6/\Z_2\times \Z_2$.}
Consider type IIB theory compactified on the flat Calabi-Yau described in Section~\ref{ss:FreeSusyMThyOrbifold}, which leads to a 4d $\mathcal{N}=2$ theory. We choose a (6,6) Narain lattice as a direct sum of three identical (2,2) Narain lattices. Hence, we take $T^{6}=(T^{2})^3$, i.e., direct products of three identical tori with $U=U_1=U_2=U_3$ and  $T=T_{1}=T_{2}=T_{3}$. The symmetry group of these lattices contains
\begin{equation}\label{eq: Narain symmetry of $(T^2)^3$}
    (G_{T^2})^3\,,
\end{equation}
with $G_{T^2}\subset \SO(2,2,\mathbb{Z})\sim\SL(2,\Z)\times\SL(2,\Z)$ the Narain symmetry of the $T^2$. Since the inversion of the torus coordinates is central in the duality group $\SO(2,2,\Z)$, every symmetry commutes with it. The only operation that can project out the symmetry is the shift. 

\smallskip

The Narain moduli of a single $T^2$ is
\begin{equation}\label{eq:2dNarainModuli}
    \begin{aligned} \mathcal{M}_2=&\;\SO(2,2,\Z)\backslash\SO(2,2,\R)/\SO(2)\times\SO(2)\\\sim&\;\left(\SL(2,\Z)\backslash\SL(2,\R)/\SO(2)\right)\times \left(\SL(2,\Z)\backslash\SL(2,\R)/\SO(2)\right)\,,
    \end{aligned}
\end{equation}
with the first component parametrizing the complex structure $U$ of the torus and the second parametrizing Kahler structure $T=B_{12}+i\mathcal{V}_{T^2}$, which is related to the complex structure in the type IIA picture.

In order to have an isolated symmetry point, we need the $\mathbb{Z}_4$ or $\mathbb{Z}_6$ symmetry in the first and the second components to not be projected out. Therefore, the symmetry must commute with the $\mathbb{Z}_2$ shift, which transforms as a $(\mathbf{2},\mathbf{2})$ bivector representation of the two $\SL(2,\Z)$:
\begin{equation}\label{eq:Z_2 shift in T^2}
    (A,B)\cdot\begin{pmatrix}
        \delta_1 &\omega_2\\
        \delta_2 &\omega_1
    \end{pmatrix}=A\begin{pmatrix}
        \delta_1 &\omega_2\\
        \delta_2 &\omega_1
    \end{pmatrix}B^T,\qquad (A,B)\in\SL(2,\Z)\times\SL(2,\Z)\,,
\end{equation}
with $\delta_{i}$ and $\omega_i$ the geometric and the winding shifts along the $i^{\rm th}$ circle, respectively.\footnote{In this representation, we use the convention that the first $\SL(2,\mathbb{Z})$ is the mapping class group of the $T^2$ in the type IIB picture and the second $\SL(2,\mathbb{Z})$ is the mapping class group in the type IIA picture after T-dualizing along the second circle. This relates $T_{\mathrm{IIB}} =\frac{-1}{U_{\mathrm{IIA}}}$.}

Then, a $\mathbb{Z}_2$ shift along the second circle as in Section~\ref{ss:FreeSusyMThyOrbifold} breaks the duality group to
\begin{equation}\label{eq:residual T^2 duality group}
    \bigg\{(A,B)\in\SL(2,\Z)\times\SL(2,\Z)|\, A\begin{pmatrix}
        0 &0\\
        1 &0
    \end{pmatrix}B^T\equiv\begin{pmatrix}
        0 &0\\
        1 &0
    \end{pmatrix}\ (\mathrm{mod} 2)\bigg\}\cong\Gamma^0(2)\times\Gamma_0(2)\,.
\end{equation}
Note that this only has one (up to conjugation) finite $\mathbb{Z}_4\times\mathbb{Z}_4$ subgroup generated by
\begin{equation}\label{eq:residual T^2 duality group-2}
    \bigg(A=\begin{pmatrix}
        1&-2\\
        1&-1\\
    \end{pmatrix},0\bigg),\qquad\bigg(0,B=\begin{pmatrix}
        1&1\\
        -2&-1\\
    \end{pmatrix}\bigg)\,,
\end{equation}
which is the symmetry of the square torus
\begin{equation}\label{eq:residual T^2 duality group symmetry point}
    U=T=1+i\,.
\end{equation}
Finally, the geometrical and NS5 $\mathrm{U}(1)$ shifts, $\delta$ and $h$, respectively, form a doublet under the $\SL(2,\mathbb{Z})_{\mathrm{NS}}$. For $A=\begin{pmatrix}
    a&b\\c&d\\
\end{pmatrix}\in \SL(2,\mathbb{Z})_{\text{NS}}$,\footnote{Had we fixed our convention such that the NS axio-dilaton transforms by the modular transformation, then the charge transform under the regular representation and the shift transform in the dual representation.}
\begin{equation}\label{eq:NS transformation of the shift}
    A\cdot\begin{pmatrix}
        \delta\\
        h
    \end{pmatrix}=(A^{-1})^{T}\begin{pmatrix}
        \delta\\
        h
    \end{pmatrix}=\begin{pmatrix}
        d&-c\\
        -b&a
    \end{pmatrix} \begin{pmatrix}
        \delta\\
        h
    \end{pmatrix}\,.
\end{equation}
Hence, the $\mathbb{Z}_2$ geometrical shift is again fixed by the $\mathbb{Z}_4$ elements $\begin{pmatrix}
    -1&2\\
    -1&1
\end{pmatrix}$, which is the symmetry of
\begin{equation}\label{eq:NS axio-dilaton value}
\tau_{\text{NS}}=1+i\,.
\end{equation}
Therefore, type IIB on $(T^2)^3/\mathbb{Z}_2\times\mathbb{Z}_2$ with the moduli of the $T^2$ as in \eqref{eq:residual T^2 duality group symmetry point} and $\tau_{\mathrm{NS}}=1+i$ gives a 4d $\mathcal{N}=2$ isolated symmetry point. The Narain moduli are fixed by the Narain symmetry, and the RR and $\tau_{\text{NS}}$ moduli are fixed by the $\mathbb{Z}_4$ symmetry from $\SL(2,\Z)_{\text{NS}}$. The same construction in type IIA theory also provides us with an isolated symmetry point.

\paragraph{Type IIB on asymmetric $\Z_3$ orbifold.} Consider the Narain lattice given by the self-gluing of the triangular lattice $\mathrm{A}_2^3$. The symmetry group of this Narain lattice has a subgroup:
\begin{equation}\label{Eq:SymGroupTriangLattice}
    (\mathbb{Z}_{3,L}^3\times \mathbb{Z}_{3,R}^3)\,,
\end{equation}
which is given by left and right $\mathbb{Z}_3$ rotations. All of the Narain moduli are charged under the symmetry.

\smallskip

\noindent Choosing
\begin{equation}\label{Eq:Asymmetric Calabi-Yau Orbifold}
    g=(\theta^L,\theta^R),\quad\theta^L=(\tfrac{1}{3},\tfrac{1}{3},-\tfrac{2}{3}),\quad\theta^R=(0,0,\tfrac{2}{3})\,,
\end{equation}
we can construct the perturbative asymetric orbifold $T^6/\mathbb{Z}_3$ with $\Z_3=\langle g\rangle$.\footnote{The symmetry version of this is the famous Calabi-Yau $\Z_3$ orbifold.} Since the perturbative symmetry group \eqref{Eq:SymGroupTriangLattice} is abelian, they all descend and charge all of the untwisted Narain moduli. The twisted sector is charged under the perturbative `quantum symmetry'. The only caveat is that the non-perturbative $\Z_6$ or $\Z_4$ symmetry in $\SL(2,\Z)_{\text{NS}}$ might be broken. Here, we assume this is not the case, even if we lack a formal proof. With this caveat in mind, the orbifold is a 4d $\mathcal{N}=1$ isolated symmetry point.

The gravitino, obtained by the surviving untwisted left Ramond state, transforms with charge (labeled by its internal spin weights):
\begin{equation}\label{Eq:gravitinit charge}
    \pm(\tfrac{1}{2},\tfrac{1}{2},\tfrac{1}{2})\,,
\end{equation}
under the left rotation.\footnote{The right NS states have zero internal spin weights.} Hence, the superpotential transforms with charges:
\begin{equation}\label{Eq:Superpotentail Charge}
    \pm(1,1,1)\,,
\end{equation}
from the left rotation but not the right.

\medskip

With the knowledge of how $W$ transforms under the residual symmetry, we can deduce the following: First, since $W$ is charged, we have that
\begin{equation}\label{Eq:Vanishing of W}
    W|_{\text{asymmetric orbifold point}}=0\,.
\end{equation}
Second, $W$ is invariant under the `quantum symmetry' of the twisted closed string states, so
\begin{equation}\label{Eq:Vanishing of twisted direction of W}
    \mathrm{D}_\ell W|_{\text{asymmetric orbifold point}}=0\,, 
\end{equation}
for $\ell$ any direction along the twisted moduli. Third, all of the untwisted moduli except for $\tau_H$ are charged under the right $(\mathbb{Z}_3)^3$ rotations, but $W$ is not; hence,
\begin{equation}\label{Eq:Vanishing of untwisted dirction of W}
    \mathrm{D}_\ell W|_{\text{asymmetric orbifold point}}=0\,, 
\end{equation}
for $\ell $ any direction along the untwisted moduli except for $\tau_\text{NS}$. Finally, $\tau_\text{NS}$ has charge $2$ under the $\SO(2)$ but $W$ has charge $\pm 1$, so
\begin{equation}\label{Eq:Vanishing of tau_H dirction of W}
    \mathrm{D}_{\tau_\text{NS}} W|_{\text{asymmetric orbifold point}}=0\,.
\end{equation}
Therefore, we have $|\mathrm{DW}|=|W|=0$. If there is no non-trivial gauge contribution, the asymmetric orbifold is a 4d $\mathcal{N}=1$ Minkowski vacuum.

\subsection{Examples from heterotic perturbative string orbifolds}
\label{ss:heteroticOrbifolds}
The strategy also applies to heterotic string theory. However, unlike type II or M-theory, the dilaton of heterotic string on $T^n$ is not charged under any symmetry unless $n\geq 6$, where an extra duality emerges that acts on the dilaton \cite{Sen:1994fa}.\footnote{The origin of this duality can be seen from the dual picture of type IIA on $\text{K3}\times T^2$. There, the mapping class group of the $T^2$ becomes a non-perturbative duality in the heterotic picture charging the 4d dilaton.} For $n=6,\, d=4$, the moduli space is given by
\begin{equation}\label{eq:heterotic moduli space}
    \mathcal{M}^{\text{Het}}_{4}=\left(\SO(6,22,\mathbb{Z})\backslash\SO(6,22,\mathbb{R})/\SO(6)\times\SO(22)\right)\times\left(\SL(2,\mathbb{Z})\backslash\SL(2,\R)/\SO(2)\right)\,,
\end{equation}
where the first component parametrized the $(6,22)$ Narain lattice of the heterotic worldsheet theory and the second component corresponds to the 4d NS axio-dilaton
\begin{equation}\label{eq:heterotic axio-dilaton}
    \tau_{\text{NS}}=B_{123456}+ig_s^{-2}\mathcal{V}_{T^6}\,,
\end{equation}
as in type II. Again, if we choose $\tau_{\text{NS}}=i,\omega$, we only need to make sure that all the Narain moduli are charged. Finally, the gravitini transform in the representation
\begin{equation}\label{eq:gravitini representation of heterotic}
    (\mathbf{4},\mathbf{1})_{-\frac{1}{2}}\oplus (\bar{\mathbf{4}},\mathbf{1})_{\frac{1}{2}}\,,
\end{equation}
of the R-symmetry group $\SO(6)\times\SO(22)\times\SO(2)$.

\paragraph{Heterotic string on $T^6$.}
Before the orbifold, heterotic string on $T^6$ provides 4d $\mathcal{N}=4$ isolated symmetry points. In particular, all of the irreducibly symmetric $(6,22)$ Narain lattices plus $\tau_{\text{NS}}=i,\,\omega$ generate them. Such lattices can be quickly generated by the isomorphism
\begin{equation}\label{eq:E8E8 splitting and D16 splitting for heterotic}
    \Gamma^{6,22}\cong\Gamma^{6,6}\oplus\left(\E_{8}(-1)\oplus \E_{8}(-1)\right)\cong \Gamma^{6,6}\oplus \mathrm{D}_{16}^+(-1)\,.
\end{equation}
Hence, the direct sum of irreducibly symmetric $(6,6)$ Narain lattices, which can be generated by the gluing method, with the two definite lattices generate isolated symmetric point with $\E_8\times\E_8$ or $\SO(32)$ gauge symmetry.

\paragraph{Heterotic string on $T^6/\mathbb{Z}_2\times\mathbb{Z}_2$.} Compactifying the heterotic string on the flat Calabi-Yau $T^6/\mathbb{Z}_2\times\mathbb{Z}_2$ we used for both M-theory and type IIB in Section~\ref{ss:FreeSusyMThyOrbifold} and Section~\ref{ss:IIBOrbifolds} respectively gives an 4d $\mathcal{N}=1$ theory. Now, if we choose the split Narain lattice \eqref{eq:E8E8 splitting and D16 splitting for heterotic} and take the $\Gamma^{6,6}$ part of the lattices to be the one we use in type IIB compactification and set $\tau_{\text{NS}}=1+i$, by the same calculation, the $\mathbb{Z}_4\times\mathbb{Z}_4$ symmetric-assymmetric rotations are preserved.\footnote{The transformation rule of the geometrical shift in the subgroup $\SO(6,6,\mathbb{Z})\times\SL(2,\mathbb{Z})$ is the same as in type IIB compactification.} Hence, we get an isolated symmetric point with 4 supercharges.\footnote{Since the moduli transforms as an $(\mathbf{6},\mathbf{22})$ representation. The pure left $\mathbb{Z}_2$ reflection (which is a composition of an asymetric and a symmetic $\mathbb{Z}_4$ rotations) is enough to charge all of the moduli.}

\medskip

\noindent However, the naive orbifold does not satisfy the level-matching condition for the heterotic sting worldsheet, which, in geometrical language, means that we need an extra twist in the gauge bundle to define the theory consistently (cf.\  \cite{Freed:1987qk}). The complete action of the $\mathbb{Z}_2$'s have to be accompanied by the action in the $\E_8\oplus \E_8$ and the $\mathrm{D}^+_{16}$. Since the action in the gauge sector commute with the left reflection, we will still get a isolated symmetry point after choosing the correct extension of the geometric $\mathbb{Z}_2\times\mathbb{Z}_2$ in the gauge sector. One of the standard ways to do this is by `identifying the spin connection with the gauge connection'. Apart from the geometric action, we also include the shift:
\begin{equation}
    \tilde g_1:(0,-\tfrac{1}{2},\tfrac{1}{2},0^5;0^8),\qquad\tilde g_2:(\tfrac{1}{2},0,-\tfrac{1}{2},0^5;0^8)\,,
\end{equation}
for $\E_8\oplus \E_8$ sector. This identifies the geometrical $\SU(3)$ holonomy with a gauge holonomy inside a $\SU(3)$ subgroup of $\E_8\times\E_8$.

\smallskip

\noindent Moreover, at the self-dual radius $T=U=1+i$, even though the action is freely-acting, unlike the type II string orbifold, the heterotic worldsheet worldsheet can have extra massless scalars from the twisted sector and enhanced massless vectors from both the twisted and untwisted states. Nevertheless, these extra massless scalars from the twisted sector are charged under the `quantum symmetry'.

\medskip

\noindent This theory has the following features: It is a freely acting orbifold, hence $\SL(2,\mathbb{Z})_{\text{NS}}$ shold not be broken; hence, we have a 4d $\mathcal{N}=1$ isolated symmetry point without the caveat. Second, the gauge group is of the theory is $\U(1)^6\times(\E_6\times\U(1)^2)\times\E_8$ for our choice of the twisting. Finally, the surviving gravitino transforms in
\begin{equation}\label{eq:Surviving gravitini charge of heterotic string}
    \pm(\tfrac{1}{2},\tfrac{1}{2},\tfrac{1}{2})_{\pm \frac{1}{2}}\,,
\end{equation}
under the left $\SO(6)$ and the $\SO(2)$ in the $\SL(2)$. Hence the superpotential has charge
\begin{equation}\label{eq:superpotential charge of heterotic}
    \pm(1,1,1)_{\pm 1}\,.
\end{equation}
Since the Narain moduli is not charged under the $\SL(2,\mathbb{Z})_{\text{NS}}$, the NS axio-dilaton is not charged under the reflections, and $W$ is not charge under the `quantum symmetry' of the twisted moduli, we find
\begin{equation}\label{eq: Minkovsi of heterotic}
    W=\rm{D}_\ell W=0\,,
\end{equation}
at the isolated symmetry point. Thus, this is a 4d $\mathcal{N}=1$ Minkovski vacuum if there is no non-trivial gauge contribution. Similar construction can be done for the $\mathrm{D}_{16}^+$ lattice as well.
\subsection{Examples from F-theory}
\label{ss:FthyOrbifolds}

As discussed in Section~\ref{ss:d=6}, the moduli space of type IIB compactified on $T^4$ contains the subspace \eqref{Eq: F-theory moduli}, which we reproduce here for convenience
\begin{equation}\label{Eq: F-theory moduli-2}
    \frac{\SL(4,\mathbb{R})}{\SO(4)}\times\frac{\SL(2,\mathbb{R})_S}{\SO(2)_S}\times\frac{\SL(2,\mathbb{R})_\rho}{\SO(2)_\rho}\subset \hat{\mathcal{M}_6}\,.
\end{equation}
The first two factors
\begin{equation}\label{Eq: elliptic fibre}
    \frac{\SL(4,\mathbb{R})}{\SO(4)}\times\frac{\SL(2,\mathbb{R})_S}{\SO(2)_S}\,,
\end{equation}
parametrize flat elliptic fibrations $T^2_{\tau_S}$ over $T^4$, and the corresponding duality group
\begin{equation}\label{Eq: elliptic fibre mapping class}
    \SL(4,\mathbb{Z})\times \SL(2,\mathbb{Z})_S\,,
\end{equation}
is the fibre-preserving mapping class group of $T^4\times T_{\tau_S}^2$. Any discrete $\Gamma \subset \SL(4,\mathbb{Z})\times \SL(2,\mathbb{Z})_S$ is geometric from the F-theory point of view, even though from the type IIB perspective it generically involves S-duality. We may then apply our techniques to study F-theory orbifolds.

\medskip

Choosing $T^4$ to be the triangular torus $T^4=T^2_{\mathrm{A}_2}\times T^2_{\mathrm{A}_2}$ and $\tau_S=\tau_{\rho}=\omega $, we can consider the orbifold
\begin{equation}\label{Eq: F-theory orbifold}
    T^2_{\mathrm{A}_2}\times T^2_{\mathrm{A}_2}\times T^2_{\tau_S=\omega}/(\mathbb{Z}_3\times \mathbb{Z}_3)\,,
\end{equation}
with the first $\mathbb{Z}_3$ rotating the first torus and the fiber, whereas the second one rotates the second torus and the fiber. This corresponds to F-theory compactified on Calabi-Yau threefolds studied in \cite{Hayashi:2018iqb}. The normalizer of this symmetry charges all of the untwisted moduli.

\smallskip

\noindent The `twisted sectors' in this setting are given by the $(\E_6,\E_6)$ conformal matter theory at the $9$ singular points of $T^4$ \cite{Hayashi:2018iqb, DelZotto:2014hpa}. The twisted moduli correspond to the scalars in the tensor branch, each of which is three-dimensional, so we have a total of $27$ moduli. These match the corresponding resolution modes of the $27$ singularities from the F-theory picture. At the orbifold point, the conformal matter theory is strongly interacting 6d SCFT, and the conformal symmetry is spontaneously broken after we tune the moduli in tensor multiplets away from the orbifold points. We interpret this also as an isolated symmetry point in a more general sense, as discussed in Section~\ref{s:StrategyCriticalPts}. Although we believe that the geometry mapping class group \eqref{Eq: elliptic fibre mapping class} is not broken, whether or not the $\SL(2,\mathbb{Z})_{\rho}$ fixes this conformal locus is a more difficult question to answer. We do not have a proof of the statement at this point.

Similar examples can be generated by other F-theory compactification on Calabi-Yau orbifolds ($T^4_{\mathrm{A}^4_1}\times T^2_{\tau_S=i}/\mathbb{Z}_4\times\mathbb{Z}_4$, for instance).

\section{Non-supersymmetric Isolated Symmetry Points}
\label{s:NonSUSYExample}

In this last section, we leverage our techniques and observations from previous ones to identify isolated symmetry points of the scalar field space in non-supersymmetric constructions which are obtained from orbifolds of maximally supersymmetric theories.
This class is the most interesting one to apply our techniques to, because we have otherwise very little information about critical points of $V$ for such theories.

\smallskip

We focus on Riemann-flat compactifications of M-theory (Section~\ref{ss:RFMExamples}). This accommodates every critical point arising in the toroidal Scherk-Schwarz landscape of M-theory found in \cite{Baykara:2026jzs}, extending these results to other flat, smooth spaces with non-trivial (geometric) holonomy. We present explicit 8d, 5d, and 4d~examples in Sections \ref{sss:RFMT3/Z2xZ2}, \ref{sss:RFMT6/Z2xZ2}, and \ref{sss:RFMT7/Z2xZ2xZ2}, respectively. Additionally, in Section~\ref{sss:ImprovedCasimirRFM} we explain how to compute an improved (though still incomplete) version of the one-loop Casimir potential that is manifestly duality invariant. This provides further non-trivial evidence supporting our findings, which were based purely on symmetry arguments.

\subsection{Examples from M-theory on Riemann-flat manifolds}
\label{ss:RFMExamples}

Let us consider M-theory compactified on Riemann-flat manifolds. These smooth spaces, whose main properties are briefly summarized in Section~\ref{sss:RFMs}, can be thought of as $n$-dimensional tori---possibly endowed with a non-trivial spin structure---orbifolded by some freely acting holonomy group. Hence, following the strategy of Section~\ref{s:SymmPple}, we first deduce which part of the duality group of M-theory compactified on $T^n$ survives the quotient and, with this, identify candidate isolated symmetry points in the resulting theory.

\subsubsection{Generalities of Riemann-flat manifolds}\label{sss:RFMs}

Restricting to orientable compact spaces,\footnote{Compactifications of M-theory on non-orientable manifolds can also be considered; see for instance \cite{Aharony:2007du,Montero:2022vva,Melnikov:2026muy} for supersymmetric examples thereof.} a Riemann-flat manifold (RFM) is a flat quotient $M_n= \R^n/\Gamma$, with $\Gamma \subset \SO(n) \ltimes\R^n$ co-compact and freely acting \cite{charlap1986bieberbach}. Therefore, its elements are decomposed as $\gamma=(R_\gamma,\vec{b}_\gamma)$, with $R_\gamma$ being the rotation and $\vec{b}_\gamma$ the shift, whereas the product satisfies
\begin{equation}
\gamma_1\cdot\gamma_2=\big(R_{\gamma_1}R_{\gamma_2},\,\vec b_{\gamma_1}+R_{\gamma_1}\vec b_{\gamma_2}\big)\, .
\end{equation}
$\Gamma$ is generically non-abelian. Its translations, $\Lambda= \Gamma \cap \R^n$, form a maximal abelian normal subgroup and the quotient $\Phi = \Gamma/\Lambda$ is the finite holonomy group. Hence, $M_n \cong T^n/\Phi$, with $T^n =\R^n/\Lambda$ the covering torus, which is not necessarily supersymmetric as some boundary conditions may be anti-periodic for fermions. Furthermore, in a basis $\lbrace \vec e_i \rbrace$, $i=1, \ldots, n$, adapted to $\Lambda$, every $R_\gamma$ is integral, Kaluza-Klein momenta lie in the dual lattice $\Lambda^*$, and M2-branes wrapped on 1-cycles carry windings in $\Lambda$.

The action of $\Gamma$ is free if and only if, for every $\gamma \notin \Lambda$, the equation $(\mathbbm{1}- R_\gamma) \vec y = \vec b_\gamma$ mod $\Lambda$ has no solution. Thus, every non-trivial rotation leaves some direction(s) invariant, along which $\vec b_\gamma$ must have a component that cannot be removed by any lattice translation, i.e., a fractional shift. In particular, only the directions invariant under the whole of $\Phi$ survive as continuous isometries, so that the (continuous part of the) KK gauge group is $\mathrm{U}(1)^{b_1(\mathcal{M}_n)}$, with $b_1$ the dimension of the $\Phi$-invariant subspace.

\smallskip

In this work, we restrict ourselves to RFMs that are also spin, such that they allow for a spin structure. Spin structures can be defined as lifts $\varepsilon:\Gamma\to\Spin(n)$. On the covering torus, they are specified by signs $\varepsilon(\vec e_i)=\pm 1$, namely by a vector $\vec\nu\in\tfrac12\Lambda^*/\Lambda^*$ which must satisfy
\begin{equation}\label{eq:RFMSpinConstraint}
(\mathbbm{1}-R_\gamma)^T\vec\nu\,\in\,\Lambda^*\qquad\forall\,\gamma\in\Phi\,.
\end{equation}
The preserved supercharges then correspond to constant spinors on the cover which are, in addition, invariant under $\varepsilon(\Gamma)$.

\medskip

The duality group of M-theory is typically known only for the sypersymmetric torus (cf.\ Table \ref{Table:MaximalSupergravity}), so that in order to set up our argument from Section~\ref{s:SymmPple} we need to perform the quotient with respect to the minimal\footnote{It is actually important to work on the \emph{minimal} supersymmetric cover. In a larger one, $\Lambda'\subset\Lambda_S$, the same analysis only detects dualities that preserve the untwisted sector of the extra trivial quotient, thus missing those perfectly valid elements that exchange it with the twisted ones.} supersymmetric cover rather than on $T^n$, which may break supersymmetry. Accordingly, given $\varepsilon$, this is $\widetilde{T}^n=\R^n/ \Lambda_S$, with
\begin{equation}\label{eq:RFMSusyCover}
\Lambda_S=\ker\big(\varepsilon|_\Lambda\big)=\lbrace\vec\lambda\in\Lambda\,|\,\vec\nu\cdot\vec\lambda\in\Z\rbrace\,,\qquad \Lambda=\Lambda_S+\Z\,\vec u\,,
\end{equation}
a sublattice of index at most two, where $\vec u$ is any representative of the non-trivial class of $\Lambda/\Lambda_S\cong \Z_2^{\rm SS}$, e.g., $\Vec{u}= \Vec{e}_k$ with $\vec \nu \cdot \vec e_k\in \Z+\tfrac12$. On $\widetilde T^n$ fermions are periodic and the parent theory is maximal supergravity, with U-duality group $\mathrm{E}_{n(n)}(\Z)$. The RFM can be then equivalently viewed as the orbifold $M_n \cong \widetilde T^n/ \widetilde\Phi$ by the fermionic lift of the holonomy group, $\widetilde\Phi=\Gamma/\Lambda_S$, whose elements are triplets $(R_\gamma, \vec b_\gamma; \varepsilon(\gamma))$ defined modulo $\Lambda_S$. It is thus a central extension
\begin{equation}\label{eq:RFMExtension}
1\to\Z_2^{\rm SS}\to\widetilde\Phi\to\Phi\to1\,,
\end{equation}
which need not be split. In particular, it contains the generator $u=(\mathbbm{1},\vec u;-\mathbbm{1})=(-1)^F\circ \mathsf{t}_{\vec u}$ of the Scherk-Schwarz $\Z_2$-group, which is a central element (see Section~\ref{sss:ScherkSchwarz}).

\smallskip

The part of the duality group of M-theory on $\widetilde T^n$ that survives on $M_n$ is the normalizer of $\widetilde\Phi$, modulo $\widetilde\Phi$ itself, cf.\ Section~\ref{sss:NormalizerRule}. To illustrate how this prescription will be implemented in practice, consider for simplicity orientation-preserving elements $A \in \SL(n,\Z)$, possibly accompanied by a continuous translation $\vec c$ in the parent theory. Then, the normalizer rule requires
\begin{equation}\label{eq:RFMNormalizer}
(A,\vec c)\,\tilde g\,(A,\vec c)^{-1}=\big(AR_g A^{-1},\,A\vec b_g+(\mathbbm{1}-AR_g A^{-1})\vec c\,;\,\mathsf S_A\,\varepsilon(g)\,\mathsf S_A^{-1}\big)\,\in\,\widetilde\Phi\qquad\forall\,\tilde g\in\widetilde\Phi\,,
\end{equation}
with $\mathsf S_A$ a lift of $A$ to $\Spin(n)$. Here, the translational parts should be matched modulo $\Lambda_S$, and the requirement that the lift be preserved is therefore built in. In particular, $A$ must preserve $\Lambda_S$, namely the spin structure. In the examples below, the condition \eqref{eq:RFMNormalizer} reduces to a finite number of congruence constraints on $A$ and to the permutations of the eigenspaces of $\Phi$ that preserve $\widetilde\Phi$. Non-geometric dualities lead to similar considerations, as we will see.

\subsubsection{M-theory on $T^3/\Z_2\times\Z_2$}\label{sss:RFMT3/Z2xZ2}

Consider M-theory compactified on the Hantzsche-Wendt manifold \cite{Hantzsche1935-um}. The latter is a 3d Euclidean space that arises as a non-trivial fibration of the Klein bottle over $S^1/\Z_2$, and it is the only orientable 3d RFM whose holonomy group leaves no direction invariant, i.e., with $b_1=0$ \cite{charlap1986bieberbach}.\footnote{This is in fact crucial, as for 3d RFMs with $b_1>0$ there is always a geometric modulus, namely the relative size of the invariant block, that is neutral under the geometric part of the parent duality group. Therefore, since the latter is a direct product, non-geometric dualities cannot help in this respect and thus no other isolated symmetry point of this kind can arise from M-theory on RFMs in eight dimensions.} In the notation of Section~\ref{sss:RFMs}, it is the orbifold $\R^3/\Gamma$, with $\Gamma$~generated~by
\begin{equation}\label{eq:HWGenerators}
\alpha=\big(R_\alpha,\,\tfrac12\vec e_1\big)\,,\qquad \beta=\big(R_\beta,\,\tfrac12(\vec e_1+\vec e_2+\vec e_3)\big)\,,
\end{equation}
where $R_\alpha={\rm diag}(1,-1,-1)$ and $R_\beta={\rm diag}(-1,1,-1)$, with $\vec e_i$ the canonical basis. Then, $\beta \alpha=\big(R_{\beta\alpha},\tfrac12(\vec e_2+\vec e_3)\big)$ with $R_{\beta\alpha}={\rm diag}(-1,-1,1)$, and the torus lattice $\Lambda=\langle\vec e_1,\vec e_2,\vec e_3\rangle$ is generated by the squares $\alpha^2=\vec e_1$, $\beta^2=\vec e_2$ and $(\beta\alpha)^2=\vec e_3$. Consequently, the holonomy group is $\Phi=\{\mathbbm{1},R_\alpha,R_\beta,R_{\beta\alpha}\}\cong\Z_2\times\Z_2$, namely the three $\pi$-rotations around the $\vec e_i$ axes. In particular, $\Phi$-invariance forces a diagonal metric, $G_{ij}={\rm diag}(L_1^2,L_2^2,L_3^2)$, with $L_i=|\vec e_i|$.

\smallskip

The spin structure is, in this case, completely fixed. Indeed, the lift of a $\pi$-rotation around a single axis squares to $-\mathbbm{1}$, such that $\varepsilon(\vec e_i)= \varepsilon(\gamma_i)^2=-1$ for $i=1,2,3$, i.e., $\vec\nu=\tfrac12\sum_i\vec e_*^{\,i}$, with $\vec e_*^{\,i}$ the dual basis. Hence, the minimal supersymmetric cover is $\widetilde T^3=\R^3/\Lambda_S$, where
\begin{equation}\label{eq:HWCover}
\Lambda_S=\Big\lbrace w^i\vec e_i\ \Big|\ \sum_iw^i\in2\Z\Big\rbrace=\big\langle 2\vec e_1,\ \vec e_1+\vec e_2,\ \vec e_1+\vec e_3\big\rangle\,,
\end{equation}
such that one may take $\vec u=\vec e_1\equiv\vec e_2\equiv\vec e_3\ \ ({\rm mod}\ \Lambda_S)$. Its overall volume, on the other hand, is given by $\mathcal{V}_{\widetilde T^3}=2L_1L_2L_3$. Notice that $\Lambda_S$ is tilted with respect to the eigenspaces of $\Phi$, a fact that will play an important role below. The lifted holonomy group $\widetilde\Phi=\Gamma/\Lambda_S$ has order eight, and is generated, in the original lattice basis and without loss of generality,\footnote{The four choices of signs for the lifts of $\alpha$ and $\beta$ are related by half-translations $\mathsf{t}_{\vec e_j/2}$, which normalize $\Gamma$.} by
\begin{equation}\label{eq:HWHoltil}
\tilde\alpha=\big(R_\alpha,\,\tfrac12\vec e_1;\,i\sigma_1\big)\,,\qquad \tilde\beta=\big(R_\beta,\,\tfrac12(\vec e_1+\vec e_2+\vec e_3);\,i\sigma_2\big)\,,\qquad
\tilde\alpha^2=\tilde\beta^2=(\tilde\beta\tilde\alpha)^2\equiv u\,,
\end{equation}
with $u=(\mathbbm{1},\vec u;-\mathbbm{1})=(-1)^F\circ \mathsf{t}_{\vec u}$ the Scherk-Schwarz generator. Moreover, since the lifts $i \sigma_k$ of rotations around different axes anti-commute, \eqref{eq:RFMExtension} does not split and $\widetilde\Phi\cong Q_8$ is the quaternion group, $\{\pm\mathbbm{1},\pm i\sigma_1,\pm i\sigma_2,\pm i\sigma_3\}$. Regarding the moduli, besides the lengths $L_i$ we have the axion $\widetilde C_{123}$ of the 3-form along $\widetilde T^3$, which combines with $\mathcal{V}_{\widetilde T^3}$ into the axio-volume
\begin{equation}\label{eq:HWTau}
\tilde\tau=\widetilde C_{123}+i\,\mathcal{V}_{\widetilde T^3}\,.
\end{equation}
The remaining two scalars are the shape moduli $\hat G_{ii}=L_i^2/(\mathcal{V}_{T^3})^{2/3}$, subject to $\hat G_{11}\hat G_{22}\hat G_{33}=1$.

\smallskip Next, we study which duality symmetries survive the orbifold procedure. To that end, we should recall that in 8d the U-duality group of M-theory splits into geometric $\SL(3, \Z)$ and non-geometric $\SL(2, \Z)$ subgroups (cf.\ Section~\ref{ss:d=8}), which moreover commute. The former acts on the moduli $\hat G_{ii}$ via the fundamental representation, whereas the latter acts on the axio-volume \eqref{eq:HWTau} by fractional linear transformations. We consider each of them in turn.

\paragraph{The geometric duality subgroup.} We look for those $A\in\SL(3,\Z)$, possibly accompanied by a continuous translation $\vec c$, satisfying \eqref{eq:RFMNormalizer}. The rotational part requires $AR_gA^{-1}=R_{g'}$ with $R_g,R_{g'}\in\Phi$. The centralizer of $\Phi$ in $\SL(3,\Z)$ is $\Phi$ itself, since only diagonal matrices commute with all three $\pi$-rotations, whereas the normalizer consists of all signed permutations with unit determinant, because $AR_gA^{-1}$ is itself a $\pi$-rotation around $A\vec e_g$, with $\vec e_g$ the axis fixed by $R_g$. There are 24 of those, forming $S_4$. The translational and spin conditions are not automatic, since the translation components must be matched modulo the tilted lattice $\Lambda_S$ using a single compensating $\vec c$, and the lifts transform as $\mathsf S_A\,(i\sigma_k)\,\mathsf S_A^{-1}=s_k\,i\sigma_{\pi(k)}$ for $A\vec e_k=s_k\vec e_{\pi(k)}$ with $s_k=\pm1$. One can, however, easily show that a suitable $\vec c\in\tfrac14\Lambda$ exists for each of the 24 elements, so that they all normalize $\widetilde\Phi$. Modding out by the holonomy itself, which acts trivially on the resulting orbifold, the geometric duality group is
\begin{equation}\label{eq:HWGeomGroup}
S_4/(\Z_2\times\Z_2)\,\cong\,S_3\,\cong\,{\rm Out}(Q_8)\,,
\end{equation}
where the elements that do not permute the three non-trivial generators of $\widetilde\Phi$ are inner automorphisms of $Q_8$ and hence pure gauge. This $S_3$ permutes the lengths $L_i$ and leaves $\tilde \tau$ invariant, since $\det A=1$. Moreover, the two independent shape moduli transform in its two-dimensional standard representation, so that there is no such neutral modulus, as anticipated. Note that $S_3$ acts on the eigenaxes $\vec e_i$ of the holonomy, and not on the tilted basis of $\Lambda_S$.

\paragraph{The non-geometric duality subgroup.} Consider now $B\in\SL(2,\Z)$, which commutes with $\SL(3,\Z)$ and acts on the doublets of momenta and M2-brane windings. Since the translational part of $g\in\widetilde\Phi$ only acts through its momentum component, we find \cite{Baykara:2026jzs}
\begin{equation}\label{eq:HWBConj}
B\,\tilde g\,B^{-1}=\big(R_g,\,(a\,\vec b_g,\,b\,\vec b_g);\,\varepsilon(g)\big)\,,\qquad B=\begin{pmatrix}a&b\\ c&d\end{pmatrix}\in\SL(2,\Z)\,,
\end{equation}
where the second entry is a $\mathrm{U}(1)$ translation of the winding charges. This is equivalent to $\tilde g$ up to gauge transformations of the covering theory if there exist $\vec c_t,\vec c_w$ such that, for $g=\alpha,\beta$,
\begin{equation}
(a-1)\,\vec b_g+(\mathbbm{1}-R_g)\,\vec c_t\,\in\,\Lambda_S\,,\qquad b\,\vec b_g+(\mathbbm{1}-R_g)\,\vec c_w\,\in\,\Lambda_S\,.
\end{equation}
Both are of the form $k\,\vec b_g+(\mathbbm{1}-R_g)\vec c\in\Lambda_S$, with $k=a-1$ and $k=b$, respectively. For $\vec c=(c_1,c_2,c_3)$ they read $(\tfrac k2,\,2c_2,\,2c_3)\in\Lambda_S$ and $(\tfrac k2+2c_1,\,\tfrac k2,\,\tfrac k2+2c_3)\in\Lambda_S$, which require $k$ to be even and then admit the solution $\vec c=(\tfrac k4,\tfrac k4,0)$. Therefore, $a$ is odd and $b$ is even, i.e.,
\begin{equation}
\SL(2,\Z)\ \longrightarrow\ \Gamma^0(2)=\big\lbrace b\equiv0\ ({\rm mod}\ 2)\big\rbrace\,.
\end{equation}
Notice that, in terms of the basis $\{2\vec e_1,\,\vec e_1+\vec e_2,\,\vec e_1+\vec e_3\}$ of $\Lambda_S$, the translation vectors are quarter-shifts. Hence, one would naively expect that only the level-four subgroup $a\equiv d\equiv1$, $b\equiv0$ (mod 4) survives, obtained by demanding $(a-1)\,\vec b_g\in\Lambda_S$ and $b\,\vec b_g\in\Lambda_S$ with $\vec c=\vec 0$. This is, however, too restrictive. For $k=2m$, the mismatch along the axis fixed by $R_g$, e.g., $m\,\vec e_1$ for $g=\alpha$, belongs to $\Lambda_S$ only for even $m$, but $m(\vec e_1+\vec e_2)\in\Lambda_S$ for any $m$. Thanks to the tilting, $\vec e_1\equiv\vec e_2\equiv\vec e_3$ mod $\Lambda_S$, and the mismatch can be then compensated by a continuous translation along an orthogonal axis, which is what $\vec c=(\tfrac k4,\tfrac k4,0)$ achieves for both generators. Therefore, the full $\Gamma^0(2)$ survives.

\paragraph{An isolated symmetry point.} In summary, the unbroken duality group of M-theory on $T^3/\Z_2\times \Z_2$ contains $S_3 \times \Gamma^0(2)$ acting non-trivially on the four moduli of the non-supersymmetric 8d theory. Thus, take the special point
\begin{equation}\label{eq:HWMuStar}
L_1=L_2=L_3\,,\qquad \tilde\tau=1+i\,,
\end{equation}
which has Planckian size, $\mathcal{V}_{\widetilde T^3}=1$. It is fixed by the whole of $S_3$ and by the $\Gamma^0(2)$ element $TST^{-1}= \left(\begin{smallmatrix}1&-2\\ 1&-1\end{smallmatrix}\right)$, which acts on $\delta\tilde\tau$ as $1/(\tilde\tau-1)^2=-1$. Consequently, the tangent space at \eqref{eq:HWMuStar} has no invariant directions and it gives an isolated symmetry point.

\subsubsection{M-theory on $T^6/\Z_2\times\Z_2$}\label{sss:RFMT6/Z2xZ2}

We now consider the very same orbifold group $\Gamma = \Z_2 \times \Z_2$ of Section~\ref{ss:FreeSusyMThyOrbifold}, with generators \eqref{eq:FlatCY3G} and holonomy \eqref{eq:FlatCY3P}, but this time endowed with a different spin structure such that supersymmetry is completely broken in the resulting 5d theory. Recall that, since $g_k^2= \mathsf{t}_{\vec e_{k+3}}$ and the lifts \eqref{eq:FlatCY3Lifts} square to $\mathbbm{1}$, we always have $\varepsilon(\vec e_{k+3})= +1$, whereas $\varepsilon(\vec e_k)=\pm1$, $k=1,2,3$, remain unconstrained. The supersymmetric choice corresponds then to $\varepsilon(\vec e_k)=+1$ for all $k$. Here, we take instead 
\begin{equation}\label{eq:FlatCY3SSSpin}
\varepsilon(\vec e_k)=-1\,,\quad \varepsilon(\vec e_{k+3})=+1\,,\qquad\text{i.e.}\qquad \vec\nu=\tfrac12\big(\vec e_*^{\,1}+\vec e_*^{\,2}+\vec e_*^{\,3}\big)\,,
\end{equation}
which is manifestly invariant under permutations of the three elliptic curves. Every constant spinor on the cover is therefore odd under $\mathsf{t}_{\vec e_1}$, so that all supercharges are broken. As in the Hantzsche-Wendt case, the minimal supersymmetric cover $\widetilde T^6 =\R^6/\Lambda_S$ (cf.\ \eqref{eq:RFMSusyCover}) is tilted with respect to the eigenspaces of $\Phi$,
\begin{equation}\label{eq:FlatCY3SSCover}
\Lambda_S=\Big\lbrace \textstyle\sum_{i=1}^6 w^i\vec e_i\ \Big|\ w^1+w^2+w^3\in2\Z\Big\rbrace\,,\qquad \vec u=\vec e_1\equiv\vec e_2\equiv\vec e_3\ \ ({\rm mod}\ \Lambda_S)\,,
\end{equation}
with $\mathcal{V}_{\widetilde T^6}= 2t^1t^2t^3$. Since $g_k^2\in\Lambda_S$, the lifted holonomy group $\widetilde\Phi=\Gamma/\Lambda_S$ is generated by $\tilde g_k=(R_k,\vec b_k;\varepsilon(g_k))$ with $\tilde g_k^2=\mathbbm{1}$ and $u=(\mathbbm{1},\vec u;-\mathbbm{1})=(-1)^F\circ \mathsf{t}_{\vec u}$, so that \eqref{eq:RFMExtension} splits and $\widetilde\Phi\cong\Z_2^{\rm SS}\times\Z_2\times\Z_2$, in contrast with the quaternion group found in Section~\ref{sss:RFMT3/Z2xZ2}. The moduli are the same 18 untwisted scalars as in the supersymmetric case, except that the axio-volume \eqref{eq:MaxSugra5dTau} is now that of the cover, $\tilde\tau=\tilde C_{123456}+i\,\mathcal V_{\widetilde T^6}$.

\smallskip

We now look for the duality symmetries of the maximal theory on $\widetilde T^6$ that survive the quotient by $\widetilde\Phi$, using the same strategy as in Section~\ref{ss:FreeSusyMThyOrbifold} but with the translational parts of \eqref{eq:FlatCY3NormCond} matched modulo $\Lambda_S$ instead of $\Lambda$, as prescribed by \eqref{eq:RFMNormalizer}.

\paragraph{The geometric duality subgroup.} Take $A= \pi \cdot (L_1\oplus L_2\oplus L_3)$ as in \eqref{eq:FlatCY3ABlocks}, where we restrict to $\det L_k=1$ for simplicity.\footnote{We remark that, unlike in the supersymmetric case, pairs of blocks with $\det L_k=-1$ are now allowed by the choice of spin structure \eqref{eq:FlatCY3SSSpin}. We will not need them for our purposes here.} Permutations preserve $\vec \nu$, whereas for the 2$\times $2 blocks the condition that $A$ preserves $\Lambda_S$ reads $\vec \nu \cdot A \vec e_i\in \vec \nu \cdot \vec e_i+ \Z$ for all $i$, which gives $a_k$ odd and $b_k$ even. Hence, once again, we must take $L_k \in \Gamma^0(2)$. For the translational part, the new feature is that even if the mismatch of \eqref{eq:FlatCY3NormCond} is a lattice vector of $\Lambda$ it may lie outside of $\Lambda_S$, thereby containing an unwanted $(-1)^F$. For $b_k=2m_k$, the mismatch is $m_k \vec e_k$ modulo $\Lambda_S$ for the two generators $g_\ell$, $\ell\neq k-1$ (with indices defined again mod 3), whose translation has a component along $\vec e_{k+3}$, and it is odd whenever $m_k$ is. This can be absorbed by a continuous translation 
\begin{equation}\label{eq:FlatCY3SSCompensator}
\vec c=\tfrac12\sum_{k=1}^3m_k\,\vec e_{k-1}\,,
\end{equation}
since $(\mathbbm{1}-R_{g_\ell})\vec c$ then supplies exactly $m_k \vec e_{k-1}$ for those same generators, and $\vec e_k +\vec e_{k+1} \in \Lambda_S$. This is possible thanks to the tilting of $\Lambda_S$, which allows us to trade $\vec e_k$ for $\vec e_{k-1}$, and it is the same mechanism that was at work in the non-geometric sector of Section~\ref{sss:RFMT3/Z2xZ2}. For instance, the rotation $J_1: z_1\to iz_1$ at $U_1=1+i$ acts with $L_1=\left(\begin{smallmatrix}-1&-2\\ 1&1\end{smallmatrix}\right)$, and yields the mismatch $-\vec e_1$ for $g_1,g_2$, and zero for $g_3$. It is compensated by $\vec c=\tfrac12\vec e_3$, since $(\mathbbm{1}-R_1)\vec c=(\mathbbm{1}-R_2)\vec c=\vec e_3$ and $\vec e_3-\vec e_1\in\Lambda_S$. The same holds cyclically for $J_2$ and $J_3$. By contrast with Section~\ref{ss:FreeSusyMThyOrbifold}, where $\vec c=0$ sufficed, \eqref{eq:FlatCY3SSCompensator} is therefore essential.

For the permutations, the cyclic element $\pi_{\rm c}$ conjugates $g_k\mapsto g_{k+1}$ with $\vec c=0$ and maps $\vec\nu$ to itself, while $\pi_{12}$ requires again $\vec c_{12}=\tfrac14(\vec e_4+\vec e_5+\vec e_6)$. Finally, the pure translations that normalize $\widetilde\Phi$ are those generated by $\mathsf{t}_{\vec e_{k+3}/2}$ and $\mathsf{t}_{\vec c_*}$, with $\vec c_*=\tfrac12(\vec e_1+\vec e_2+\vec e_3)$, where $\mathsf{t}_{\vec c_*}^2=\mathsf{t}_{\vec u}\cong(-1)^F$ modulo $\widetilde\Phi$. They form $\Z_2^{\,3}\times\Z_4$, rather than $\tfrac12\Lambda/\Lambda\cong\Z_2^{\,6}$ as in the supersymmetric case, and they act trivially on the moduli. All in all, the normalizer in $\SL(6,\Z)$, restricted to $\det L_k=1$, is an extension
\begin{equation}\label{eq:FlatCY3SSGeomGroup}
1\ \to\ \Z_2^{\,3}\times\Z_4\ \to\ \mathcal N_{\rm geo}(\widetilde\Phi)\ \to\ \big(\Gamma^0(2)_{U_1}\times\Gamma^0(2)_{U_2}\times\Gamma^0(2)_{U_3}\big)\rtimes S_3\ \to\ 1\,,
\end{equation}
and $\mathcal N_{\rm geo}(\widetilde\Phi)/\widetilde\Phi$ is the geometric duality group of the orbifold theory. As before, all its individual elements leave $\tilde\tau$ inert, which can only be fixed by non-geometric symmetries.

\paragraph{The non-geometric duality subgroup.} Consider $B \in \SL(2, \Z)_\mathcal{V}$ acting on $\widetilde T^6$ as in \eqref{eq:FlatCY3BConj}. Now $B$ must also normalize the central element $u=(\mathbbm{1},\vec u;-\mathbbm{1})$ of $\widetilde\Phi$, which is mapped to $B u B^{-1}=(\mathbbm{1},(a\,\vec u,\,b\,\vec u);-\mathbbm{1})$. This is equivalent to $u$ modulo $\Lambda_S$ if and only if $a \in 2\Z+1$ and $b\in 2\Z$, i.e., $B\in \Gamma^0(2)$. Conversely, since the translations of $\tilde g_k$ lie along $\vec e_4, \vec e_5, \vec e_6$, for which $\vec \nu$ vanishes, any $B \in \Gamma^0(2)$ satisfies $(a-1) \vec b_g\in \Lambda_S$ and $b\,\vec b_g\in\Lambda_S$ with $\vec c=0$. Hence, the same $\Gamma^0(2)\subset \SL(2, \Z)_{\mathcal{V}}$ as in the supersymmetric case survives, even if here it already follows from the Scherk-Schwarz constraint, cf.\ Section~\ref{sss:ScherkSchwarz}.

\paragraph{An isolated symmetry point.} The unbroken duality group thus contains $\Gamma^0(2)^3\rtimes S_3$ as well as a non-geometric $\Gamma^0(2)$, acting on the same 18 moduli as before. Consider the point
\begin{equation}\label{eq:FlatCY3SSMuStar}
U_1=U_2=U_3=1+i\,,\qquad t^1=t^2=t^3\,,\qquad C_{ijk}=0\,,\qquad \tilde\tau=1+i\,,
\end{equation}
at which $\mathcal{V}_{\widetilde T^6}=1$, i.e., $\mathcal{V}_{T^6/\Phi}= \tfrac18$ in 11d Planck units. Its stabilizer includes the rotations $J_k$ accompanied by \eqref{eq:FlatCY3SSCompensator}, the permutations $S_3$, and the non-geometric element $TST^{-1}$, which maps $\tilde\tau\mapsto\tfrac{\tilde\tau-2}{\tilde\tau-1}$. Hence, as in the supersymmetric setup, no direction is invariant and \eqref{eq:FlatCY3SSMuStar} persists as an isolated symmetry point. The latter must also be a critical point of the scalar potential generated at one loop by quantum effects, as per our argument in Section~\ref{s:SymmPple}.

\subsubsection{M-theory on $T^7/\Z^3_2$}\label{sss:RFMT7/Z2xZ2xZ2}

As our last example, we revisit again the orbifold construction of Section~\ref{ss:4dN=1MThyOrbifold}, with generators specified by \eqref{eq:FlatG2G}. This time, however, we consider a non-trivial spin structure on top of it, which therefore breaks all the supersymmetries in 4d. The allowed choices are nevertheless constrained since, as explained in that section, the lattice directions  $\vec e_4,\ldots,\vec e_7$ must be periodic for both bosons and fermions. The three other axes remain unconstrained, and here we take\footnote{Among the possible choices, we singled out \eqref{eq:FlatG2SSSpin} because it is the only one that is fixed by the collineation \eqref{eq:FlatG2Sigma} while avoiding some tilting of the minimal supersymmetric lattice with respect to the eigenaxes of $\Phi$. This implies, in turn, that the analysis of Section~\ref{ss:4dN=1MThyOrbifold} carries over with minimal modifications.}
\begin{equation}\label{eq:FlatG2SSSpin}
\varepsilon(\vec e_3)=-1\,,\quad \varepsilon(\vec e_{i})=+1\,,\ \ i\neq3\,,\qquad\text{i.e.}\qquad \vec\nu=\tfrac12\,\vec e_*^{\,3}\,,
\end{equation}
together with the lifts $\varepsilon(\gamma_\ell)=\mathsf s_\ell$, as before. Accordingly, every constant spinor on $T^7$ is odd under $\mathsf{t}_{\vec e_3}$, such that all supercharges are broken and the gravitini acquire masses of $\mathcal{O}(L_3^{-1})$. In contrast with Section~\ref{sss:RFMT6/Z2xZ2}, the minimal supersymmetric cover is not tilted, since
\begin{equation}\label{eq:FlatG2SSCover}
\Lambda_S=\Big\lbrace \textstyle\sum_{i=1}^7 w^i\vec e_i\ \Big|\ w^3\in2\Z\Big\rbrace\,,\qquad \vec u=\vec e_3\,,
\end{equation}
i.e., $\widetilde T^7=\R^7/\Lambda_S$ is again a rectangular torus, with its third side doubled and $\mathcal V_{\widetilde T^7}=2L_1\cdots L_7$. Since the squares $\gamma_\ell^2$ and the commutators of the generators lie all along periodic directions, $R_\ell \vec e_3=\pm \vec e_3 \equiv \vec e_3$ mod $\Lambda_S$, and both these and the Scherk-Schwarz generator $(-1)^F \circ \mathsf{t}_{\vec e_3}$ commute with each other, the lifted holonomy group $\widetilde\Phi=\Gamma/\Lambda_S$ splits and becomes isomorphic to $\Z_2^4$. The moduli are the same 14 untwisted scalars as in the supersymmetric case, but normalized with respect to the cover, namely
\begin{equation}\label{eq:FlatG2TaTilde}
\widetilde T_\ell=\int_{\widetilde T^3_\ell}\big(C_3+i\,\varphi\big)=\begin{cases}2\,T_\ell & \text{if }\ 3\in\ell\,,\\ \ \ T_\ell & \text{if }\ 3\notin\ell\,,\end{cases}
\end{equation}
where $\widetilde T^3_\ell$ is spanned by the primitive vectors of $\Lambda_S$ along the axes of $\ell$.

\smallskip

As in previous examples, we next look for the duality symmetries of the maximal theory on $\widetilde T^7$ that survive the quotient by $\widetilde\Phi$. We follow closely the analysis of Section~\ref{ss:4dN=1MThyOrbifold}. 

\paragraph{The geometric duality subgroup.} The signed permutations in \eqref{eq:FlatG2GeomGroup} are the elements of $\Phi$ and $\sigma \Phi$. All of them map $\vec e_3 \mapsto \pm \vec e_3$, so that they preserve both $\Lambda_S$ and the Scherk-Schwarz generator $u$. Moreover, the shifts \eqref{eq:FlatG2G}, as well as the compensating translation $\vec c_\sigma$ in \eqref{eq:FlatG2Sigma}, lie along $\vec e_4,\ldots,\vec e_7$, which are unaffected by the extra twist. Hence, every mismatch found in the supersymmetric case already belongs to $\Lambda_S$, and both $\Phi$ and $\sigma$ survive unchanged. Instead, a twist along $\vec e_1$ or $\vec e_2$ would be mapped by $\sigma$ into the other one, thus leaving only $\Phi$. The pure translations, on the other hand, must now satisfy $(\mathbbm{1}-R_\ell)\vec c\in\Lambda_S$ for all $\ell$, which requires $c_i\in\tfrac12\Z$ for $i\neq3$, but $c_3\in\Z$. They are therefore generated by $\mathsf{t}_{\vec e_i/2}$, $i\neq 3$, together with $\mathsf{t}_{\vec e_3}=(-1)^F\circ u\cong(-1)^F$ modulo $\widetilde\Phi$, whereas $\mathsf{t}_{\vec e_3/2}$ maps $\tilde\gamma_\ell\mapsto u\,\tilde\gamma_\ell$ whenever $R_\ell$ reflects $\vec e_3$, i.e., it relates different lifts. Finally, $P$ also survives, since $P\,u\,P^{-1}=(-1)^F\circ \mathsf{t}_{-\vec e_3}\equiv u$ modulo $\Lambda_S$. All in all, the geometric duality group coincides with \eqref{eq:FlatG2GeomGroup}, except that $\tfrac12\Lambda/\Lambda\cong\Z_2^{7}$ is replaced by $\Z_2^{6}\times\Z_2^{\rm SS}$. In particular, it still acts on the moduli only through $\sigma$.

\paragraph{The non-geometric duality subgroup.} For the elements $\tilde\gamma_\ell$, \eqref{eq:FlatG2BConj} applies verbatim, and whenever $B\in\Gamma^0(2)_\ell$ the resulting mismatches are integer combinations of $\vec e_4,\ldots,\vec e_7\in\Lambda_S$. The new ingredient is the Scherk-Schwarz element, which has no rotational part and hence admits no compensating gauge transformation. For $B\in\SL(2,\Z)_\ell$ with $3\in\ell$, one finds
\begin{equation}\label{eq:FlatG2SSBConj}
B\,u\,B^{-1}=\big(\mathbbm{1},\,(a\,\vec e_3,\,b\,\vec e_3);\,-\mathbbm{1}\big)\,,\qquad B=\begin{pmatrix}a&b\\ c&d\end{pmatrix}\in\SL(2,\Z)_\ell\,,
\end{equation}
whereas $u$ is inert under $\SL(2,\Z)_\ell$ for $3\notin\ell$. Since $\vec e_3$ is a half-period of $\widetilde T^7$, this is equivalent to $u$ modulo $\Lambda_S$ if and only if $B\in\Gamma^0(2)_\ell$. Hence, we conclude that the non-geometric duality group is again \eqref{eq:FlatG2SL2Remnant}, now acting on the $\widetilde T_\ell$ of \eqref{eq:FlatG2TaTilde}. Moreover, $B_{*,\ell}$ commutes with $(-1)^F$, and its compensating $\mathrm{U}(1)\subset\SU(8)$ transformation commutes with the lifts $\mathsf s_\ell$, so that the seven elliptic elements \eqref{eq:FlatG2Bstar} survive the twist, with $B_{*,\ell}^2=P\,R_\ell$ as before.

\paragraph{An isolated symmetry point.} The unbroken duality group thus contains $\prod_\ell\Gamma^0(2)_\ell\rtimes\Z_2^\sigma$, exactly as in the supersymmetric case, now acting on the 14 moduli of the non-supersymmetric 4d theory. Consider the point
\begin{equation}\label{eq:FlatG2SSMuStar}
\widetilde T_\ell=1+i\quad\forall\,\ell\qquad\Longleftrightarrow\qquad L_3=\tfrac12\,,\quad L_{i\neq3}=1\,,\qquad C_3=\widetilde\varphi\,,
\end{equation}
where $\widetilde\varphi$ denotes \eqref{eq:FlatG2Phi} written in the basis of $\Lambda_S$, and the equivalence follows as for \eqref{eq:FlatG2MuStar}. Geometrically, $\widetilde T^7$ is the unit cubic torus, with $\mathcal V_{\widetilde T^7}=1$, i.e., $\mathcal V_{T^7/\Phi}=\tfrac1{16}$ in 11d Planck units, and the gravitini have Planckian masses $\pi/L_3=2\pi$. As in Section~\ref{sss:RFMT6/Z2xZ2}, the only difference with respect to \eqref{eq:FlatG2MuStar} lies in the normalization of the moduli. Since each $B_{*,\ell}$ flips the sign of $\delta\widetilde T_\ell$, no direction is invariant under the stabilizer, and \eqref{eq:FlatG2SSMuStar} persists as an isolated symmetry point. Interestingly, the same would hold for a twist along $\vec e_1$ or $\vec e_2$. In contrast with Section~\ref{ss:4dN=1MThyOrbifold}, however, there is no longer any supersymmetry protecting the moduli, and a non-trivial potential is generated by quantum effects. Still, due to symmetry reasons, the locus \eqref{eq:FlatG2SSMuStar} must be a critical point thereof.

\subsection{Non-trivial tests via the one-loop Casimir potential}\label{sss:ImprovedCasimirRFM}

By the argument of Section~\ref{s:SymmPple}, the isolated symmetry points \eqref{eq:HWMuStar}, \eqref{eq:FlatCY3SSMuStar}, and \eqref{eq:FlatG2SSMuStar} must be critical for any potential generated by quantum effects. Since supersymmetry is broken, such a potential is generically non-vanishing, and its leading contribution is given by the one-loop Casimir energy of the Kaluza-Klein towers of eleven-dimensional supergravity, which has been computed recently in several non-supersymmetric settings. For Scherk-Schwarz reductions of pure 5d supergravities, it is finite, scales as $R^{-4}$ and is negative semidefinite with no critical points, vanishing only if some supersymmetry is preserved \cite{DallAgata:2024ijh}.\footnote{See also \cite{Cremmer:1979uq,Rohm:1983aq,Fabinger:2000jd,DallAgata:2012tne,Catino:2013ppa} for earlier works on the subject.} For maximal supergravity on Riemann-flat manifolds of dimensions 3 to 7, including the Hantzsche-Wendt space, all KK levels can be resummed into closed expressions in terms of Epstein zeta functions \cite{DallAgata:2025jii}. The potential is again found to be negative in all examples considered, and to run away as a power law in the internal radii. Moreover, a general formula for the local Casimir stress-energy of an arbitrary RFM shows that it localizes on the submanifolds fixed by the holonomy $\Phi$, where it can be negative \cite{ValeixoBento:2025yhz}. This negative sign is the reason why fluxes were invoked in this context: their positive energy can balance the Casimir term and stabilize the volume, which potentially leads to AdS/dS vacua with Ricci-flat internal spaces\footnote{Unfortunately, all these examples essentially involve Planckian radii and one cannot be confident that there are no important non-supersymmetric corrections which invalidate them.}\cite{Aparici:2025kjj,Aparici:2026qme,ValeixoBento:2025yhz,Aparici:2026wdm}.

\smallskip

Our setting differs from these examples. Since all KK masses scale uniformly with the size of the manifold, the resulting one-loop potential is, at fixed shape, a pure power of the volume and independent of the 3-form axions. It therefore cannot be critical along the axio-volume direction.  We have argued that, even without a flux, a corrected Casimir term, which is duality invariant, must have a critical point at Planckian moduli. It is natural to ask whether one can see how such a duality-invariant Casimir term arises.

In this section, we show that a correction due to contribution of wrapped branes to the Casimir can yield a duality invariant term (though it is not the fully corrected Casimir term).  We consider the one loop effect of integrating out states:
\begin{equation}\label{eq:VCasGeneral}
V_{\rm Cas}=\frac12\int\!\frac{d^dp}{(2\pi)^d}\sum_I(-1)^{F_I}\sum_{Q}d_I(Q)\,\log\!\big(p^2+M_Q^2\big)\,,
\end{equation}
where $d$ is the number of non-compact dimensions, $I$ runs over the polarizations, $Q$ over the charges of the parent theory on the supersymmetric cover $\widetilde T^n$, with fermions lying on a lattice shifted by the spin structure $\vec \nu$, and $d_I (Q)$ are the multiplicities obtained upon projecting onto $\widetilde\Phi$-invariant states. Since the orbifolds we consider in this section act freely, they do not modify the mass $M_Q$ of a state of given charge, but rather restrict the charge lattice and fix $d_I(Q)$. The unbroken duality group $\mathcal{H}$ acts simultaneously on the charges and on the moduli, transforming the masses covariantly while preserving their multiplicities. This permutes the terms in \eqref{eq:VCasGeneral} accordingly, such that the sum over each $\mathcal{H}$-orbit is separately invariant. In particular, the KK modes, $Q=(\vec k, 0)$, do not form a union of closed orbits, because non-geometric dualities typically relate them to branes wrapped on internal cycles of the torus. These must therefore be included as well.

\smallskip

Not all of them are under control, though. Only for the would-be $\frac12$-BPS charges are the masses and degeneracies rigidly fixed by symmetry. These are the states that, in the maximally supersymmetric parent, preserve half of the supercharges, so that they lie on the $\mathrm{E}_{n(n)}(\Z)$ orbit of a KK mode and fill a single 256-state multiplet, while their mass is determined by the central charge. The orbifold affects them solely through the $\widetilde\Phi$-characters of the multiplet and the phases of the translations, and even if they are no longer BPS---since supersymmetry is completely broken---they inherit their mass from the parent theory (which may receive further corrections). The remaining charges, e.g., those of $\frac14$-BPS states, form separate orbits which we will ignore (and which do not spoil the duality invariance). We will illustrate these points in the examples below.

\medskip

Let us stress that this is not a computation of the full one-loop potential. Rather, it should be interpreted as the piece of it that we can actually control and that is, by construction, invariant under the surviving dualities of the orbifold theory. Therefore, it provides a non-trivial test of the symmetry analysis carried out herein. We moreover restrict to charges untwisted with respect to the cover, and the sums over the orbits diverge as written, so that they need some regularization that we perform by analytic continuation of Eisenstein series. Details and subtleties are given in Appendix~\ref{ap:Casimir}. 

We provide a lightning review of the supergravity Casimir computation in Section~\ref{sss:CasimirReview}, also specifying how to include the relevant M2- and M5-brane contributions in the cases of interest to us. Then, in Sections~\ref{sss:CasimirT3/Z2xZ2} and~\ref{sss:CasimirT6/Z2xZ2} we write down the resulting potential for two out of the three non-supersymmetric freely acting examples above and test its invariance under the groups derived in Section~\ref{ss:RFMExamples}.

\subsubsection{Images, characters and the $\tfrac12$-BPS restriction}\label{sss:CasimirReview}

Let $d=11-n$ be the number of non-compact dimensions. Since the cover $\widetilde T^n=\R^n/\Lambda_S$ is supersymmetric, all fields carry momenta in $\Lambda^*_S$, and the Scherk-Schwarz twist is just the element $u=(-1)^F \circ \mathsf{t}_{\vec u}\in \widetilde\Phi$. For the KK modes of eleven-dimensional supergravity, $Q= \vec k \in \Lambda^*_S$, $M_Q= 2\pi \| \vec k\|$, and the multiplicities in \eqref{eq:VCasGeneral} project onto $\widetilde\Phi$-invariant states, 
\begin{equation}\label{eq:CasMultiplicity}
d_I(\vec k)=\frac1{|\widetilde\Phi|}\sum_{\gamma\in\widetilde H_{\vec k}}\Tr_I(\gamma)\,e^{2\pi i\,\vec k\cdot\vec b_\gamma}\,,\qquad
\widetilde H_{\vec k}=\{\gamma\in\widetilde\Phi\,|\,R_\gamma^T\vec k=\vec k\}\,,
\end{equation}
where $\gamma=(R_\gamma, \vec b_\gamma; \varepsilon(\gamma))$ and $\Tr_I(\gamma)$ is its character on the polarizations $I$. Consequently, exchanging the sums over $\vec k$ and $\gamma$, which is also what the method of images gives, one finds $V_{\rm Cas}= \sum_I \sum_{\gamma \in \widetilde\Phi} V_I(\gamma)$, with \cite{DallAgata:2025jii,ValeixoBento:2025yhz}
\begin{equation}\label{eq:CasVgamma}
V_I(\gamma)=-(-1)^{F_I}\,\frac{\Tr_I(\gamma)}{|\widetilde\Phi|}\;\frac{\Gamma\!\big(\tfrac{d+n_\gamma}{2}\big)\,\mathrm{Vol}(\Lambda_\gamma)}{2\,\pi^{(d+n_\gamma)/2}}\;\sideset{}{'}\sum_{\vec w\in\Lambda_\gamma}\frac{1}{\|\vec w+\vec b_\gamma^{\,\parallel}\|^{d+n_\gamma}}\,.
\end{equation}
Here, $\mathsf V_\gamma$ is the subspace fixed by $R_\gamma$, $n_\gamma= \dim \mathsf V_\gamma$, $\Lambda_\gamma \subset \mathsf V_\gamma$ is the projection of $\Lambda_S$ onto it, and $\vec b_\gamma^{\,\parallel}$ is the projection of the fractional shift $\vec b_\gamma$. Only momenta along $\mathsf V_\gamma$ contribute for $\gamma \neq e$, and the phase in \eqref{eq:CasMultiplicity} becomes a shift of the windings by $\vec b_\gamma^{\,\parallel}$. The prime above means that a divergent term with $\vec w+\vec b_\gamma^{\,\parallel}=\vec 0$, if present, is discarded by $\zeta$-function regularization. Note that $\Lambda_\gamma$ can be finer than $\Lambda_S \cap \mathsf V_\gamma$ whenever $\Lambda_S$ is tilted with respect to the eigenspaces of $\Phi$. Finally, the characters follow from the vector representation $M_\gamma=\mathrm{diag}(R_\gamma,\mathbbm 1_{9-n})$ of the little group of $\Spin(9)$, under which the fields of 11d supergravity transform as $\mathbf{44}\oplus\mathbf{84}$ (graviton and 3-form) and $\mathbf{128}$ (gravitino) \cite{ValeixoBento:2025yhz}. The sign of the spinor trace is fixed by the spin lift $\varepsilon(\gamma)$. In particular, we have that $\Tr_B(e)=\Tr_F(e)=128$ and $\Tr_B(u)=-\Tr_F(u)=128$.

\medskip

We now explain how to include the effect of wrapped branes, in practice. In both examples considered below, the relevant non-geometric symmetry is an $\SL(2, \Z)$ subgroup of the duality group that acts on the doublet index $a=1,2$ of charges $Q_i{}^a$, $i=1,\dots,n$, where $a=1$ are the KK momenta $k_i$ and $a=2$ denote the charges of the wrapped branes. More concretely, these correspond to M2-branes wrapped on the 2-cycle dual to $\vec e_j \wedge \vec e_k$ for $n=3$, and M5-branes wrapped on the 5-cycle dual to $\vec k$ for $n=6$. Crucially, however, the pairing \cite{Obers:1998fb}
\begin{equation}\label{eq:CasKCharge}
K_{ij}=\epsilon_{ab}\,Q_i{}^aQ_j{}^b
\end{equation}
is invariant under $\SL(2, \Z)$, so that the condition $K=0$ is preserved by the full duality group. It holds, moreover, if and only if the two columns of $Q_i{}^a$ are parallel, namely
\begin{equation}\label{eq:CasRankOne}
Q_i{}^a=(m\,k_i,\;n\,k_i)\,,\qquad \vec k\in\Lambda_S^*\,,\quad m,n\in\Z\,,\quad \gcd(m,n)=1\,,
\end{equation}
which are nothing but the $\SL(2, \Z)$ images of the KK modes $(m,n)=(\pm 1, 0)$, and correspond to (a subset of) the would-be $\frac12$-BPS charges. Therefore, each of them fills a single 256-state multiplet of the parent theory, whose mass is fixed by the central charge
\begin{equation}\label{eq:CasMass}
M_Q=2\pi\,\|\vec k\|\,|m+n\tilde\tau|\,,\qquad \tilde\tau=\widetilde C+i\,\mathcal V_{\widetilde T^n}\,,
\end{equation}
where $\tilde \tau$ is the axio-volume of the cover, with $\tilde C$ the appropriate axion (cf.\ \eqref{eq:MaxSugra5dTau} and \eqref{eq:HWTau}). The quotient then acts on this multiplet the same way as on the KK mode $\vec k$, with the translations entering only through the momentum component $m \vec k$. Hence, following similar steps as above---with an extra $\frac12$ factor to avoid counting $\pm Q$ twice---we obtain the analogue of \eqref{eq:CasVgamma}
\begin{equation}\label{eq:CasHalfBPS}
V_I(\gamma)=-(-1)^{F_I}\,\frac{\Tr_I(\gamma)}{2|\widetilde\Phi|}\;\frac{\Gamma\!\big(\tfrac{d+n_\gamma}{2}\big)\,\mathrm{Vol}(\Lambda_\gamma)}{2\,\pi^{(d+n_\gamma)/2}}\sum_{\substack{m,n\in\Z\\ \gcd(m,n)=1}}|m+n\tilde\tau|^d\;\sideset{}{'}\sum_{\vec w\in\Lambda_\gamma}\frac{1}{\|\vec w+\vec b_\gamma^{\,\parallel}\|^{d+n_\gamma}}\,.
\end{equation}
The additional $|m+n\tilde\tau|^d$ comes from rescaling the effective metric as $G^{ij}\to |m+ n\tilde\tau| G^{ij}$, so that the whole dependence on $\tilde\tau$ arises via these coprime sums, and the orbifold only enters through $m$ modulo 2 in the examples below. The latter is indeed what breaks the parent $\SL(2,\Z)$ down to a congruence subgroup.

\subsubsection{M-theory on $T^3/\Z_2\times\Z_2$}\label{sss:CasimirT3/Z2xZ2}

Let us apply this technology to the Hantzsche-Wendt manifold of Section~\ref{sss:RFMT3/Z2xZ2}, for which we have that $d=8$ and $|\widetilde\Phi|= |Q_8|=8$. Furthermore, windings $\vec w=w^i\vec e_i\in\Lambda$ in the non-supersymmetric torus basis have norm $\|\vec w\|^2=\sum_iL_i^2(w^i)^2$, with $\mathcal V_{\widetilde T^3}=\mathrm{Im}\,\tilde\tau=2L_1L_2L_3$. The elements of $Q_8$ then fall into two classes:

\medskip

\noindent\underline{\emph{The $\gamma=e, u$ sectors.}} These have $n_\gamma=3$ and $\Lambda_\gamma=\Lambda_S$, with $\vec b_u^{\,\parallel}=\vec e_1\equiv\vec e_2\equiv\vec e_3$ (mod $\Lambda_S$). Bosons and fermions cancel in the identity sector and add up in the Scherk-Schwarz one, since $\Tr_B(u)=-\Tr_F(u)=128$. Moreover, for $m\in 2\Z$ the phase of $u$ is trivial and the latter acts simply as $(-1)^F$, such that only bosonic fields survive and particle windings run over $\Lambda_S$. For $m\in 2\Z+1$, instead, the windings are shifted by $m\vec e_1 \in\Lambda\setminus\Lambda_S$. Using \eqref{eq:CasHalfBPS}, we thus find
\begin{equation}\label{eq:CasHWEU}
V(e)+V(u)\Big|_{(m,n)}=-\frac{16\,\Gamma(\tfrac{11}2)\,L_1L_2L_3}{\pi^{11/2}}\,|m+n\tilde\tau|^{8}\,\mathcal S_m\,,
\end{equation}
for each coprime pair $(m,n)$, where $\mathcal S_{\rm odd}$ and $\mathcal S_{\rm even}$ are the lattice sums
\begin{equation}\label{eq:CasHWS}
\mathcal S_{\rm odd}=\frac12\sum_{\vec w\in\Lambda}\frac{1-(-1)^{w^1+w^2+w^3}}{\|\vec w\|^{11}}\,,\qquad
\mathcal S_{\rm even}=\frac12\sideset{}{'}\sum_{\vec w\in\Lambda}\frac{1+(-1)^{w^1+w^2+w^3}}{\|\vec w\|^{11}}\,,
\end{equation}
that is, over $\sum_iw^i$ odd and even, respectively. $\mathcal S_m$ is the piece sensitive to the parity of $m$.

\medskip

\noindent \underline{\emph{The $\gamma=\gamma_i, \gamma_i^3$ sectors.}} Here we defined $\gamma_i=\tilde\alpha,\tilde\beta,\tilde\beta\tilde\alpha$ for $i=1,2,3$. These are $\pi$-rotations around $\vec e_i$, so that $n_\gamma=1$ whereas $\Tr_B(\gamma)=\Tr_{\mathbf{44}}(\gamma)= 16$, $\Tr_{\mathbf{84}}(\gamma)=0$ and $\Tr_F(\gamma)=0$. The windings run over $\Lambda_\gamma= \Z \vec e_i$, i.e., the projection of $\Lambda_S$ onto the corresponding fixed axis, which is finer than $\Lambda_S \cap \mathsf V_\gamma=2\Z \vec e_i$ because $\Lambda_S$ is tilted. Finally, the fractional shifts are $\vec b_{\gamma_i}^{\,\parallel}=\tfrac12\vec e_i$ and $\vec b_{\gamma_i^3}^{\,\parallel}=\tfrac32\vec e_i$, and hence we obtain
\begin{equation}\label{eq:CasHWGamma}
V(\gamma_i)+ V(\gamma_i^3)\Big|_{(m,n)}=-\frac{\Gamma(\tfrac92)}{\pi^{9/2}L_i^8}\,c_m\,|m+n\tilde\tau|^{8}\,,
\end{equation}
with $c_{\rm odd}=2(2^9-1)\zeta(9)$ and $c_{\rm even}=2\zeta(9)$.

\medskip

Putting everything together, we observe that the weights in all sectors depend on $m$ only through its parity. Consequently, adding them up, and defining the coprime sums
\begin{equation}\label{eq:CoprimeSums}
\mathcal E^{\rm odd/even}_{(8)}(\tilde\tau)=\sum_{\substack{\gcd(m,n)=1,\\ m\ \rm odd/even}}|m+n\tilde\tau|^{8}\,,
\end{equation}
we readily get the total contribution of the would-be $\frac12$-BPS states, which reads as
\begin{equation}\label{eq:CasHWTotal}
\begin{aligned}
V^{(1/2\text{-BPS})}_{\rm Cas}=&-\frac{16\,\Gamma(\tfrac{11}2)\,L_1L_2L_3}{\pi^{11/2}}\Big[\mathcal S_{\rm odd}\,\mathcal E^{\rm odd}_{(8)}(\tilde\tau)+\mathcal S_{\rm even}\,\mathcal E^{\rm even}_{(8)}(\tilde\tau)\Big]\\
&-\frac{\Gamma(\tfrac92)}{\pi^{9/2}}\Big(\sum_{i=1}^3\frac1{L_i^8}\Big)\Big[c_{\rm odd}\,\mathcal E^{\rm odd}_{(8)}(\tilde\tau)+c_{\rm even}\,\mathcal E^{\rm even}_{(8)}(\tilde\tau)\Big]\,.
\end{aligned}
\end{equation}
For $(m,n)=(\pm1,0)$, this reduces to the known supergravity result \cite{DallAgata:2025jii}
\begin{equation}\label{eq:CasHWSugra}
V_{\rm 11d}=-\frac{32\,\Gamma(\tfrac{11}2)\,L_1L_2L_3}{\pi^{11/2}}\,\mathcal S_{\rm odd}-4\,(2^9-1)\,\zeta(9)\,\frac{\Gamma(\tfrac92)}{\pi^{9/2}}\sum_{i=1}^3\frac1{L_i^8}\,,
\end{equation}
where we used that $\mathcal E^{\rm odd}\to2$ and $\mathcal E^{\rm even}\to0$ in that case. Notice that \eqref{eq:CasHWSugra} is negative definite and independent of $\widetilde C_{123}$. Its completion \eqref{eq:CasHWTotal} depends on the axion through $\tilde\tau$ and is manifestly invariant under $S_3$, which permutes the $L_i$, and under the elements of $\SL(2,\Z)$ that preserve the parity of $m$, namely $B\in \Gamma^0(2)$. We thus recover the group $S_3\times\Gamma^0(2)$ found in Section~\ref{sss:RFMT3/Z2xZ2},\footnote{\label{fnote:EinsteinFrame}Strictly speaking, \eqref{eq:CasHWTotal} is only covariant; invariance under $\Gamma^0(2)$ becomes manifest once we sit in the Einstein frame. Indeed, upon doing so, and since $M_{\rm Pl,8}^6\propto\mathrm{Im}\,\tilde\tau$, the prefactors of \eqref{eq:CasHWTotal} become proportional to $(\mathrm{Im}\,\tilde\tau)^{-4}$ at fixed shape moduli, so that the weight completes to $\big(|m+n\tilde\tau|^2/\mathrm{Im}\,\tilde\tau\big)^4$.} and the origin of the congruence condition is the same as in the normalizer analysis, namely the identification $\vec e_1\equiv\vec e_2\equiv\vec e_3$ (mod $\Lambda_S$) that follows from the tilting of $\Lambda_S$.

\medskip

\begin{figure}[t!]
    \centering
	\includegraphics[scale=1]{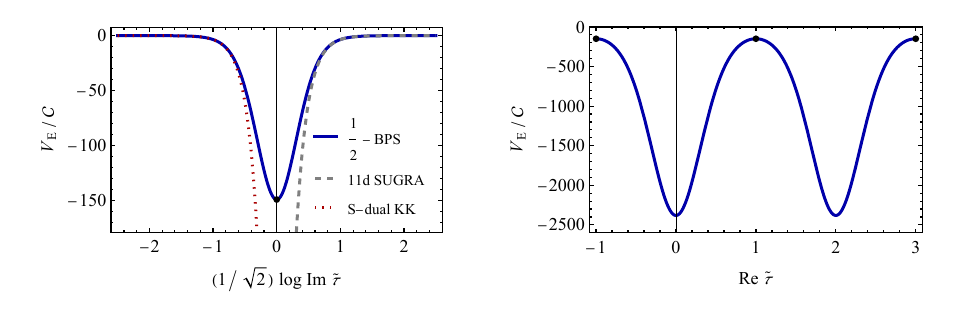}
	\caption{\small Einstein-frame Casimir potential \eqref{eq:CasHWFinal} of M-theory on $T^3/\Z_2 \times \Z_2$ along the $L_1=L_2=L_3$ slice, where it reads as $V_E=-\mathcal C\,\tilde\tau_2^{-4}f_{(8)}(\tilde\tau)$, with $\mathcal{C}>0$ in 8d Planck units. \textbf{Left:} Volume direction at $\tilde\tau_1=1$, in terms of the canonically normalized field $\frac1{\sqrt2}\log\tilde\tau_2$, on which $TST^{-1}$ acts as a reflection. \textbf{Right:} Axion direction at $\tilde\tau_2=1$, with period $\tilde\tau_1\to\tilde\tau_1+2$. As predicted, \eqref{eq:HWMuStar} is a critical point~of~$V_E$.}
    \label{fig:CasimirPlot}
\end{figure}

We should emphasize that the sums \eqref{eq:CoprimeSums} diverge as written and must be appropriately regularized. As we explain in detail in Appendix~\ref{ap:Casimir}, upon analytic continuation they become
\begin{equation}\label{eq:CasHWEisenstein}
\mathcal E^{\rm even}_{(8)}=\frac{256}{255}\Big[\mathcal F_{(8)}(\tilde\tau)-\mathcal F_{(8)}(\tfrac{\tilde\tau}2)\Big]\,,\qquad
\mathcal E^{\rm odd}_{(8)}=\mathcal F_{(8)}(\tilde\tau)-\mathcal E^{\rm even}_{(8)}\,,
\end{equation}
where $\mathcal F_{(8)}(z)=\frac{128}{35\pi\zeta(9)}\,z_2^{9}\sum'_{(m,n)\in\Z^2}|m+nz|^{-10}$. The latter is related to the non-holomorphic Eisenstein series of weight $s=5$ and is modular invariant, by construction (cf.\ footnote~\ref{fnote:EinsteinFrame}). A subtlety, whose details are referred to Appendix~\ref{ap:Casimir}, is that the sectors $(e,u)$ with $m$ even produce a spurious term that grows as a positive power of $\tau_2$ at large volume, which is incompatible with the expected decoupling of the wrapped M2-branes. It arises solely from the Scherk-Schwarz sector, where only bosons survive the projection, and it can be argued to cancel once the $\frac14$-BPS states ($K\neq0$), which contain the missing superpartners, are included. Since this term is, by itself, invariant under $S_3\times \Gamma^0(2)$, removing it from \eqref{eq:CasHWTotal} does not spoil the duality, and we are left with (see Figure~\ref{fig:CasimirPlot})
%
\begin{equation}\label{eq:CasHWFinal}
\widehat{V}=-\left[\frac{16\,\Gamma(\tfrac{11}2)\,L_1L_2L_3}{511\,\pi^{11/2}}\,\mathcal S_{\rm odd}+\frac{2\,\zeta(9)\,\Gamma(\tfrac92)}{\pi^{9/2}}\sum_{i=1}^3\frac1{L_i^8}\right]f_{(8)}(\tilde\tau)\,,
\end{equation}
where
\begin{equation}\label{eq:CasHWf}
f_{(8)}(\tilde\tau)=511\,\mathcal E^{\rm odd}_{(8)}+\mathcal E^{\rm even}_{(8)}=512\,\mathcal F_{(8)}(\tfrac{\tilde\tau}2)-\mathcal F_{(8)}(\tilde\tau)\,.
\end{equation}
This is again manifestly invariant under $\Gamma^0(2)$, and has a Fourier expansion in $\tilde\tau_1= \mathrm{Re}\,\tilde\tau$ that reads
\begin{equation}\label{eq:CasHWfFourier}
f_{(8)}(\tilde\tau)=1022+\frac{1024\,\pi^4}{105\,\zeta(9)}\,\tilde\tau_2^{4}\sum_{k\neq0}\frac{\sigma_9(|k|)-\sigma_9(|k|/2)\,\delta_{2\,|\,k}}{|k|^{5}}\;e^{-\pi|k|\tilde\tau_2}\,P(\pi|k|\tilde\tau_2)\,e^{i\pi k\tilde\tau_1}\,,
\end{equation}
with $\sigma_9(k)=\sum_{d|k}d^9$ and $P(X)=1+\tfrac{10}X+\tfrac{45}{X^2}+\tfrac{105}{X^3}+\tfrac{105}{X^4}$. The constant term reproduces \eqref{eq:CasHWSugra}, whereas the remaining pieces provide additional contributions arising from wrapped M2-branes which are exponentially suppressed at large volume and have period $\tilde\tau\to\tilde\tau+2$, as expected.

\smallskip

Finally, we note that invariance under $S_3\times \Gamma^0(2)$ leaves the isolated symmetry point \eqref{eq:HWMuStar} fixed. Correspondingly, both \eqref{eq:CasHWTotal} and \eqref{eq:CasHWFinal} have vanishing gradient there, thereby yielding a critical point! Note that this is not the case for \eqref{eq:CasHWSugra} alone, which is independent of $\tilde\tau_1$ and monotonic in the volume. We stress, however, that at this point $\mathcal{V}_{\widetilde T^3}=1$ and the instanton terms in \eqref{eq:CasHWfFourier} cannot be ignored---in particular the actual value of the potential cannot be trusted, yet the existence of the critical point relies solely on symmetry considerations.

\subsubsection{M-theory on $T^6/\Z_2\times\Z_2$}\label{sss:CasimirT6/Z2xZ2}

We now turn to the flat Calabi--Yau threefold of Section~\ref{sss:RFMT6/Z2xZ2}, endowed with the diagonal Scherk-Schwarz spin structure \eqref{eq:FlatCY3SSSpin}. In this case, $d=5$, $n=6$ and $|\widetilde\Phi| = |\Z_2^3| =8$, while the particle windings $\vec w= w^i \vec e_i \in \Lambda$ in the non-supersymmetric torus basis have norm
\begin{equation}\label{eq:CasCY3Norm}
\|\vec w\|^2=\sum_{k=1}^3\frac{t^k}{U_{k,2}}\,\big|w^k+U_k\,w^{k+3}\big|^2\,,
\end{equation}
with $\mathcal{V}_{\widetilde T^6}=\mathrm{Im}\, \tilde\tau= 2 t^1t^2t^3$. The main difference with respect to the previous example is the role of the wrapped branes. As explained in Section~\ref{sss:CasimirReview}, the non-geometric $\SL(2,\Z)_\mathcal{V}$ now pairs the KK momenta with M5-branes wrapped on 5-cycles, cf.\ \eqref{eq:E6SL6SL2}, whereas M2-branes belong to the $(\mathbf{15}, \mathbf{1})$, so they are $\SL(2, \Z)$ singlets whose masses do not depend on $\tilde\tau$ in 5d Planck units. Their contribution is therefore separately invariant under the non-geometric duality subgroup of interest and hence we do not include it in what follows. The mass of the rank-one charges \eqref{eq:CasRankOne} is again given by \eqref{eq:CasMass}, since the tension of an M5-brane wrapped on the 5-cycle dual to $\vec k$ is $T_{M5} \mathcal{V}_{\widetilde T^6} \| \vec k\| = 2\pi \| \vec k\| \mathrm{Im}\, \tilde\tau$. In the following, we work on the slice where the $C_3$-periods vanish, which is enough for our purposes, since the stabilizer of \eqref{eq:FlatCY3SSMuStar} acts on them without invariant directions and hence the corresponding derivatives vanish there by symmetry arguments. The elements of $\widetilde\Phi$ then fall into two classes:

\medskip

\noindent\underline{\emph{The $\gamma=\tilde g_k, u\tilde g_k$ sectors.}} Each non-trivial $R_k$ is a $\pi$-rotation in two of the three elliptic curves, with eigenvalues $(1^2, (-1)^4, 1^3)$ on the $\mathbf{9}$. Using the trace formulae from Section~\ref{sss:CasimirReview}, we find  $\Tr_{\mathbf{44}}(R_k)=4$, $\Tr_{\mathbf{84}}(R_k)=-4$ and $\Tr_{\mathbf{128}}(\varepsilon(g_k))=0$, so that $\Tr_B(\gamma)=\Tr_F(\gamma)=0$ for all elements of this kind. Thus, these sectors vanish identically, for both the KK modes and the $\frac12$-BPS towers! This follows from two separate facts. First, each $R_k$ lies in a $\SU(2)$ subgroup and preserves 16 out of the 32 supercharges of the parent theory, forcing the supertrace to be zero. Second, $R_k$ is a $\pi$-rotation, which forces the spinor trace to vanish. In contrast with $T^3/\Z_2\times \Z_2$, there are hence no analogues of the $\gamma_i, \gamma_i^3$ sectors.

\medskip

\noindent\underline{\emph{The $\gamma=e, u$ sectors.}} These have $n_\gamma=6$ and $\Lambda_\gamma= \Lambda_S$, with $\vec b_u^{\,\parallel}=\vec e_1\equiv\vec e_2\equiv\vec e_3$ (mod $\Lambda_S$) and $\mathrm{Vol}(\Lambda_S)= 2 t^1 t^2 t^3$. As in the 8d example above, bosons and fermions cancel in the identity sector and add up along the Scherk-Schwarz component. For $m \in 2\Z$ the phase is trivial and only bosons survive, with windings along $\Lambda_S$. For $m\in2\Z+1$, windings are shifted by $m\vec e_1\in\Lambda\setminus\Lambda_S$ instead. Using \eqref{eq:CasHalfBPS}, with $d=5$, we obtain
\begin{equation}\label{eq:CasCY3EU}
V(e)+V(u)\Big|_{(m,n)}=-\frac{16\,\Gamma(\tfrac{11}2)\,t^1t^2t^3}{\pi^{11/2}}\,|m+n\tilde\tau|^{5}\,\mathcal S_m\,,
\end{equation}
for each coprime $(m,n) \in \Z^2$, where $\mathcal S_{\rm odd}$ and $\mathcal S_{\rm even}$ are defined as in \eqref{eq:CasHWS}, but now with the six-dimensional norm \eqref{eq:CasCY3Norm}.

\medskip

Introducing the coprime sums (cf.\ \eqref{eq:CoprimeSums})
\begin{equation}\label{eq:CasCY3CoprimeSums}
\mathcal E^{\rm odd/even}_{(5)}(\tilde\tau)=\sum_{\substack{\gcd(m,n)=1,\\ m\ \rm odd/even}}|m+n\tilde\tau|^{5}\,,
\end{equation}
the total contribution of the would-be $\frac12$-BPS states then reads
\begin{equation}\label{eq:CasCY3Total}
V^{(1/2\text{-BPS})}_{\rm Cas}=-\frac{16\,\Gamma(\tfrac{11}2)\,t^1t^2t^3}{\pi^{11/2}}\Big[\mathcal S_{\rm odd}\,\mathcal E^{\rm odd}_{(5)}(\tilde\tau)+\mathcal S_{\rm even}\,\mathcal E^{\rm even}_{(5)}(\tilde\tau)\Big]\,.
\end{equation}
Again, for $(m=\pm1, 0)$, this reduces to the supergravity result, which is just $\frac14$ of the covering-torus one since all the sectors $\gamma\neq e$ vanish,
\begin{equation}\label{eq:CasCY3Sugra}
V_{\rm 11d}=-\frac{32\,\Gamma(\tfrac{11}2)\,t^1t^2t^3}{\pi^{11/2}}\,\mathcal S_{\rm odd}\,.
\end{equation}
Notice that \eqref{eq:CasCY3Sugra} is negative definite, independent of the axion $\tilde a$, and that it vanishes identically for the supersymmetric spin structure, as it must. It moreover depends on the complex structures only through $|w^k+U_kw^{k+3}|$ and on the spin structure via the parity of $\sum_{i=1}^3 w^i$. An element of $\SL(2,\Z)_{U_k}$ maps $(w^k,w^{k+3})\mapsto(\alpha_kw^k+\beta_kw^{k+3},\,\gamma_kw^k+\delta_kw^{k+3})$, which preserves the parity of $w^k$ if and only if $\beta_k$ is even, so \eqref{eq:CasCY3Sugra} is invariant under $\Gamma^0(2)^3$, as well as under $S_3$ on the locus of equal moduli. Its completion \eqref{eq:CasCY3Total} depends on the axion through $\tilde\tau$ and is invariant, in addition, under elements of $\SL(2,\Z)_{\mathcal V}$ that preserve the parity of $m$, i.e., $B\in\Gamma^0(2)$.\footnote{\label{fnote:EinsteinFrame5d}As in the Hantzsche-Wendt case, invariance is manifest only in the Einstein frame. Since $M^3_{\rm Pl,5}\propto\mathrm{Im}\,\tilde\tau$ and $t^1t^2t^3\|\vec w\|^{-11}\propto(\mathrm{Im}\,\tilde\tau)^{-5/6}$ at fixed shape moduli, the prefactor in \eqref{eq:CasCY3Total} becomes proportional to $(\mathrm{Im}\,\tilde\tau)^{-5/2}$, so that the weight completes to $\big(|m+n\tilde\tau|^2/\mathrm{Im}\,\tilde\tau\big)^{5/2}$.} We thus recover the group $\Gamma^0(2)^3\rtimes S_3\times\Gamma^0(2)$ found in Section~\ref{sss:RFMT6/Z2xZ2}, with the exact same mechanism at work.

\smallskip

As written, the sums \eqref{eq:CoprimeSums} diverge, and hence they must be regularized in a sensible way, as we did in the previous example. Therefore, mimicking the analysis therein, we find (see Appendix~\ref{ap:Casimir} for details)
\begin{equation}\label{eq:CasCY3Eisenstein}
\mathcal E^{\rm even}_{(5)}=\frac{32}{31}\Big[\mathcal F_{(5)}(\tilde\tau)-\mathcal F_{(5)}(\tfrac{\tilde\tau}2)\Big]\,,\qquad
\mathcal E^{\rm odd}_{(5)}=\mathcal F_{(5)}(\tilde\tau)-\mathcal E^{\rm even}_{(5)}\,,
\end{equation}
with $\mathcal F_{(5)}(z)=\frac{14175}{16\pi^{6}}\,z_2^{6}\sum'_{(m,n)\in\Z^2}|m+nz|^{-7}$. Here, $\mathcal F_{(5)}(z)/z_2^{5/2}$ is related to the non-holomorphic Eisenstein series of weight $s=\tfrac72$ and is $\SL(2,\Z)$ invariant (cf.\ footnote~\ref{fnote:EinsteinFrame5d}). Finally, as in Section~\ref{sss:CasimirT3/Z2xZ2}, the sectors $(e,u)$ with $m$ even produce a spurious term, which is proportional to $(\mathrm{Im}\,\tilde\tau)^6\,[63\,\mathcal S_{\rm even}-\mathcal S_{\rm odd}]\,t^1t^2t^3$ and grows as a positive power of $\mathrm{Im}\, \tilde\tau$ at large volume. It again arises solely from the Scherk-Schwarz sector, and can be argued to cancel once the $\tfrac14$-BPS states ($K\neq0$) are included. Removing this extra term does not spoil the $\Gamma^0(2)^3\rtimes S_3\times\Gamma^0(2)$ duality, and we are left with\footnote{Plotting the potential \eqref{eq:CasCY3Final} with respect to the axio-volume at the symmetric locus $t^i=t$, $U_k=1+i$, one obtains qualitatively similar results than in the 8d counterpart shown in Figure~\ref{fig:CasimirPlot}.}
\begin{equation}\label{eq:CasCY3Final}
\widehat{V}=-\frac{16\,\Gamma(\tfrac{11}2)\,t^1t^2t^3}{63\,\pi^{11/2}}\,\mathcal S_{\rm odd}\,f_{(5)}(\tilde\tau)\,,
\end{equation}
where
\begin{equation}\label{eq:CasCY3f}
f_{(5)}(\tilde\tau)=63\,\mathcal E^{\rm odd}_{(5)}+\mathcal E^{\rm even}_{(5)}=64\,\mathcal F_{(5)}(\tfrac{\tilde\tau}2)-\mathcal F_{(5)}(\tilde\tau)\,.
\end{equation}
This function is manifestly invariant under the non-geometric $\Gamma^0(2)$, once we sit in the Einstein frame, and it can be written as a Fourier series in $\tilde\tau_1=\mathrm{Re}\,\tilde\tau$ that reads
\begin{equation}\label{eq:CasCY3fFourier}
f_{(5)}(\tilde\tau)=126+\frac{15120}{\pi^3}\,\tilde\tau_2^{3}\sum_{k\neq0}\frac{\sigma_6(|k|)-\sigma_6(|k|/2)\,\delta_{2\,|\,k}}{|k|^{3}}\;K_3(\pi|k|\tilde\tau_2)\,e^{i\pi k\tilde\tau_1}\,,
\end{equation}
in complete analogy with \eqref{eq:CasHWfFourier}, and where $K_3$ is a modified Bessel function of second kind. However, in contrast with the 8d example, the order of the Bessel function is now an integer, such that the instanton series includes infinitely many terms. Furthermore, the constant piece reproduces \eqref{eq:CasCY3Sugra}, as it should, whereas the remaining pieces are contributions from wrapped M5-branes that become exponentially suppressed at large volume. These moreover exhibit a periodicity $\tilde\tau\to\tilde\tau+2$, in agreement with the symmetry analysis.

\medskip

To conclude, we remark that invariance of the resulting (part of the) Casimir potential under $\Gamma^0(2)^3\rtimes S_3\times\Gamma^0(2)$ singles out the isolated symmetry point predicted in \eqref{eq:FlatCY3SSMuStar}, such that both \eqref{eq:CasCY3Total} and \eqref{eq:CasCY3Final} have vanishing gradient there, thereby yielding a critical point. As before, this is not the case for the supergravity computation \eqref{eq:CasCY3Sugra}. We stress, however, that at this special locus $\mathcal V_{\widetilde T^6}=1$, i.e., $\mathcal V_{T^6/\Phi}=\tfrac18$ in 11d Planck units, and the instanton terms in \eqref{eq:CasCY3fFourier} cannot be ignored. The actual value of the potential cannot thus be trusted, yet the very existence of the critical point rests on symmetry principles alone.

\section{Conclusions}\label{s:conclusions}

In this paper, we have shown how a subgroup of duality symmetries can be maintained upon orbifolding the theory. This generalizes various known constructions to new ones, including some with non-trivial holonomy breaking supersymmetry such as for Riemann flat manifolds.

\medskip

It would be interesting to extend this work in a number of directions:  We found that in the case of non-freely acting orbifolds deciding whether the symmetry is Higgsed or not, is non-trivial.  It would be interesting to understand this more systematically. In addition, it would be interesting to understand what happens to duality symmetries when we consider compactifications which are not orbifolds, extending the ideas in this paper to a more general setup.

\section*{Acknowledgements}

We thank Z. Baykara and R. \'Alvarez-Garc\'ia for valuable discussions. This work is supported in part by a grant from the Simons Foundation (602883, CV) and the DellaPietra Foundation.

\noindent We have benefited from using LLM models of GPT and Claude for computational checks.
	
\appendix

\section{Duality Groups of Maximal Supergravity in Various Dimensions}\label{ap:MTheory}

Most of the constructions in this work are orbifolds of toroidal compactifications of M-theory, or equivalently of type II string theory, whose low energy limit is maximal supergravity. In this appendix, we collect the facts about these theories that are needed in the main text, namely their moduli spaces and duality groups, together with the action of the latter on the various fields. We refer to \cite{Hull:1994ys,Obers:1998fb,deWit:2002vz,Freedman:2012zz} for more details.

\medskip

Consider M-theory on $T^n$ with $n\geq2$, or equivalently type IIA/IIB string theory on $T^{n-1}$, which yields maximal supergravity in $d=11-n$ dimensions. At the two-derivative level, its equations of motion enjoy a global symmetry given by $\E_{n(n)}(\R)$, the split real form of the exceptional group $\E_n$. For $n\geq3$, the latter acts transitively on the scalar manifold,\footnote{For $n=2$, the global symmetry is $\SL(2,\R)\times\R^+$, the extra factor acting on the overall volume of $T^2$, which thus appears as an additional $\R^+$ factor of the moduli space.} with stabilizer given by its maximal compact subgroup $H_n$, so that the marked moduli space reads
\begin{equation}\label{eq:ApMarkedModuli}
\widehat{\mathcal M}_d=\E_{n(n)}(\R)/H_n\,.
\end{equation}
The group $H_n$ is the R-symmetry of the supergravity theory, which acts on the fermions through its double cover $\widetilde H_n$. Since the gauge fields also transform under $\E_{n(n)}(\R)$, the quantization of their charges breaks the latter down to the discrete subgroup $\E_{n(n)}(\Z)$ that preserves the charge lattice \cite{Hull:1994ys}. This is the U-duality group, which is believed to be an exact gauge redundancy of M-theory, so that the actual moduli space is the quotient
\begin{equation}\label{eq:ApModuli}
\mathcal M_d=\E_{n(n)}(\Z)\backslash\E_{n(n)}(\R)/H_n\,.
\end{equation}
In the M-theory frame, $\E_{n(n)}(\Z)$ contains the mapping class group $\SL(n,\Z)$ of $T^n$, whereas in the type II frame it contains the T-duality group $\SO(n-1,n-1;\Z)$ of the Narain CFT on $T^{n-1}$. These two subgroups together generate the full U-duality group \cite{Obers:1998fb}.\footnote{Indeed, $\SL(n,\Z)$ is generated by the mapping class group $\SL(n-1,\Z)\subset\SO(n-1,n-1;\Z)$ of the type IIA torus $T^{n-1}$, together with the $\SL(2,\Z)$ acting on the 2-torus spanned by the M-theory circle and one of the type IIA cycles. Upon T-duality along the latter, this $\SL(2,\Z)$ becomes the S-duality group of type IIB, so that $\E_{n(n)}(\Z)$ is equivalently generated by $\SL(2,\Z)_S$ and $\SO(n-1,n-1;\Z)$ in the type IIB frame.} As written, all these groups refer to their action on the bosonic fields. In order to see how they act on the full spectrum, one must consider their fermionic extensions, which we denote by $\widetilde{\E}_{n(n)}(\Z)$.

\medskip

The quotient \eqref{eq:ApModuli} is not free, and its orbifold points are precisely the points of enhanced gauge symmetry. At $x\in\widehat{\mathcal M}_d$, the unbroken part of the duality group is the stabilizer
\begin{equation}\label{eq:ApStabilizer}
G_x=\big\lbrace g\in\widetilde{\E}_{n(n)}(\Z)\ \big|\ g\cdot x=x\big\rbrace\,,
\end{equation}
so that the 0-form gauge group of the $d$-dimensional effective theory reads 
\begin{equation}\label{eq:ApGaugeGroup}
\mathcal G_x=\U(1)^{n_V}\rtimes G_x\,,
\end{equation}
where $n_V$ is the number of vector fields, on which $G_x$ acts through the charge representation of Table~\ref{Table:MaximalSupergravity}.\footnote{In four dimensions, $n_V=28$, while the $\mathbf{56}$ collects both electric and magnetic charges.} To determine the action of $G_x$ on the remaining fields, let us label $x$ by some coset representative $\tilde x\in\E_{n(n)}(\R)$. Then, $g\cdot x=x$ if and only if
\begin{equation}\label{eq:ApStabilizerH}
g\,\tilde x=\tilde x\,h_g\qquad\text{for some}\quad h_g\in H_n\,,
\end{equation}
such that the map $g\mapsto h_g=\tilde x^{-1}g\,\tilde x$ embeds $G_x$ into the R-symmetry group, or into $\widetilde H_n$ once fermions are included. Consequently, the linearized moduli, which span the tangent space $T_x\widehat{\mathcal M}_d$, as well as the gravitini, transform under $G_x$ according to the representations of $H_n$ and $\widetilde H_n$ listed in Table~\ref{Table:MaximalSupergravity}. In particular, $x$ is an isolated symmetry point if and only if the restriction of the former to $G_x$ contains no singlet. In each dimension, there are finitely many such points. They have been classified for $d=8$ and $d=7$ in \cite{Baykara:2026jzs}, and large families of them are constructed for $4\leq d\leq6$ in Section~\ref{ss:MaximalSugra}.

\begin{table}[t]
    \centering
    \renewcommand{\arraystretch}{1.15}
    \begin{tabular}{|c|c|c|c|c|c|}
    \hline
    $d$ & $\E_{n(n)}(\Z)$ & $H_n$ & moduli & gravitini & charges\\
    \hline
    $9$ & $\SL(2,\Z)$ & $\SO(2)$ & $\mathbf 1_0\oplus\mathbf 1_{\pm2}$ & $\mathbf 1_{\pm1/2}$ & $\mathbf 2\oplus\mathbf 1$\\
    $8$ & $\SL(3,\Z)\times\SL(2,\Z)$ & $\SO(3)\times\SO(2)$ & $\mathbf 5_0\oplus\mathbf 1_{\pm2}$ & $\mathbf 2^+_{1/2}\oplus\bar{\mathbf 2}^-_{-1/2}$ & $(\mathbf 3,\mathbf 2)$\\
    $7$ & $\SL(5,\Z)$ & $\SO(5)$ & $\mathbf{14}$ & $\mathbf 4$ & $\mathbf{10}$\\
    $6$ & $\SO(5,5;\Z)$ & $\SO(5)\times\SO(5)$ & $(\mathbf 5,\mathbf 5)$ & $(\mathbf 4,\mathbf 1)^+\oplus(\mathbf 1,\mathbf 4)^-$ & $\mathbf{16}$\\
    $5$ & $\E_{6(6)}(\Z)$ & $\mathrm{USp}(8)$ & $\mathbf{42}$ & $\mathbf 8$ & $\mathbf{27}$\\
    $4$ & $\E_{7(7)}(\Z)$ & $\SU(8)$ & $\mathbf{70}$ & $\mathbf 8^+\oplus\bar{\mathbf 8}^-$ & $\mathbf{56}$\\
    \hline
    \end{tabular}
    \caption{Representation-theoretic data of maximal supergravity in $d=11-n$ dimensions, obtained from M-theory on $T^n$. For each $d$, we display the bosonic form of the U-duality group $\E_{n(n)}(\Z)$ and of the R-symmetry group $H_n$. We also list the representations of $H_n$ carried by the linearized moduli and of its double cover $\widetilde H_n$ carried by the gravitini, as well as the representation of $\E_{n(n)}(\Z)$ carried by the particle charges. Subscripts denote $\SO(2)$ charges, whereas superscripts indicate the chirality of the gravitini in even dimensions. In $d=4,8$, the two chiralities are related by complex conjugation and are thus not independent.}
    \label{Table:MaximalSupergravity}
\end{table}

\medskip

Given a finite subgroup $\Gamma \subset \mathcal G_x$, one may then consider the corresponding orbifold of the theory, whenever it exists.\footnote{Various constraints on the existence of such orbifolds have been discussed in \cite{Vafa:1986wx, Freed:1987qk, Cheng:2026abk, Gautier:2019qiq, Baykara:2026jzs}.} By the general principle of Section~\ref{s:SymmPple}, its gauge group contains
\begin{equation}\label{eq:ApResidual}
\mathcal G_x^\Gamma=N_{\mathcal G_x}(\Gamma)/\Gamma\,,
\end{equation}
which may be enhanced by quantum symmetries and, when the action is not free, spontaneously broken by the twisted data. The untwisted gravitini are, in turn, the $\Gamma$-invariant components of the representations listed in Table~\ref{Table:MaximalSupergravity}, and transform under \eqref{eq:ApResidual}. Their number only provides a lower bound on the supercharges of the orbifold theory, since additional spin-$\tfrac32$ fields may arise from the twisted sectors unless the latter are massive, as happens for freely acting orbifolds.

\medskip

A particularly interesting case is that of 4d $\mathcal N=1$ theories, where the residual symmetries constrain the superpotential. The scalar potential reads \cite{Freedman:2012zz}
\begin{equation}\label{Eq:ScalarPotential}
V=e^{K}\Big(K^{i\bar j}\,\mathrm D_iW\,\overline{\mathrm D_jW}-3|W|^2\Big)+\tfrac12\,\mathrm{Re}\,f_{IJ}\,D^ID^J\,,\qquad \mathrm D_iW=\partial_iW+K_iW\,,
\end{equation}
where $K$ is the K\"ahler potential, $W$ the holomorphic superpotential, $f_{IJ}$ the gauge kinetic function and $D^I$ the moment maps of the gauged isometries. Upon a suitable K\"ahler transformation, any finite gauge symmetry can be taken to leave $K$ invariant while acting on $W$ by a phase. The latter is fixed by the gravitino mass term \cite{Freedman:2012zz}
\begin{equation}\label{Eq:GravitiniMass}
-\frac12\,e^{K/2}\,W\,\psi_\mu\gamma^{\mu\nu}\psi_\nu+{\rm h.c.}\,,
\end{equation}
whose invariance requires $W$ to transform in $\mathbf R_W=(\mathbf R^*)^{\otimes2}$, with $\mathbf R$ the one-dimensional representation of the gravitino under the residual symmetry group. Likewise, $\mathrm D_iW$ transforms in $\mathbf R_W\otimes\mathbf R_i$, with $\mathbf R_i$ the representation of the modulus $\phi^i$. These provide non-trivial selection rules at symmetry points. In particular, if $W$ is charged under the stabilizer of an isolated symmetry point, it must vanish there. Since $-3|W|^2$ is the only negative contribution to \eqref{Eq:ScalarPotential}, the corresponding critical point is then necessarily dS or Minkowski, without the need to compute any (non-)perturbative corrections. This mechanism is at work in the examples of Sections~\ref{ss:4dN=1MThyOrbifold}, \ref{ss:IIBOrbifolds}, and~\ref{ss:heteroticOrbifolds}.

\section{Perturbative String Orbifolds}\label{ap:StringOrbifolds}

Perturbative string orbifolds, obtained by orbifolding the worldsheet CFT by some of its finite global symmetries \cite{Dixon:1985jw,Narain:1986qm,Harvey:1987da}, provide the most explicit realization of the general construction of Section~\ref{s:SymmPple}. In this appendix, we therefore review some basic facts about them, mainly in order to fix our notation.

\medskip

Consider type IIA or type IIB string theory on $T^n$, whose worldsheet theory is described by a Narain CFT. Its associated moduli comprise the flat metric and the NS-NS 2-form on the torus, which parametrize the subspace
\begin{equation}\label{eq:ApNarainMarked}
\widehat{\mathcal M}{}^{\rm Narain}_d=\frac{\SO(n,n;\R)}{\SO(n)\times\SO(n)}\subset\widehat{\mathcal M}_d\,,
\end{equation}
of the marked moduli space of Appendix~\ref{ap:MTheory}, with $d=10-n$. The T-duality group $\SO(n,n;\Z)$ is the duality group of the Narain CFT, so that the corresponding moduli space is given by the quotient
\begin{equation}\label{eq:ApNarainModuli}
\mathcal M^{\rm Narain}_d=\SO(n,n;\Z)\backslash\SO(n,n;\R)/\SO(n)\times\SO(n)\subset\mathcal M_d\,.
\end{equation}
At a point $x\in\widehat{\mathcal M}{}^{\rm Narain}_d$, the worldsheet CFT enjoys the global symmetry
\begin{equation}\label{eq:ApNarainSymmetry}
\mathcal G_x^{\rm Narain}=\big(\U(1)^n_{\rm mom}\times\U(1)^n_{\rm wind}\big)\rtimes G^{\rm Narain}_x\,,\qquad G^{\rm Narain}_x=\big\lbrace g\in\SO(n,n;\Z)\ \big|\ g\cdot x=x\big\rbrace\,,
\end{equation}
where the $\U(1)$ factors act by phases on the momentum and winding states, while $G^{\rm Narain}_x$ is the enhanced Narain symmetry. As for the U-duality group in Appendix~\ref{ap:MTheory}, the latter embeds into $\SO(n)_L\times\SO(n)_R$, i.e., it acts on the left- and right-moving momenta by independent rotations. Its action on the full spectrum, however, requires the corresponding spin lift, since the bosonic one alone may overestimate the residual symmetry group of the orbifold theory.\footnote{This happens, for instance, for type IIA string theory on K3, whose residual symmetry group would come out larger if only the bosonic action were considered.}

\smallskip

A general element $g \in \mathcal G_x^{\rm Narain}$ can thus be parametrized as
\begin{equation}\label{eq:ApTwist}
g=(\theta_L;\theta_R;v_s,v_w)\,,\qquad \theta_{L,R}=\big(\theta_{L,R}^1,\ldots,\theta_{L,R}^{\lfloor n/2\rfloor}\big)\,,
\end{equation}
where $e^{2\pi i\theta^j_{L,R}}$ denote the eigenvalues of the left- and right-moving rotations on the $j^{\rm th}$ complex plane. The shift vectors $v_s$ and $v_w$ act on a state of momentum $k$ and winding $w$ by the phase $e^{2\pi i(v_s\cdot k+v_w\cdot w)}$, and we omit them whenever they vanish. Since we work with spin lifts, the angles take values $\theta^j_{L,R}\in[0,2)$, and shifting a single $\theta^j_L$ (respectively $\theta^j_R$) by one amounts to composing $g$ with $(-1)^{F_L}$ (respectively $(-1)^{F_R}$). The heterotic case is analogous, with $\SO(n,n+16)$ in place of $\SO(n,n)$ \cite{Narain:1986qm}.

\medskip

Given a finite subgroup $\Gamma \subset\mathcal G_x^{\rm Narain}$, the perturbative orbifold is defined by the corresponding orbifold CFT, which exists if and only if $\Gamma$ is free of 't Hooft anomalies. For abelian $\Gamma$, this reduces to the level matching condition \cite{Vafa:1986wx,Freed:1987qk}, and the details of the resulting spectrum can be found in \cite{Narain:1986qm}. The twisted sectors consist of twisted string states, which are charged under the quantum symmetry of the orbifold CFT \cite{Vafa:1989ih}. Hence, for abelian orbifolds, twisted moduli are never neutral. To establish an isolated symmetry point, it thus suffices to check that every untwisted modulus is either projected out or charged under the residual symmetry group (cf.\ Section~\ref{s:StrategyCriticalPts}). When the action is not free, however, the twisted data may spontaneously break part of $N_{\mathcal G_x}(\Gamma)/\Gamma$, as shown explicitly in Section~\ref{sss:IIBonT_^4/Z2}.

\subsection{Embedding T-dualities into the U-duality group in $d=6$}\label{ss: The embedding of Spin(4,4)}

For type II string theory on $T^4$, the T-duality group $\SO(4,4;\Z)$ sits inside the U-duality group $\SO(5,5;\Z)$. Correspondingly, the rotations of the left- and right-moving momenta embed into the R-symmetry group,
\begin{equation}\label{eq:ApEmbedding6d}
\Spin(4)_L\times\Spin(4)_R\subset\Spin(5)_+\times\Spin(5)_-\,.
\end{equation}
Naively, one could realize this embedding by choosing a fifth direction in each sector, such that $\Spin(4)_L\subset\Spin(5)_+$ and $\Spin(4)_R\subset\Spin(5)_-$. This is, however, not the physical embedding, which is instead determined by the action on the supercharges. According to Table~\ref{Table:MaximalSupergravity}, the latter transform as $(\mathbf 4,\mathbf 1)^+\oplus(\mathbf 1,\mathbf 4)^-$ under $\Spin(5)_+\times\Spin(5)_-$. In type IIA, the 10d supercharges $Q_L$ and $Q_R$, arising from the left- and right-moving sectors of the worldsheet, have opposite chiralities. Upon reduction on $T^4$, the 6d chirality of each of them is correlated with the internal one, so that the 6d supercharges decompose as
\begin{equation}\label{eq:ApSupercharges6d}
Q^+_{(6)}\,\in\,S_L^+\oplus S_R^-\,,\qquad Q^-_{(6)}\,\in\,S_L^-\oplus S_R^+\,,
\end{equation}
with $S^\pm_{L,R}$ the chiral spinors of $\Spin(4)_{L,R}$. Writing $\Spin(4)_{L,R}\cong\SU(2)^+_{L,R}\times\SU(2)^-_{L,R}$, with $\SU(2)^\pm_{L,R}$ acting on $S^\pm_{L,R}$, one thus finds
\begin{equation}\label{eq:ApRegrouping}
\SU(2)_L^+\times\SU(2)_R^-\subset\Spin(5)_+\,,\qquad \SU(2)_L^-\times\SU(2)_R^+\subset\Spin(5)_-\,,
\end{equation}
namely each $\Spin(5)$ factor mixes left- and right-moving rotations. As a consistency check, the moduli then decompose as
\begin{equation}\label{eq:ApModuli6dDecomposition}
(\mathbf 5,\mathbf 5)\ \longrightarrow\ (\mathbf 4_L,\mathbf 4_R)\oplus\big(S^+_L\otimes S^-_R\big)\oplus\big(S^-_L\otimes S^+_R\big)\oplus\mathbf 1\,,
\end{equation}
which reproduces the 16 Narain moduli, the 8 R-R axions of type IIA, given by bispinors of opposite chiralities, and the dilaton.

\smallskip

Let us now make this explicit for a rotation $g=(\theta_L^1,\theta_L^2;\theta_R^1,\theta_R^2)$, in the notation of \eqref{eq:ApTwist}. It acts on $S^\pm_{L,R}$ as an $\SU(2)$ rotation with eigenvalues $e^{\pm i\pi(\theta^1_{L,R}\pm\theta^2_{L,R})}$. Hence, by \eqref{eq:ApSupercharges6d}, the two $\SU(2)$ factors in $\Spin(5)_+$ rotate by $\tfrac12(\theta_L^1+\theta_L^2)$ and $\tfrac12(\theta_R^1-\theta_R^2)$, while those in $\Spin(5)_-$ rotate by $\tfrac12(\theta_L^1-\theta_L^2)$ and $\tfrac12(\theta_R^1+\theta_R^2)$. Since the vector of $\SO(5)$ decomposes as $(\mathbf 2,\mathbf 2)\oplus(\mathbf 1,\mathbf 1)$ under $\SU(2)\times\SU(2)$, the corresponding $\SO(5)_\pm$ rotation angles are obtained by adding and subtracting the latter, namely
\begin{equation}\label{eq:ApThetaPM}
\begin{aligned}
\theta_+&=\tfrac12\big(\theta_L^1+\theta_L^2+\theta_R^1-\epsilon\,\theta_R^2\,,\ \theta_L^1+\theta_L^2-\theta_R^1+\epsilon\,\theta_R^2\big)\,,\\
\theta_-&=\tfrac12\big(\theta_L^1-\theta_L^2+\theta_R^1+\epsilon\,\theta_R^2\,,\ \theta_L^1-\theta_L^2-\theta_R^1-\epsilon\,\theta_R^2\big)\,,
\end{aligned}
\end{equation}
with $\epsilon=+1$ for type IIA and $\epsilon=-1$ for type IIB. In the latter, the two 10d supercharges have the same chirality, which amounts to exchanging $S^+_R\leftrightarrow S^-_R$ in \eqref{eq:ApSupercharges6d}. Accordingly, the R-R axions in \eqref{eq:ApModuli6dDecomposition} become bispinors of equal chiralities. For instance, the Kummer inversion $(\tfrac12,\tfrac12;\tfrac12,\tfrac12)$ of type IIB yields $\theta_+=(1,0)$ and $\theta_-=(0,0)$, as used in \eqref{eq:K3InversionR}.

\section{Details on the Computation of the Casimir Potential}\label{ap:Casimir}

In this appendix, we provide the technical details behind the computations of Sections~\ref{sss:CasimirT3/Z2xZ2} and~\ref{sss:CasimirT6/Z2xZ2}. More concretely, in Section \ref{ss:CasimirCoprime}, we explain how the coprime series over the $\frac12$-BPS charges are regularized, reducing them to unrestricted lattice sums which can then be expanded in Fourier modes. We show this both for the 8d and 5d examples discussed in the main text. In Section~\ref{ss:CasimirSpurious}, we elaborate on the spurious term that arises in the $(e, u)$ sectors.

\subsection{Regularization and Fourier decomposition of relevant coprime sums}\label{ss:CasimirCoprime}

The $\frac12$-BPS towers of Section~\ref{sss:CasimirReview} give rise, after Poisson resummation, to the formal series
\begin{equation}\label{eq:ApCoprimeSums}
  \mathcal E^{\rm odd/even}_{(d)}(z)=\sum_{\substack{\gcd(m,n)=1\\ m\ \rm odd/even}}|m+nz|^{d}\,,
\end{equation}
with $d=8$ and $d=5$ for M-theory on $T^3/\Z_2\times \Z_2$ and $T^6/\Z_2\times \Z_2$, respectively  (cf.\ \eqref{eq:CoprimeSums} and \eqref{eq:CasCY3CoprimeSums}). Both are evaluated at $z=\tilde\tau$, where $\tilde\tau$ denotes the appropriate axio-volume complex field. Notice, however, that these diverge as written above for $d\geq -2$. Therefore, our aim in this subsection will be to first regularize them, subsequently trade the parity condition on $m\in \Z$ for unrestricted sums, and finally expand the result as a Fourier series in $z_1= \mathrm{Re}\, z$. In what follows, we treat both examples at once, since $d$ only enters via numerical coefficients as well as through the order of the resulting Bessel functions. We write $z=z_1+i z_2$ throughout.

\paragraph{Regularization.}  For $\mathrm{Re}\,s>1$, we define the absolutely convergent series
\begin{equation}\label{eq:ApFs}
  \mathcal F_s(z)=\sum_{\gcd(m,n)=1}|m+nz|^{-2s}\,,\qquad
  \sideset{}{'}\sum_{(m,n)\in\Z^2}|m+nz|^{-2s}=\zeta(2s)\,\mathcal F_s(z)\,,
\end{equation}
where the second relation holds because every $(m,n)\neq(0,0)$ is uniquely a positive integer multiple of a coprime pair. Likewise, $\mathcal E^{\rm odd/even}(s;z)$ denotes the same sum as $\mathcal F_s(z)$ restricted to $m$ odd/even. The regularized version of \eqref{eq:ApCoprimeSums} is then given by the analytic continuation of these functions to $s=-d/2$. To carry it out, we use that the Eisenstein series \cite{DHoker:2022dxx}
\begin{equation}\label{eq:ApEisenstein}
  E^{\mathrm{sl}_2}_s(z)=\pi^{-s}\,\Gamma(s)\,\zeta(2s)\,z_2^{\,s}\,\mathcal F_s(z)=E^{\mathrm{sl}_2}_{1-s}(z)\, ,
\end{equation}
is both $\SL(2, \Z)$-invariant and symmetric under $s\to 1-s$, so that, at $s=-d/2$, $\mathcal{F}_s(z)$ can be replaced by a manifestly convergent series at $s=1+\tfrac d2$. The product $\Gamma(s)\zeta(2s)$ is moreover finite and non-zero in that case, and one obtains
\begin{equation}\label{eq:ApFd}
  \mathcal F_{(d)}(z) :=\mathcal F_{-d/2}(z)=\frac{\Gamma(1+\frac d2)}{\sqrt\pi\,\Gamma(\frac{d+1}{2})\,\zeta(d+1)}\;z_2^{\,d+1}\sideset{}{'}\sum_{(m,n)\in\Z^2}\frac{1}{|m+nz|^{d+2}}\,.
\end{equation}
In particular, we find (cf.\ \eqref{eq:CasHWEisenstein} and \eqref{eq:CasCY3Eisenstein})
\begin{equation}\label{eq:ApF8F5}
  \mathcal F_{(8)}(z)=\frac{128}{35\pi\,\zeta(9)}\,z_2^{9}\sideset{}{'}\sum_{(m,n)\in\Z^2}\frac{1}{|m+nz|^{10}}\,,\qquad
  \mathcal F_{(5)}(z)=\frac{14175}{16\pi^{6}}\,z_2^{6}\sideset{}{'}\sum_{(m,n)\in\Z^2}\frac{1}{|m+nz|^{7}}\,.
\end{equation}
The normalization in \eqref{eq:ApFd} is such that the contribution of $(m,n)=(\pm1,0)$, i.e., of the supergravity KK modes, is exactly $2$ (see \eqref{eq:ApFdFourier} below). Note that $\mathcal F_{(d)}(z)/z_2^{d/2}\propto E^{\mathrm{sl}_2}_{1+d/2}(z)$ is $\SL(2,\Z)$-invariant (namely $\mathcal F_{(d)}$ is $\SL(2,\Z)$-covariant), which is the statement that the weights $|m+nz|^d$ complete to $(|m+nz|^2/z_2)^{d/2}$ in the Einstein frame, cf.\ footnotes~\ref{fnote:EinsteinFrame} and~\ref{fnote:EinsteinFrame5d}.

\paragraph{Reduction to unrestricted sums.} To deal with the parity of $m$ in \eqref{eq:ApCoprimeSums}, we use the M\"obius inversion formula \cite{apostol1976introduction}
\begin{equation}\label{eq:ApMobius}
  \sum_{\gcd(m,n)=1}g(m,n)=\sum_{(m,n)\neq(0,0)}g(m,n)\sum_{q\,|\gcd(m,n)}\mu(q)=\sum_{q\geq1}\mu(q)\sum_{(m',n')\neq(0,0)}g(qm',qn')\,,
\end{equation}
where $\mu$ is the M\"obius function. Taking $g(m,n) = |m+n z|^{-2s}$ times the indicator of $m$ even, the condition on $m=qm'$ reads as follows. For $q \in 2 \Z$, there is no restriction on $m'$, whereas for $q\in 2\Z+1$, one needs $m'\in 2\Z$. Writing $m'=2k$ for the latter, we get
\begin{equation}
  \mathcal E^{\rm even}(s;z)=\zeta(2s)\left[\sum_{q\in2\Z_{>0}}\frac{\mu(q)}{q^{2s}}\;\mathcal F_s(z)+2^{-2s}\sum_{q\in2\Z_{\geq0}+1}\frac{\mu(q)}{q^{2s}}\;\mathcal F_s(\tfrac z2)\right]\,,
\end{equation}
where we used \eqref{eq:ApFs} and $\sum'_{(k,n)}|2k+nz|^{-2s}=2^{-2s}\zeta(2s)\mathcal F_s(z/2)$. The Dirichlet series follows from the Euler product $\sum_{q}\mu(q)q^{-w}=\prod_p(1-p^{-w})=1/\zeta(w)$. Hence, since the sum over odd $q$ simply removes the factor $p=2$, we find
\begin{equation}\label{eq:ApDirichletMobius}
  \sum_{q\in2\Z_{\geq0}+1}\frac{\mu(q)}{q^{2s}}=\frac{1}{\zeta(2s)\,(1-2^{-2s})}\,,\qquad
  \sum_{q\in2\Z_{>0}}\frac{\mu(q)}{q^{2s}}=-\frac{2^{-2s}}{\zeta(2s)\,(1-2^{-2s})}\,.
\end{equation}
Therefore, given that every coprime pair has either $m$ even or odd, we obtain
\begin{equation}\label{eq:ApEvenMobius}
  \mathcal E^{\rm even}(s;z)=\frac{\mathcal F_s(\tfrac z2)-\mathcal F_s(z)}{2^{2s}-1}\,,\qquad
  \mathcal E^{\rm odd}(s;z)=\mathcal F_s(z)-\mathcal E^{\rm even}(s;z)\,.
\end{equation}
The denominator does not vanish at $s=-d/2$, where $1/(2^{-d}-1)=-2^d/(2^d-1)$, and thus
\begin{equation}\label{eq:ApEvenMobiusD}
  \mathcal E^{\rm even}_{(d)}(z)=\frac{2^{d}}{2^{d}-1}\Big[\mathcal F_{(d)}(z)-\mathcal F_{(d)}(\tfrac z2)\Big]\,,\qquad
  \mathcal E^{\rm odd}_{(d)}(z)=\mathcal F_{(d)}(z)-\mathcal E^{\rm even}_{(d)}(z)\,,
\end{equation}
which reproduces \eqref{eq:CasHWEisenstein} for $d=8$ and \eqref{eq:CasCY3Eisenstein} for $d=5$. Likewise, the combinations in \eqref{eq:CasHWf} and \eqref{eq:CasCY3f} read
\begin{equation}\label{eq:ApfDef}
  f_{(d)}(z):=(2^{d+1}-1)\,\mathcal E^{\rm odd}_{(d)}(z)+\mathcal E^{\rm even}_{(d)}(z)=2^{d+1}\,\mathcal F_{(d)}(\tfrac z2)-\mathcal F_{(d)}(z)\,.
\end{equation}

\paragraph{Fourier expansion.} Since \eqref{eq:ApFd} is a convergent Eisenstein series, we can expand it in Fourier modes by Poisson resummation over $m$ at fixed $n\neq0$. For $\mathrm{Re}\,w>1$, this gives the standard result \cite{DHoker:2022dxx}
\begin{equation}\label{eq:ApEisensteinFourier}
\begin{aligned}
  \sideset{}{'}\sum_{(m,n)\in\Z^2}\frac{1}{|m+nz|^{2w}}&=2\zeta(2w)+\frac{2\sqrt\pi\,\Gamma(w-\frac12)\,\zeta(2w-1)}{\Gamma(w)}\,z_2^{\,1-2w}\\
  &\quad+\frac{4\pi^{w}}{\Gamma(w)}\,z_2^{\,\frac12-w}\sum_{\ell\neq0}|\ell|^{w-\frac12}\,\sigma_{1-2w}(|\ell|)\,K_{w-\frac12}(2\pi|\ell|z_2)\,e^{2\pi i\ell z_1}\,,
\end{aligned}
\end{equation}
with $\sigma_p(\ell)=\sum_{q|\ell}q^{p}$ and $K_\nu$ the modified Bessel function of second kind. Setting $w=1+\tfrac d2$, using $\sigma_{-p}(\ell)=\ell^{-p}\sigma_p(\ell)$ and multiplying by the prefactor in \eqref{eq:ApFd}, we arrive at
\begin{equation}\label{eq:ApFdFourier}
  \mathcal F_{(d)}(z)=2+C_d\,z_2^{\,d+1}+B_d\,z_2^{\,\nu}\sum_{\ell\neq0}\frac{\sigma_{d+1}(|\ell|)}{|\ell|^{\nu}}\,K_{\nu}(2\pi|\ell|z_2)\,e^{2\pi i\ell z_1}\,,\qquad \nu\equiv\frac{d+1}{2}\,,
\end{equation}
where
\begin{equation}\label{eq:ApFdCoefficients}
  C_d=\frac{2\,\Gamma(1+\frac d2)\,\zeta(d+2)}{\sqrt\pi\,\Gamma(\frac{d+1}{2})\,\zeta(d+1)}\,,\qquad
  B_d=\frac{4\,\pi^{\frac{d+1}{2}}}{\Gamma(\frac{d+1}{2})\,\zeta(d+1)}\,.
\end{equation}
The constant $2$ comes from $(m,n)=(\pm1,0)$ in the original sum (it is hence not affected by the regularization procedure), while the term $\propto z_2^{d+1}$ collects the zero modes of the $n\neq0$ sectors. The terms with $\ell\neq0$ are instanton-like contributions from wrapped branes. Explicitly,
\begin{equation}\label{eq:ApCoefficients}
\begin{aligned}
  d=8:&\quad \nu=\tfrac92\,,\quad C_8=\frac{256\,\pi^{9}}{3274425\,\zeta(9)}=: a\,,\quad B_8=\frac{64\,\pi^4}{105\,\zeta(9)}=:2b\,,\\
  d=5:&\quad \nu=3\,,\quad\ \ C_5=\frac{14175\,\zeta(7)}{8\pi^{6}}=: c\,,\quad\ \ B_5=\frac{1890}{\pi^3}=: g\,.
\end{aligned}
\end{equation}
The two cases differ in the nature of the Bessel function. For $d=8$ the order is a half-integer, so $K_{9/2}$ is elementary,
\begin{equation}\label{eq:ApK92}
  \sqrt{\tfrac{2X}{\pi}}\,K_{9/2}(X)=e^{-X}P(X)\,,\qquad
  P(X)=1+\frac{10}{X}+\frac{45}{X^2}+\frac{105}{X^3}+\frac{105}{X^4}\,,
\end{equation}
and the expansion in $1/z_2$ inside each instanton sector terminates after four terms,
\begin{equation}\label{eq:ApF8Fourier}
  \mathcal F_{(8)}(z)=2+a\,z_2^{9}+b\,z_2^{4}\sum_{\ell\neq0}\frac{\sigma_9(|\ell|)}{|\ell|^{5}}\;e^{-2\pi|\ell|z_2}\,P(2\pi|\ell|z_2)\,e^{2\pi i\ell z_1}\,.
\end{equation}
In contrast, for $d=5$ the order $\nu=3$ is an integer, $K_3$ is not elementary, and the series in $1/z_2$ does not terminate:
\begin{equation}\label{eq:ApF5Fourier}
  \mathcal F_{(5)}(z)=2+c\,z_2^{6}+g\,z_2^{3}\sum_{\ell\neq0}\frac{\sigma_6(|\ell|)}{|\ell|^{3}}\;K_3(2\pi|\ell|z_2)\,e^{2\pi i\ell z_1}\,.
\end{equation}
Next, we insert \eqref{eq:ApFdFourier} into \eqref{eq:ApEvenMobiusD} and \eqref{eq:ApfDef}, and set $z=\tilde\tau$. The two series can be combined together by a simple relabeling of the instanton number, yielding
\begin{equation}
\begin{aligned}
  \mathcal F_{(d)}(\tilde\tau)&=2+C_d\,\tilde\tau_2^{\,d+1}+2^{\nu}B_d\,\tilde\tau_2^{\,\nu}\sum_{k\neq0}\frac{\sigma_{d+1}(|k|/2)\,\delta_{2|k}}{|k|^{\nu}}\,K_\nu(\pi|k|\tilde\tau_2)\,e^{i\pi k\tilde\tau_1}\,,\\
  \mathcal F_{(d)}(\tfrac{\tilde\tau}{2})&=2+2^{-(d+1)}C_d\,\tilde\tau_2^{\,d+1}+2^{-\nu}B_d\,\tilde\tau_2^{\,\nu}\sum_{k\neq0}\frac{\sigma_{d+1}(|k|)}{|k|^{\nu}}\,K_\nu(\pi|k|\tilde\tau_2)\,e^{i\pi k\tilde\tau_1}\,,
\end{aligned}
\end{equation}
where $\delta_{2|k}=1$ if $k$ is even and 0 otherwise. Using moreover that
\begin{equation}\label{eq:ApSigmaOdd}
  \sigma_{p}(k)-2^{p}\,\sigma_{p}(k/2)\,\delta_{2|k}=\sum_{q|k,\ q\ \rm odd}q^{p}=:\sigma_p^{\rm odd}(k)\,.
\end{equation}
and setting $p=d+1=2\nu$, one finally obtains
\begin{equation}\label{eq:ApFdDifference}
  \mathcal F_{(d)}(\tilde\tau)-\mathcal F_{(d)}(\tfrac{\tilde\tau}{2})=\big(1-2^{-(d+1)}\big)C_d\,\tilde\tau_2^{\,d+1}-2^{-\nu}B_d\,\tilde\tau_2^{\,\nu}\sum_{k\neq0}\frac{\sigma^{\rm odd}_{d+1}(|k|)}{|k|^{\nu}}\,K_\nu(\pi|k|\tilde\tau_2)\,e^{i\pi k\tilde\tau_1}\,,
\end{equation}
as well as
\begin{equation}\label{eq:ApFdDifference2}
\begin{aligned}
  2^{d+1}\mathcal F_{(d)}(\tfrac{\tilde\tau}{2})-\mathcal F_{(d)}(\tilde\tau)=&\,2\,(2^{d+1}-1)\\
  &+2^{\nu}B_d\,\tilde\tau_2^{\,\nu}\sum_{k\neq0}\frac{\sigma_{d+1}(|k|)-\sigma_{d+1}(|k|/2)\,\delta_{2|k}}{|k|^{\nu}}\,K_\nu(\pi|k|\tilde\tau_2)\,e^{i\pi k\tilde\tau_1}\,.
\end{aligned}
\end{equation}
In \eqref{eq:ApFdDifference} the $\tilde\tau$-independent terms cancel, so that $\mathcal E^{\rm even}_{(d)}$ has no constant piece, as it must, since the supergravity modes $(m,n)=(\pm1,0)$ all have $m$ odd. On the other hand, in \eqref{eq:ApFdDifference2} the growing terms cancel, leaving just the instanton corrections besides the constant KK part. From these expressions one thus recovers the Fourier expansions of $\mathcal E^{\rm even}_{(d)}$, $\mathcal E^{\rm odd}_{(d)}=\mathcal F_{(d)}-\mathcal E^{\rm even}_{(d)}$, and $f_{(d)}$. Below, we give the explicit expressions for the two cases of interest.

\medskip

\noindent\underline{\emph{The $d=8$ example.}} Denoting $\mathcal K(X):= e^{-X}P(X)$, so that $K_{9/2}(\pi|k|\tilde\tau_2)=\mathcal K(\pi|k|\tilde\tau_2)/\sqrt{2|k|\tilde\tau_2}$ by \eqref{eq:ApK92}, we get
\begin{equation}\label{eq:ApEevenEodd8}
\begin{aligned}
  \mathcal E^{\rm even}_{(8)}(\tilde\tau)&=\frac{511}{510}\,a\,\tilde\tau_2^{9}-\frac{16\,b}{255}\,\tilde\tau_2^{4}\sum_{k\neq0}\frac{\sigma_9^{\rm odd}(|k|)}{|k|^{5}}\;\mathcal K(\pi|k|\tilde\tau_2)\,e^{i\pi k\tilde\tau_1}\,,\\
  \mathcal E^{\rm odd}_{(8)}(\tilde\tau)&=2-\frac{a}{510}\,\tilde\tau_2^{9}+\frac{16\,b}{255}\,\tilde\tau_2^{4}\sum_{k\neq0}\frac{\sigma_9(|k|)-2\,\sigma_9(|k|/2)\,\delta_{2|k}}{|k|^{5}}\;\mathcal K(\pi|k|\tilde\tau_2)\,e^{i\pi k\tilde\tau_1}\,,
\end{aligned}
\end{equation}
and
\begin{equation}\label{eq:ApfFourier8}
  f(\tilde\tau)=1022+32\,b\,\tilde\tau_2^{4}\sum_{k\neq0}\frac{\sigma_9(|k|)-\sigma_9(|k|/2)\,\delta_{2|k}}{|k|^{5}}\;\mathcal K(\pi|k|\tilde\tau_2)\,e^{i\pi k\tilde\tau_1}\,,
\end{equation}
which is \eqref{eq:CasHWfFourier}, since $32\,b=1024\,\pi^4/(105\,\zeta(9))$.

\medskip

\noindent\underline{\emph{The $d=5$ example.}} Here $K_3$ is left explicit and, with $c$ and $g$ as in \eqref{eq:ApCoefficients}, we find
\begin{equation}\label{eq:ApEevenEodd5}
\begin{aligned}
  \mathcal E^{\rm even}_{(5)}(\tilde\tau)&=\frac{63}{62}\,c\,\tilde\tau_2^{6}-\frac{4\,g}{31}\,\tilde\tau_2^{3}\sum_{k\neq0}\frac{\sigma_6^{\rm odd}(|k|)}{|k|^{3}}\;K_3(\pi|k|\tilde\tau_2)\,e^{i\pi k\tilde\tau_1}\,,\\
  \mathcal E^{\rm odd}_{(5)}(\tilde\tau)&=2-\frac{c}{62}\,\tilde\tau_2^{6}+\frac{4\,g}{31}\,\tilde\tau_2^{3}\sum_{k\neq0}\frac{\sigma_6(|k|)-2\,\sigma_6(|k|/2)\,\delta_{2|k}}{|k|^{3}}\;K_3(\pi|k|\tilde\tau_2)\,e^{i\pi k\tilde\tau_1}\,,
\end{aligned}
\end{equation}
together with
\begin{equation}\label{eq:ApfFourier5}
  f_{(5)}(\tilde\tau)=126+8\,g\,\tilde\tau_2^{3}\sum_{k\neq0}\frac{\sigma_6(|k|)-\sigma_6(|k|/2)\,\delta_{2|k}}{|k|^{3}}\;K_3(\pi|k|\tilde\tau_2)\,e^{i\pi k\tilde\tau_1}\,,
\end{equation}
which is \eqref{eq:CasCY3fFourier}, since $8\,g=15120/\pi^3$.

\medskip

In both cases all the instanton factors are of the form $e^{i\pi k\tilde\tau}$, so the expansions have period $\tilde\tau\to\tilde\tau+2$. This is the cusp width of $\Gamma^0(2)$ at $\tilde\tau=i\infty$ and reflects invariance under $T^2$ but not under $T$. Invariance under the full $\Gamma^0(2)$ can be made manifest by working with $\mathcal F_{(d)}(z)/z_2^{d/2}$, as already explained around \eqref{eq:ApF8F5}.

\subsection{A spurious term}\label{ss:CasimirSpurious}

Inserting \eqref{eq:ApEevenEodd8} and \eqref{eq:ApEevenEodd5} into \eqref{eq:CasHWTotal} and \eqref{eq:CasCY3Total}, the $\frac12$-BPS Casimir potentials split as
\begin{equation}\label{eq:ApSplit}
 V^{(1/2\text{-BPS})}_{\rm Cas}=V_{\rm 11d}+V_{\rm extra}+ V_{\rm inst}\,.
\end{equation}
Here, $V_{\rm 11d}$ is the result obtained in the supergravity approximation, i.e., \eqref{eq:CasHWSugra} or \eqref{eq:CasCY3Sugra}, which comes solely from the constant terms in $\tilde\tau$. Instead, $V_{\rm inst}$ collects the non-zero Fourier modes, which are exponentially suppressed as $e^{-\pi|k|\tilde\tau_2}$. The extra term $V_{\rm extra}$ corresponds to the zero mode contribution proportional to $\tilde\tau_2^{\,d+1}$ that is generated by the sectors with $n\neq0$. In the 8d example studied in Section~\ref{sss:CasimirT3/Z2xZ2}, the sectors $\gamma_i,\gamma_i^3$ do not contribute to $V_{\rm extra}$. Indeed, from \eqref{eq:CasHWTotal} and \eqref{eq:ApFdDifference2}, we find
\begin{equation}
  c_{\rm odd}\Big(-\frac{a}{510}\Big)+c_{\rm even}\,\frac{511\,a}{510}=0\,,
\end{equation}
where we used that $c_{\rm odd}=(2^9-1)\,c_{\rm even}$. For the 5d case in Section~\ref{sss:CasimirT6/Z2xZ2}, there are no such sectors to start with. In contrast, the $(e, u)$ sectors yield
\begin{equation}\label{eq:ApGrow}
\begin{aligned}
  V_{\rm extra}&=-\frac{16\,\Gamma(\tfrac{11}2)\,L_1L_2L_3}{\pi^{11/2}}\,\frac{a}{510}\,\tilde\tau_2^{\,9}\,\big[511\,\mathcal S_{\rm even}-\mathcal S_{\rm odd}\big]\qquad(d=8)\,,\\
  V_{\rm extra}&=-\frac{16\,\Gamma(\tfrac{11}2)\,t^1t^2t^3}{\pi^{11/2}}\,\frac{c}{62}\,\tilde\tau_2^{\,6}\,\big[63\,\mathcal S_{\rm even}-\mathcal S_{\rm odd}\big]\qquad(d=5)\,,
\end{aligned}
\end{equation}
which do not vanish for generic shape moduli. Consequently, at large volume, where the supergravity description should be accurate, \eqref{eq:ApGrow} provides a polynomial enhancement with respect to $V_{\rm 11d}$, even though it originates from wrapped branes with masses proportional to $\tilde\tau_2$, which should decouple in this limit.

\medskip

Interestingly, we can isolate the spurious terms by rewriting \eqref{eq:ApSplit} in a convenient way as follows. Let $\mathcal{N}_d := 2^{d+1}-1$. Using $\mathcal E^{\rm odd}_{(d)}=(f_{(d)}-\mathcal E^{\rm even}_{(d)})/\mathcal N_d$ together with $c_{\rm odd}=\mathcal N_8\,c_{\rm even}$ in the sectors $\gamma_i,\gamma_i^3$, one finds the exact identity
\begin{equation}\label{eq:ApDecomposition}
  V^{(1/2\text{-BPS})}_{\rm Cas}=\widehat{V}+\Delta V\,,\qquad
  \Delta V=-\frac{16\,\Gamma(\tfrac{11}2)\,\mathcal V_{\rm c}}{\pi^{11/2}}\;\mathcal D\;\mathcal E^{\rm even}_{(d)}(\tilde\tau)\,,
\end{equation}
where $\widehat V$ is given by \eqref{eq:CasHWFinal} or \eqref{eq:CasCY3Final}, $\mathcal V_{\rm c}=L_1L_2L_3$ ($d=8$) or $t^1t^2t^3$ ($d=5$), and
\begin{equation}\label{eq:ApD}
  \mathcal D :=\mathcal S_{\rm even}-\frac{\mathcal S_{\rm odd}}{\mathcal N_d}=\frac{1}{2\mathcal N_d}\sideset{}{'}\sum_{\vec w\in\Lambda}\frac{(\mathcal N_d-1)+(\mathcal N_d+1)\,(-1)^{w^1+w^2+w^3}}{\|\vec w\|^{11}}\,.
\end{equation}
Since $f_{(d)}$ has no $\tilde\tau_2$-dependent zero mode, all the growth in \eqref{eq:ApGrow} sits inside $\Delta V$, whose zero mode is that of $\mathcal E^{\rm even}_{(d)}$. Moreover, $\mathcal D$ is a purely geometric lattice sum, invariant under the geometric duality group ($S_3$ for $d=8$ and $\Gamma^0(2)^3\rtimes S_3$ for $d=5$), whilst $\mathcal E^{\rm even}_{(d)}$ is $\Gamma^0(2)$-covariant, cf.\ \eqref{eq:ApEvenMobiusD}. Hence $\Delta V$ is by itself invariant under the full duality group, and so is $\widehat{V}$. In particular, removing $\Delta V$ does not spoil the duality, and both pieces have a vanishing gradient at the isolated symmetry point.

\paragraph{Physical origin of spurious term.} The term $\Delta V$ arises solely from the Scherk-Schwarz sectors $(e, u)$, and more precisely from the purely bosonic towers with $m$ even. To see this, note that a charge $Q=(\vec P,\vec W)$, with $\vec P$ its momentum column, is acted on by $u=(-1)^F\circ \mathsf{t}_{\vec u}$ as $(-1)^{F+\mathcal{P}}$, where $\mathcal{P}:=2\vec u \cdot \vec P \in \Z$. Hence, the quotient theory keeps only bosons at $\mathcal{P}\in 2\Z$ and fermions at $\mathcal{P}\in 2\Z+1$, as in Scherk-Schwarz compactifications \cite{Scherk:1978ta,Scherk:1979zr}. For the rank-one charges \eqref{eq:CasRankOne}, one has $\mathcal{P}=m \kappa$ with $\kappa:= 2\vec u \cdot \vec k \in \Z$, so that for $m$ odd the surviving tower of states contains both bosons and fermions, whereas for $m$ even $u$ acts simply as $(-1)^F$ and only bosons survive. Nothing then cancels the corresponding loops, which include in particular those that do not wind around the Scherk-Schwarz circle and should be hence insensitive to the twist in the first place. Note that $\gcd(m,n)=1$ forces $n$ to be odd for even $m$, such that these towers necessarily carry wrapped-brane charge. In contrast, pure KK modes have $m=\pm1$ and are never affected by these considerations, which is why the supergravity calculation \eqref{eq:CasVgamma} is consistent by itself. The remaining sectors are also unaffected, either because the truncation to the invariant orbit is complete along the rank-one subset, as happens in 8d, or rather because the `localized' sectors vanish identically due to enhanced supersymmetry, which is the case of the 5d example considered in this work.

\smallskip

The missing superpartners must therefore sit at odd $\mathcal{P}$ with the same wrapped-brane charge, i.e., at $Q'=(m\vec k+\vec{p}_*, n\vec k)$, with $\vec p_*\in\Lambda_S^*$ and $2\vec u\cdot\vec p_*=1$. For these, 
\begin{equation}
  K'_{ij}=\epsilon_{ab}\,Q'_i{}^aQ'_j{}^b=n\,\big(p_{*i}\,k_j-p_{*j}\,k_i\big)\neq0\qquad\text{whenever}\ \ \vec k\nparallel\vec p_*\,,
\end{equation}
so that they are not rank-one. They should correspond, in turn, to $\frac14$-BPS (or even non-BPS) bound states of wrapped branes with KK momentum in the parent theory, which are absent from our truncation and beyond the reach of eleven-dimensional supergravity. We nevertheless expect them to cancel the spurious term, as required by locality and decoupling. Indeed, in the complete spectrum, Poisson resummation over $\mathcal P$ shows that the twisted trace only receives contributions from loops with a half-integer winding around the Scherk-Schwarz circle, while heavy wrapped branes can only produce local operators or exponentially suppressed effects at large volume. We stress, however, that this is an argument and not a derivation, since the masses and degeneracies of $K\neq0$ states are not fixed by (super)symmetry. Further evidence for this picture, in particular from a type IIB dual description, will be presented elsewhere. In any case, we remark that this does not preclude the existence of the critical point.

\bibliography{ref.bib}
\bibliographystyle{JHEP}

\end{document}